\documentclass[longauth]{aa} 
\usepackage{graphicx}
\usepackage{dblfloatfix}  
\usepackage{txfonts}
\usepackage{caption}
\usepackage{float} 
\usepackage{booktabs, tabularx}
\usepackage{wrapfig}
\usepackage{comment}
\usepackage{multirow}
\usepackage{cuted}
\usepackage{multicol}
\usepackage{enumitem}
\usepackage{natbib}  
\usepackage[colorlinks=true,linkcolor=red,anchorcolor=blue,citecolor=blue,filecolor=black,menucolor=black,runcolor=black,urlcolor=blue]{hyperref}
\usepackage[dvipsnames]{xcolor}
\usepackage{placeins}
\usepackage[switch]{lineno}  
\usepackage{graphicx}
\usepackage{orcidlink}

\def\Oii{[O\,{\sc ii}]}
\def\Oiii{[O\,{\sc iii}]}
\def\Cii{[C\,{\sc ii}]}

\def\OiiAA{[O\,{\sc ii}]\,$3727,3730\,{\rm \AA}$}
\def\Ciium{[C\,{\sc ii}]\,$158\,{\rm \mu m}$}
\def\Oiiium{[O\,{\sc iii}]\,$88\,{\rm \mu m}$}
\def\OiiiA{[O\,{\sc iii}]\,$5008\,{\rm \AA}$}
\def\OiiiAA{[O\,{\sc iii}]\,$4960,5008\,{\rm \AA}$}

\titlerunning{RIOJA. A1689-zD1}          
\authorrunning{Blanco-Prieto et al.} 

\begin{document} 

\title{RIOJA. A clumpy, dust-rich merger at $z = 7.13$: JWST and ALMA characterization of A1689-zD1}

   \author{
    C.~Blanco-Prieto \inst{\ref{inst:CAB}, \ref{inst:UCM}} \orcidlink{0009-0005-5448-5239}
   \and J.~\'Alvarez-M\'arquez \inst{\ref{inst:CAB}} \orcidlink{0000-0002-7093-1877}
   \and T.~Hashimoto \inst{\ref{inst:Tsukuba}, \ref{inst:TsukubaHistory}} \orcidlink{0000-0002-0898-4038}
   \and L.~Colina \inst{\ref{inst:CAB}}  \orcidlink{0000-0002-9090-4227}
   \and Y.~Fudamoto \inst{\ref{inst:Chiba}}  \orcidlink{0000-0001-7440-8832}
   \and D.~Ceverino \inst{\ref{inst:UAM}, \ref{inst:CIAFF}} \orcidlink{0000-0002-8680-248X}
   \and Y.~Nakazato \inst{\ref{inst:Flatiron}} \orcidlink{0000-0002-0984-7713}
   \and L.~Costantin \inst{\ref{inst:CAB}} \orcidlink{0000-0001-6820-0015}
   \and A.~K.~Inoue \inst{\ref{inst:Waseda}, \ref{inst:WasedaPure}} \orcidlink{0000-0002-7779-8677}
   \and S.~Arribas \inst{\ref{inst:CAB}} \orcidlink{0000-0001-7997-1640}
   \and A.~Crespo~G\'omez \inst{\ref{inst:STSCi}} \orcidlink{0000-0003-2119-277X}
   \and M.~Hagimoto \inst{\ref{inst:Nagoya}} \orcidlink{0000-0001-8083-5814}
   \and A.~Hamada \inst{\ref{inst:Tsukuba}} 
   \and R.~Marques-Chaves \inst{\ref{inst:Geneva}} \orcidlink{0000-0001-8442-1846}
   \and H.~Matsuo \inst{\ref{inst:NationalJapan}, \ref{inst:SOKENDAI}} \orcidlink{0000-0003-3278-2484}
   \and W.~Osone \inst{\ref{inst:Tsukuba}} \orcidlink{0009-0008-8424-100X}
   \and Y.~W.~Ren \inst{\ref{inst:WasedaPure}} \orcidlink{0000-0002-6510-5028}
   \and Y.~Sugahara \inst{\ref{inst:Waseda}, \ref{inst:WasedaPure}} \orcidlink{0000-0001-6958-7856}
   \and Y.~Tamura \inst{\ref{inst:Nagoya}} \orcidlink{0000-0003-4807-8117}
   \and Y.~Terui\inst{\ref{inst:TsukubaIbaraki}} 
   \and N.~Yoshida \inst{\ref{inst:Bunkyo}, \ref{inst:WPI}, \ref{inst:BunkyoEarlyUniverse}} \orcidlink{0000-0001-7925-238X}
   }

 \institute{
Centro de Astrobiolog\'ia (CAB), CSIC-INTA, Ctra. de Ajalvir km 4, Torrej\'on de Ardoz, E-28850, Madrid, Spain \label{inst:CAB}\\  \email{cblanco@cab.inta-csic.es}
\and Departamento de F\'isica de la Tierra y Astrof\'isica, Facultad de Ciencias F\'isicas, Universidad Complutense de Madrid, E-28040, Madrid, Spain \label{inst:UCM}
\and Division of Physics, Faculty of Pure and Applied Sciences, University of Tsukuba, Tsukuba, Ibaraki 305-8571, Japan \label{inst:Tsukuba}
\and Tomonaga Center for the History of the Universe (TCHoU), Faculty of Pure and Applied Sciences, University of Tsukuba, Tsukuba, Ibaraki 305-8571, Japan \label{inst:TsukubaHistory}
\and Center for Frontier Science, Chiba University, 1-33 Yayoi-cho, Inage-ku, Chiba 263-8522, Japan \label{inst:Chiba}
\and Universidad Aut\'onoma de Madrid, Ciudad Universitaria de Cantoblanco, E-28049 Madrid, Spain \label{inst:UAM}
\and CIAFF, Facultad de Ciencias, Universidad Aut\'onoma de Madrid, E-28049 Madrid, Spain \label{inst:CIAFF}
\and Center for Computational Astrophysics, Flatiron Institute, 162 5th Avenue, New York, NY, 10010, USA \label{inst:Flatiron}
\and Department of Physics, The University of Tokyo, 7-3-1 Hongo, Bunkyo, Tokyo 113-0033, Japan \label{inst:Bunkyo}
\and Waseda Research Institute for Science and Engineering, Faculty of Science and Engineering, Waseda University, 3-4-1 Okubo, Shinjuku, Tokyo 169-8555, Japan \label{inst:Waseda}
\and Department of Pure and Applied Physics, School of Advanced Science and Engineering, Faculty of Science and Engineering, Waseda University, 3-4-1 Okubo, Shinjuku, Tokyo 169-8555, Japan \label{inst:WasedaPure}
\and Space Telescope Science Institute (STScI), 3700 San Martin Drive, Baltimore, MD 21218, USA \label{inst:STSCi}
\and Department of Physics, Graduate School of Science, Nagoya University, Nagoya, Aichi 464-8602, Japan \label{inst:Nagoya}
\and Geneva Observatory, Department of Astronomy, University of Geneva, Chemin Pegasi 51, CH-1290 Versoix, Switzerland \label{inst:Geneva}
\and National Astronomical Observatory of Japan, 2-21-1, Osawa, Mitaka, Tokyo, Japan \label{inst:NationalJapan}
\and Graduate University for Advanced Studies (SOKENDAI), 2-21-1 Osawa, Mitaka, Tokyo 181-8588, Japan
\label{inst:SOKENDAI}
\and Kavli Institute for the Physics and Mathematics of the Universe (WPI), UT Institute for Advanced Study, The University of Tokyo, Kashiwa, Chiba 277-8583, Japan \label{inst:WPI}
\and Research Center for the Early Universe, School of Science, The University of Tokyo, 7-3-1 Hongo, Bunkyo, Tokyo 113-0033, Japan \label{inst:BunkyoEarlyUniverse}
\and Degree Programs in Pure and Applied Sciences, Graduate School of Science and Technology, University of Tsukuba, 1-1-1 Tennodai, Tsukuba, Ibaraki 305-8577, Japan \label{inst:TsukubaIbaraki}
}

\date{Received 12 May 2026 /
Accepted 2 December 2026}

\abstract
{The Epoch of Reionization ($z\,\gtrsim\,6$) marks a key phase in galaxy evolution, when the first massive systems assembled and rapidly enriched their interstellar medium (ISM). The lensed galaxy A1689-zD1 at $z\,=\,7.133$ ($\mu\,=\,4.14$), with its large dust reservoir and complex morphology, provides an unique opportunity to study massive galaxy formation in the early Universe.}
{We trace the spatial distribution and coevolution of stars, gas, and dust in A1689-zD1, and determine its evolutionary stage by characterizing the physical conditions of its ISM on sub-kiloparsec scales.}
{We combine JWST/NIRCam rest-frame UV imaging, JWST/NIRSpec spectroscopy of the \OiiAA, H$\beta$, and \OiiiAA\ emission lines, and ALMA observations of \Ciium, \Oiiium, and the FIR continuum at 90 and 163\,$\mu$m to trace stars, ionized/neutral gas, and dust. We then perform an spatially resolved spectroscopic and kinematic analysis of both the integrated system and its individual clumps.}
{A1689-zD1 contains five stellar, five gas, and four dust clumps. The ISM (dust and gas) clumps are co-spatial, but they are decoupled from the majority of the stellar clumps. ISM clumps show chaotic kinematics, with relative offsets reaching up to $\sim390$~km~s$^{-1}$. The total star-formation (SF) rate derived from FUV+FIR emission is $85\pm23$~M$_\odot$~yr$^{-1}$, with $\sim90\%$ obscured by dust. The system exhibits low electron densities ($n_e\lesssim260$~cm$^{-3}$) and temperatures ($T_e\approx(8$--$10)\times10^3$~K), and sub-solar metallicities ($Z\sim0.2\,Z_\odot$). Spatial variations in attenuation ($A_V^*=0.8$--$1.2$~mag), ionization ($\log U\sim-2.6$\,to\,$-2.3$), burstiness ($b\sim0.5$--$2.2$), and depletion times ($t_{\rm dep}\sim0.14$--$0.38$~Gyr) reveal an heterogeneous ISM and SF history, with efficient SF across the system.}
{The spatial decoupling between the stellar and ISM clumps, together with the chaotic kinematics and heterogeneous ISM conditions, favors a merger-driven scenario over a settled rotating disk. As such, A1689-zD1 offers a detailed window into rapid, massive, merger-driven galaxy assembly during the Epoch of Reionization.}


\maketitle

\section{Introduction}\label{sec:Introduction} 

The Epoch of Reionization (EoR; $z\,\gtrsim\,6$) marks the final major transition of the Universe from a predominantly neutral to an ionized state and encompasses the first billion years of cosmic history, when galaxies underwent their earliest stages of assembly. A central open question is whether massive galaxies at these redshifts formed primarily through gas-rich mergers or had already developed dynamically settled disks. Answering it is key to understanding the build-up of stellar mass, dust, and metals, as well as the emergence of the multi-phase interstellar medium (ISM), and requires characterizing the stellar populations, ISM, dust content, and chemical enrichment of these systems.

The combination of the James Webb Space Telescope (JWST) and the Atacama Large Millimeter/submillimeter Array (ALMA) has transformed our ability to address this question, providing spatially resolved views of both the stellar populations and the multi-phase ISM. JWST probes the rest-frame UV and optical emission from young stellar populations and H\,{\sc ii} regions through the stellar continuum and nebular emission lines such as \OiiAA, H$\beta$ or \OiiiAA. These tracers constrain the state of the ionized ISM, including electron densities of $n_e\sim10^2$--$10^4~\mathrm{cm}^{-3}$ from density-sensitive doublets such as \OiiAA \citep{kewley_understanding_2019}, ionization parameters ($\log U$) from high-to-low excitation line ratios such as \OiiiAA/\OiiAA\, and gas-phase metallicities ($12+\log(\mathrm{O/H})$) from strong-line diagnostics such as \OiiiAA/H$\beta$ and (\OiiAA+\OiiiAA)/H$\beta$, or direct $T_e$-based auroral line measurements \citep[e.g.,][]{Nakajima2023, sanders_aurora_2025}.

ALMA complements this view through the far-infrared (FIR) dust continuum and the fine-structure lines \Ciium\ and \Oiiium. Although \Ciium\ can originate in both H\,{\sc ii} regions and photodissociation regions (PDRs) owing to its low ionization potential (11.3~eV), at high redshift it predominantly traces the cold neutral gas of PDRs and serves as a proxy for the cold gas reservoir \citep{Arata2020, Fudamoto25, Nakazato25}. \Oiiium\ traces warm ionized gas ($T_e\sim10^4$~K), with a high ionization potential (35~eV) and a critical density of $\sim500~\mathrm{cm}^{-3}$ \citep{Cormier2015}, while the dust continuum, thermal re-emission of stellar radiation by dust grains, probes dust-obscured star formation and dust mass reservoirs \citep{Ferrara2022, Bowler2024}. Combining these data is particularly powerful: gas masses ($M_{\rm gas}$) from ALMA (\Ciium\ or dust continuum) and total star formation rates ($\mathrm{SFR}_{\rm tot} = \mathrm{SFR}_{\rm UV+optical} + \mathrm{SFR}_{\rm FIR}$) yield gas depletion timescales ($t_{\rm dep} \equiv M_{\rm gas}/\mathrm{SFR}$), which constrain the star formation efficiency and chemical evolution of high-redshift galaxies \citep[e.g.,][]{zanella_c_2018, Algera2023, rowland_rebels-25_2024}.

This synergy is now being exploited by large JWST+ALMA programs such as REBELS-IFU \citep[e.g.,][]{Inami-REBELS, fisher_rebels-ifu_2025}, RIOJA \citep[e.g.,][]{RIOJA_Yi, Sugahara-RIOJA}, and GA-NIFS \citep[e.g.,][]{Eleonora_ga-nifs, scholtz_ga-nifs_2025}. These surveys target bright ALMA-selected \Oiiium\ and \Ciium\ emitters at $z\gtrsim6$, and therefore probe some of the most massive and intensely star-forming galaxies known in the EoR.

These studies show that many massive EoR galaxies are already chemically evolved, with gas-phase metallicities of $Z\sim0.1$--$0.5\,Z_{\odot}$ \citep[e.g.,][]{arribas_ga-nifs_2024, B14-Jones, Mawatari_RIOJA}, in some cases approaching near-solar abundances \citep{rowland_rebels-25_2024}, and are rapidly building up dust, with $\sim$50--80\% of the total star formation in massive $z\,\gtrsim\,6$ galaxies being dust-obscured \citep{Algera2023, Fisher2026}. At the same time, resolved observations reveal highly structured and inhomogeneous ISM conditions, with strong variations in metallicity, ionization state, and dust attenuation \citep[e.g.,][]{arribas_ga-nifs_2024, MACS1149-Marconcini, Marconcini_CR7}. In some cases this complexity reflects a density-stratified medium, in which optical and FIR emission lines trace distinct gas phases owing to their different critical densities \citep[e.g.,][]{Usui_RIOJA, Harikane2025, Alex2025}. Morphologically, these galaxies are often irregular and clumpy \citep{Mawatari_RIOJA}, with JWST imaging revealing compact stellar components embedded within diffuse emission \citep{finkelstein_ceers_2023, sun2024}, while ALMA frequently finds dust and gas offset from the UV-bright regions \citep{Tamura2023, Aravena2024}.

Together, these properties point to a highly dynamic ISM and are broadly consistent with merger-driven scenarios at $z\,>\,6$, where gas-rich interactions induce fragmentation and bursty star formation, in agreement with simulations \citep{SERRA2022, nakazato_merger-driven_2024}. Indeed, the observed major merger rate rises from the local Universe up to $z\sim6$ and remains high, of the order of several Gyr$^{-1}$ per galaxy, at $z\gtrsim6$ \citep{Duan2025, Puskas2025}. Although their direct contribution to the stellar mass growth is still debated, mergers can also play an indirect role by triggering bursts of star formation \citep{Puskas2025}, and in cosmological zoom-in simulations such as FirstLight they are the dominant channel for forming the observable clumps at $z\gtrsim6$ \citep{nakazato_merger-driven_2024}. However, an increasing number of systems show more regular, disk-like structure and ordered rotation already in place by $z\,\sim\,$6--7 \citep[e.g.,][]{rowland_rebels-25_2024, fujimoto_primordial_2025}, indicating that multiple evolutionary pathways may coexist at early times. Distinguishing from intrinsically clumpy or dynamically unsettled disks nevertheless remains challenging, since irregular morphologies, spatial offsets between tracers, and complex velocity fields can arise in both configurations. Resolving this ambiguity requires a spatially resolved comparison of the stellar populations and the different phases of the ISM.

Within this context, the lensed galaxy A1689-zD1 at $z=7.133$ \citep[$\mu=4.14\pm0.36$;][]{Fudamoto25} stands out as one of the best laboratories for studying galaxy assembly during the EoR. As one of the brightest and most dust-rich galaxies known at these redshifts, together with its relatively strong gravitational magnification, it enables spatially resolved studies of the interplay between stars, gas, and dust on sub-galactic scales. It was first identified as a bright, strongly lensed Lyman-break galaxy behind Abell~1689 \citep{bradley_discovery_2008}, with its redshift later confirmed via VLT/X-shooter spectroscopy \citep{Watson}. Follow-up ALMA observations delivered the first dust continuum detection in a $z\,>\,7$ galaxy, revealing warm dust \citep[$T_{\rm dust}\,\sim\,40$~K;][]{knudsen_merger_2017, Akio2020, Bakx}, and constrained the systemic redshift through \Oiiium\ and \Ciium\ line detections, which also showed multiple kinematic components \citep{Akins, Wong22}. Additional FIR lines, including \Oiii52\,$\mu$m, [N\,\textsc{ii}]\,122\,$\mu$m, and [O\,\textsc{i}]\,145\,$\mu$m, indicate moderate electron densities ($n_{\rm e}<260~\mathrm{cm^{-3}}$) and high neutral gas densities \citep[$n_{\rm H}=10^{4.57\pm0.03}~\mathrm{cm^{-3}}$;][]{killi_solar_2023, Fudamoto25}.

To complement these ALMA observations, A1689-zD1 was observed as part of the ``Reionization and the ISM/Stellar Origins with JWST and ALMA'' (RIOJA; PID 1840; PIs: J. Álvarez-Márquez and T. Hashimoto) program \citep{Hashimoto-RIOJA, Sugahara-RIOJA, Usui_RIOJA, RuiSHELLQs, Alex2025, RIOJA_Yi, Mawatari_RIOJA, Wataru_RIOJA}. The combination of the new JWST observations with the existing ALMA data now provides, for the first time, a comprehensive view of the stellar populations, ionized gas, dust distribution, and ISM properties of A1689-zD1. These data have already revealed that, despite its large dust reservoir, A1689-zD1 exhibits a remarkably low dust-to-metal ratio \citep{heintz_inefficient_2025}. However, even after this extensive observational effort, its evolutionary nature remained uncertain. The ALMA analysis of \citet{Knudsen2025} resolved five kinematic components with no ordered rotation and proposed three scenarios: the early assembly of a single galaxy from several clumps, a merger of two or three galaxies, or a combination of both. Without spatially resolved rest-frame UV and optical observations linking the FIR components to the stellar and ionized-gas emission, however, these scenarios could not be distinguished.

In this paper, we address these limitations by combining JWST/NIRCam imaging and JWST/NIRSpec integral-field spectroscopy with archival ALMA observations. We perform a spatially resolved, multi-wavelength analysis that directly compares the stellar UV, ionized gas, neutral gas, and dust emission across the individual clumps of A1689-zD1. We additionally investigate spatial variations in recent star-formation, depletion time, obscuration, and ionization conditions, and relate them to the spatial and velocity offsets observed among the different tracers. This approach allows us to identify which stellar, gas, and dust components are physically associated, to characterize the heterogeneous conditions within the system, and to examine its dynamical nature.

Our analysis begins with a detailed description of the observational data and reduction procedures (Sect.~\ref{sec:data}), followed by a characterization of the galaxy’s clumpy structure as traced by stellar, dust, and ionized and neutral gas components (Sect.~\ref{sec:clumpy structure}). We then describe our spectroscopic analysis methods and flux measurements (Sect.~\ref{sec:analysis} , details in the Appendix~\ref{appendix:analysis}). In Sect.~\ref{sec:discussion}, we present the derived physical properties and, in Sect.~\ref{sec:FINAL}, we finally discuss their implications for galaxy formation during the EoR, placing A1689-zD1 in the broader context of other high-redshift systems observed with JWST and ALMA, and predictions from the FirstLight simulations \citep{Ceverino2017, Ceverino2018}. Finally, we summarize our conclusions in Sect.~\ref{sec:conclusions}.

Throughout this work, we adopt a flat $\Lambda$CDM cosmology with $H_0=67.4$~km~s$^{-1}$~Mpc$^{-1}$, $\Omega_{\mathrm{m}}=0.310$ and $\Omega_{\Lambda}=0.69$ \citep{Planck2020}. For the adopted cosmology, at redshift $z\,=\,7.133$ the age of the Universe is 742~Myr and the intrinsic angular scale is $1\farcs0=5.3$~kpc. Considering a magnification of $\mu\,=\,4.14$, this corresponds to an intrinsic scale of $\sim$2.6~kpc. We use vacuum emission line wavelengths throughout the paper. All SFR estimates assume a Kroupa initial mass function (IMF; \citealt{Kroupa2001}), spanning stellar ages from 0 to 100\,Myr and are calibrated for solar metallicity, unless otherwise noted. All magnitudes are in the AB system.

\section{Observations, data calibrations and processing}\label{sec:data} 

\subsection{JWST observations}

A1689-zD1 was observed with JWST as part of the GO1 program ``Reionization and the ISM/Stellar Origins with JWST and ALMA (RIOJA)'' (PID 1840; PIs: J. Álvarez-Márquez and T. Hashimoto; \citealt{Hashimoto-RIOJA, Sugahara-RIOJA, Usui_RIOJA, RuiSHELLQs, Alex2025, RIOJA_Yi, Mawatari_RIOJA, Wataru_RIOJA}). The observations were obtained on 18 January and 15 February 2023 using NIRSpec IFS \citep{NIRSpec} and NIRCam imaging \citep{NIRCam}, respectively. The source is located at $\alpha_{\rm J2000}=13^{\mathrm{h}}11^{\mathrm{m}}29.6^{\mathrm{s}}$, $\delta_{\rm J2000}=-01^{\circ}20'30.2''$.

\subsubsection{NIRSpec integral field spectroscopy}\label{sec:NIRSpec observations}

The NIRSpec IFS observations adopted the G395M/F290LP grating/filter pair with a spectral resolution ($R$) of $R$\,$\sim$\,1000.  NIRSpec observations cover the observed wavelength range of 2.87--5.27\,$\mu$m, sampling the rest-frame 0.35--0.65\,$\mu$m at $z$\,$=$\,7.133. This spectral range includes strong optical lines such as \OiiAA, H$\beta$ and \OiiiAA. The observations were performed with a 4-point medium size cycling dither pattern, using the \texttt{NRSIRS2RAPID} readout mode. Each dither position had 14 groups and 1 integration. The total exposure time for the observations was 820 seconds. 

These NIRSpec observations are calibrated with the released version \texttt{1.16.0} of the JWST calibration pipeline \citep{Bushouse.H:2023}, using the context version \texttt{12.0.4} and context file \texttt{1238} of the Calibration Reference Data System (CRDS). In addition to the regular three stages of the pipeline, some modifications have been implemented to further improve the final-product data quality (e.g., \citealt{Marshall2023, Ubler2023, Perna2023}). First, we activate the \texttt{msa\_flagging} and \texttt{outlier\_detection} modules of the pipeline, which are skipped by default. Second, we correct the 1/f or `flicker' noise, which appears as vertical striping along the spatial axis of the detector images. To remove this pattern, we compute the sigma-clipping median of each column of the detector count-rate images. Then we subtract this median value from all the pixels in the same column \citep{Perna2023}. Third, we implement an outlier detection algorithm using sigma-clipping to generate a temporal bad and hot pixel mask from the count-rate detector images. If a pixel is detected as an outlier in at least 3 out of 4 dithers, it is marked as \texttt{`DO\_NOT\_USE'} in the data quality array. Finally, on the calibrated detector images, we perform additional sigma-clipping over the full detector after masking the real emission of our source. This step accounts for the identification and masking of the residuals from cosmic rays or snow balls that have not been previously corrected. 

We generate the final spectral cube using the \texttt{drizzle} algorithm \citep{Law_2023}. The data cube covers a field-of-view (FoV) of $4\farcs2\times3\farcs8$, with a spatial sampling of $0\farcs05\times0\farcs05$ per spaxel and a spectral sampling of $0.0018\,\mu$m. The spatial resolution is wavelength dependent, with the point spread function (PSF) full width at half maximum (FWHM) increasing from $0\farcs18$ at 3.03\,$\mu$m to $0\farcs28$ at 4.06\,$\mu$m (see Appendix~\ref{appendix1}). The spectral resolving power of the NIRSpec observations varies from $R\,\approx\,631$ at 2.87\,$\mu$m to $R\approx1340$ at 5.27\,$\mu$m \citep{jakobsen_near-infrared_2022}.

We measure and subtract the local background directly from the spectral cube. To do this, we define an annular aperture centered on the target, with an inner radius ($r_{\rm in}$=$1\farcs16$) large enough to exclude the source emission and an outer radius ($r_{\rm out}$=$1\farcs66$) encompassing a representative background region. Within this annulus, we calculate the background level as the median of the pixel values in each wavelength slice, and subtract it.

\subsubsection{NIRCam imaging} \label{sec:NIRCam observations}

A1689-zD1 was observed in six NIRCam bands: F115W, F150W, F200W, F277W, F356W and F444W. At redshift $z$\,$\sim$\,7.133, F115W, F150W and F200W cover the 0.12--0.27\,$\mu$m range, tracing the rest-frame UV continuum and capturing mainly the unattenuated emission from young, hot stars. The F277W and F356W filters cover the 0.30--0.49\,$\mu$m wavelength range, effectively sampling the Balmer break ($\lambda_{\rm rest}$=0.365\,$\mu$m). F444W covers 0.48--0.61\,$\mu$m, the rest-frame optical continuum, and H$\beta$\,+\,\OiiiAA\ emission lines.

The observations use a standard 4-point subpixel dither pattern with a single integration per dither. The F115W and F277W observations have an exposure time of 1031\,s, with 5 groups in \texttt{SHALLOW4} readout mode. The F150W and F444W observations have exposure times of 2104\,s, with 10 groups in \texttt{SHALLOW4} readout mode. The F200W and F356W observations have exposure times of 730\,s with 9 groups in \texttt{BRIGHT1} readout mode.

NIRCam data are calibrated following a custom strategy relying on the JWST calibration pipeline version \texttt{1.17.1} \citep{Bushouse.H:2023} and CRDS context \texttt{1321}. The custom calibration consist of snowballs and wisps removal adopting the strategy described in \citet{Bagley.M:2023} and a superbackground homogenization (including 1/f correction) following \citet{Perez-Gonzalez.P:2023, Perez-Gonzalez.P:2025}. All final mosaics are resampled to a common pixel scale of $0\farcs03$/pixel.

\subsection{ALMA observations} 

We retrieve public ALMA observations of A1689-zD1 from the ALMA archive. For this study, we use program 2015.1.01406.S and 2017.1.00775.S (PI: D. Watson) targeting the \Ciium\ and \Oiiium\ emission lines in ALMA Band 6 and 8, with total integration times of 7.8\,h and 3.4\,h, respectively. The data are calibrated with the ALMA pipeline implemented in Common Astronomy Software Applications (CASA), a software package for radio-interferometric data reduction \citep{CASA_2022}, by running the pipeline-generated script (\texttt{scriptForPI.py}) during quality assurance, without additional flagging.

The initial synthesized beam FWHM of these observations is $0\farcs28\times0\farcs24$ for \Ciium, and $0\farcs38\times0\farcs31$ for \Oiiium, using the \texttt{Natural} weighting scheme. We further apply weak weighting to obtain higher spatial resolution, and to achieve comparable beam sizes between the two observations. Specifically, we use the \texttt{Briggs} weighting scheme with robustness parameters of $0.7$ for \Ciium\  and $-0.7$ for \Oiiium\ line observations. This approach allows us to match the spatial structures seen in the JWST observations while maintaining the highest possible signal-to-noise ratio (S/N) for our analysis. The final synthesized beam FWHMs are $0\farcs28\times0\farcs23$ for \Ciium\   and $0\farcs27\times0\farcs21$ for \Oiiium, as measured by CASA. We create initial data cubes for the emission lines after subtracting the dust continuum emission using the \texttt{uvcontsub} task in CASA. Then, we use \texttt{tclean} to produce the final line data cubes with a fixed velocity width of $10\,{\rm km/s}$ per channel.

The dust continuum images are centered at rest-frame wavelengths of 90 and 163\,$\mu$m for the \Oiiium\ and \Ciium\ data cubes, respectively. We construct these images using the \texttt{tclean} task in multi-frequency synthesis (\texttt{mfs}) mode, carefully excluding channels containing line emission by masking $\pm\,3\sigma$ around each detected line, where $\sigma$ is the Gaussian dispersion derived from the CASA line-profile fits. We adopt \texttt{Briggs} weighting with robustness parameters of $0.7$ for 163\,$\mu$m,  and $0.5$ for 90\,$\mu$m. The PSFs of the continuum images correspond to the initial synthesized beams for the lines.

Both emission line data cubes and continuum images are deconvolved from synthesized beams during the \texttt{tclean} process, with cleaning performed down to two times the root-mean-square (RMS) levels measured from blank fields in each dirty image/cube. All ALMA data have a common pixel scale of $0\farcs04$/pixel.

\subsection{JWST astrometry} \label{sec:astrometry} 

The astrometric corrections for the NIRCam images and NIRSpec IFS cube are performed using the GAIA DR3 coordinate system \citep{GaiaCollaboration2023} and the NIRCam F444W filter as a reference frame. We do not implement any astrometric correction to the ALMA data, since the absolute astrometric accuracy of ALMA is comparable with that of GAIA, typically better than 20 mas under good phase calibration conditions \citep{ALMAHandbook2025}.

First, we calibrate the astrometry of the NIRCam F444W image using the only suitable GAIA DR3 star within the NIRCam FoV. The other stars were either not listed in the GAIA DR3 catalog or saturated in the F444W image. We measure the positional offset between the GAIA star and its F444W counterpart, and apply this shift to the image header.

For the remaining NIRCam filters, we use the GAIA-calibrated F444W image as our reference frame and measure the relative positional offset between each image and F444W using two compact point-like sources detected in all filters. These are the only common sources that are both unsaturated and sufficiently isolated from bright objects across all NIRCam images. The resulting relative astrometric accuracy among the NIRCam images is $\sim35$~mas.

We align the NIRSpec IFS cube to the astrometrically corrected F444W image, using the H$\beta$+\OiiiAA\ emission-line morphology as a reference. For A1689-zD1, these lines contribute approximately 60\% of the total F444W flux. We estimate this contribution by comparing the summed H$\beta$ and \OiiiAA\ fluxes measured from the NIRSpec cube (see \ref{tab:fluxes_aperture}) with the total F444W flux measured using the same aperture, chosen to encompass the full A1689-zD1 emission. Since the F444W morphology is dominated by these emission lines, the image provides a suitable reference for aligning the NIRSpec data. We therefore construct a H$\beta$+\OiiiAA\  emission-line map from the NIRSpec cube by combining the H$\beta$ and \OiiiAA\ emission, integrating the flux within $\pm\,3\sigma$ of the Gaussian fit to each line. We then measure the centroid of the brightest compact region (Clump C3; see Sects.~\ref{sec:UV} and \ref{sec:gas}) in both datasets using a 2D Gaussian fit with \texttt{photutils}. We apply this offset to correct the NIRSpec astrometry, achieving a final astrometric accuracy of $\sim40$~mas.

\subsection{PSF homogenization: matching JWST and ALMA's resolution} \label{sec:PSF_homogenization} 

Our analysis incorporates data from multiple instruments and filters, each with distinct spatial resolutions. The NIRCam observations have a common pixel scale of $0\farcs$03 across all bands. The PSF FWHM increases from $0\farcs$04 in the F115W image, up to $0\farcs$145 in the F444W image \citep{STScI_NIRCam_PSFs_2026}. The NIRSpec IFU cube has a spaxel size equal to $0\farcs$05. Its spatial resolution varies with wavelength, ranging from $0\farcs$18 for \OiiAA\  to $\sim\,0\farcs$20 for \OiiiAA\ ,  with a $0\farcs$015 difference between major and minor axes (see Appendix \ref{appendix1}). ALMA data has a pixel size of $0\farcs$04. The \Ciium\ and \Oiiium\ data were calibrated to have comparable beam sizes of $0\farcs28\times0\farcs23$ and $0\farcs27\times0\farcs21$, respectively. The corresponding continuum images have beam sizes of $0\farcs38\times0\farcs31$ for the 90\,$\mu$m image and $0\farcs28\times0\farcs24$ for 163\,$\mu$m. 

When studying the structure and spatial distribution of the emission at different wavelengths, we take advantage of the native resolution of each instrument and configuration (see Sect.~\ref{sec:clumpy structure}). However, flux comparisons from 1D spectra extracted within a given aperture require corrections for different spatial resolutions. To ensure a fair comparison, we homogenize the PSFs of all datasets by downgrading the resolution of NIRSpec and NIRCam to match that of ALMA. 

The ALMA and NIRSpec PSFs are not circular. We first circularize them by adopting the major axis size for both axes, removing ellipticity and avoiding the need to consider position angles. We then resample all datasets to a common pixel scale using \texttt{resize\_psf} from \texttt{photutils}. Next, we generate a matching kernel between the ALMA PSF and each of the JWST (NIRCam and NIRSpec) PSFs via the \texttt{create\_matching\_kernel} function in \texttt{photutils}. Finally, we convolve the NIRCam images and the NIRSpec cube with their respective kernels. Thus, we produce a second homogenized ALMA (\Oiiium\ and \Ciium) and JWST (NIRCam and NIRSpec) dataset, with all data sharing a common, circular, wavelength-independent PSF of $\sim\,0\farcs276$.

\subsection{Lensing model of A1689-zD1}\label{sec:lensing}

We adopt the recently updated gravitational lens model of Abell 1689 \citep{Fudamoto25}, which yields a total magnification of $\mu\,=\,4.14\pm0.36$, significantly lower than values used in previous studies ($\mu\,\sim\,9.3$; e.g., \citealt{Akins, Wong22, Bakx}). As a consequence, the derived intrinsic magnitudes and luminosities are systematically higher than those reported in previous works.

At the position of A1689-zD1, the lensing distortion is moderate, with an average spatial magnification of $\sim2$, and is not expected to significantly affect either the inferred morphology or the relative clump separations. We therefore assume a negligible shear term in our analysis, and the maps presented in this work correspond to the observed (lensed) spatial distribution of the emission. After correcting for magnification, $1\farcs0$ corresponds to $\sim$\,2.6~kpc at $z\,=\,7.133$, and this intrinsic physical scale is indicated in all maps. 

Throughout this work, we explicitly distinguish between lensed (observed) and intrinsic values.

\section{Clumpy stellar, gas and dust structure} \label{sec:clumpy structure} 

\begin{figure}[!h]
    \centering
        \begin{minipage}{\columnwidth}
        \centering
        \includegraphics[width=0.33\columnwidth]{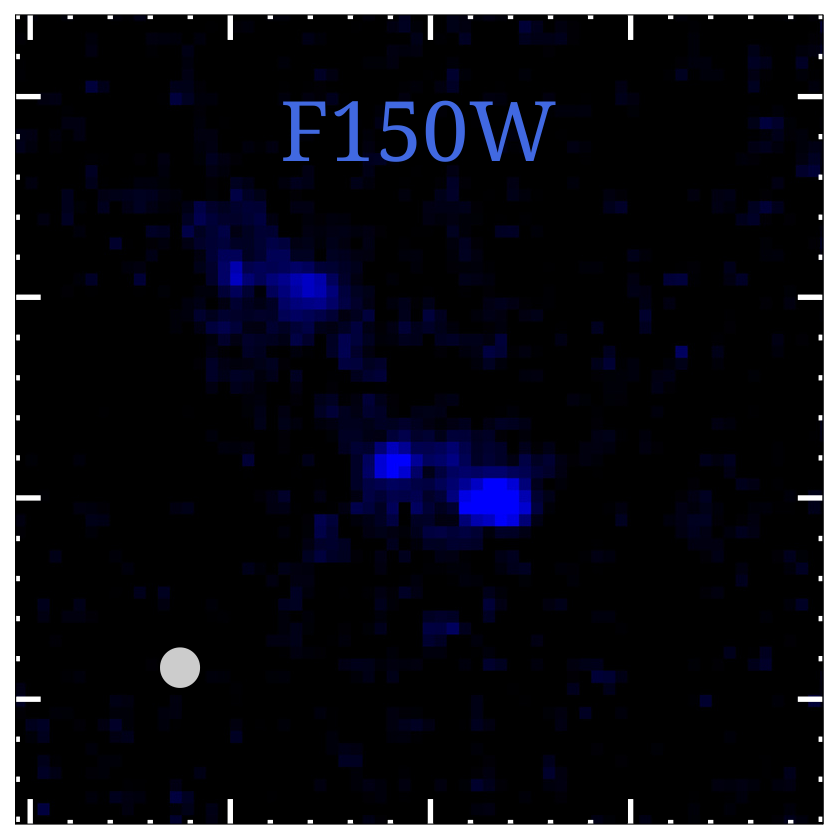}\hfill
        \includegraphics[width=0.33\columnwidth]{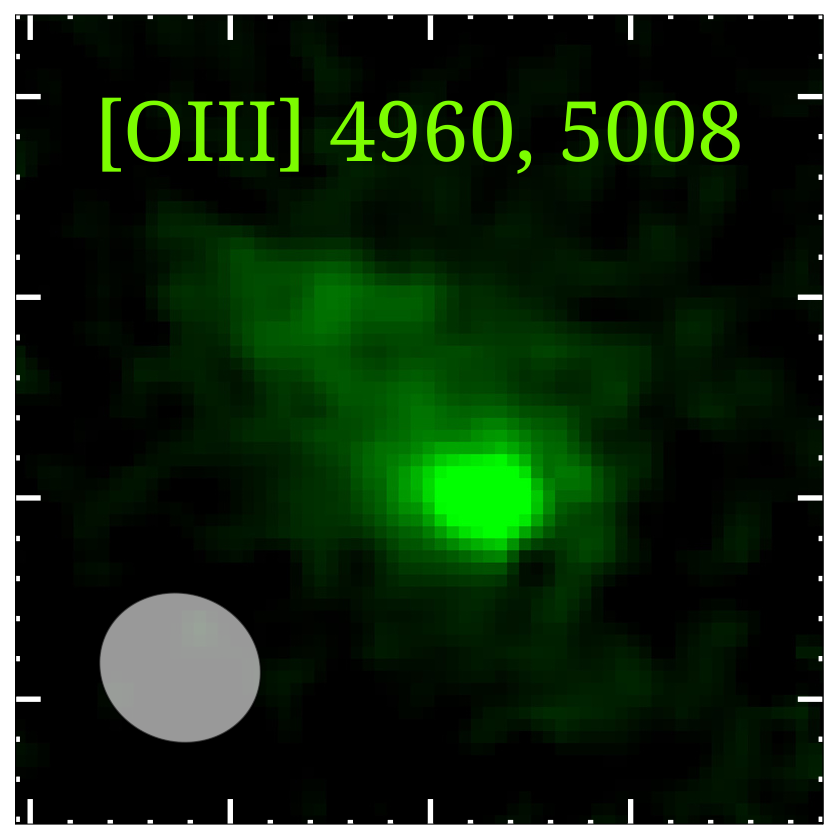}\hfill
        \includegraphics[width=0.33\columnwidth]{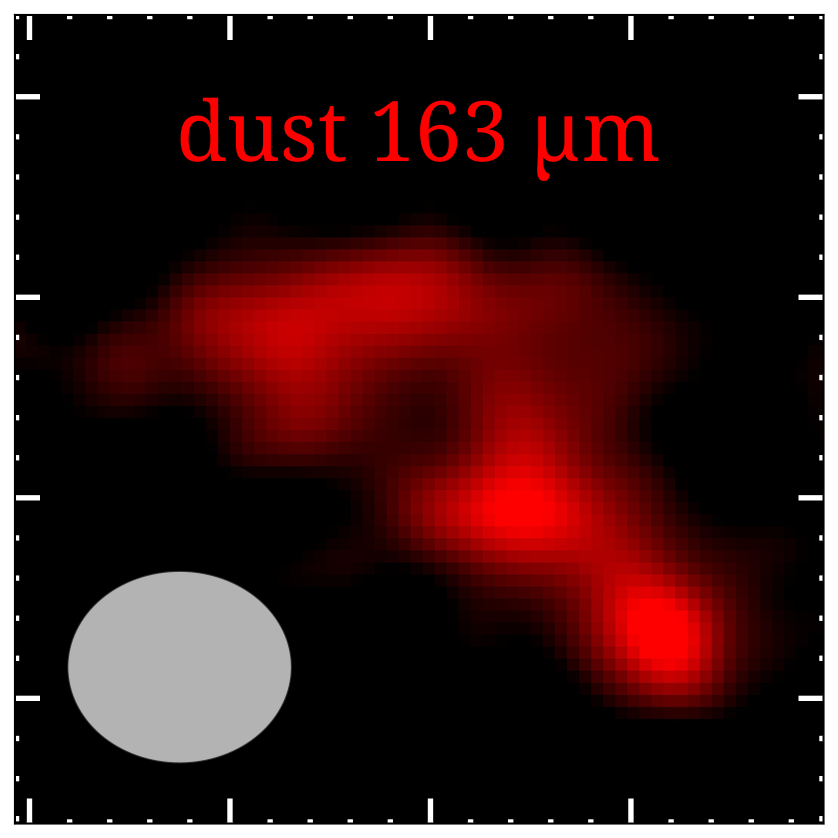}

    \vspace{0.02\columnwidth}

        \includegraphics[width=\columnwidth]{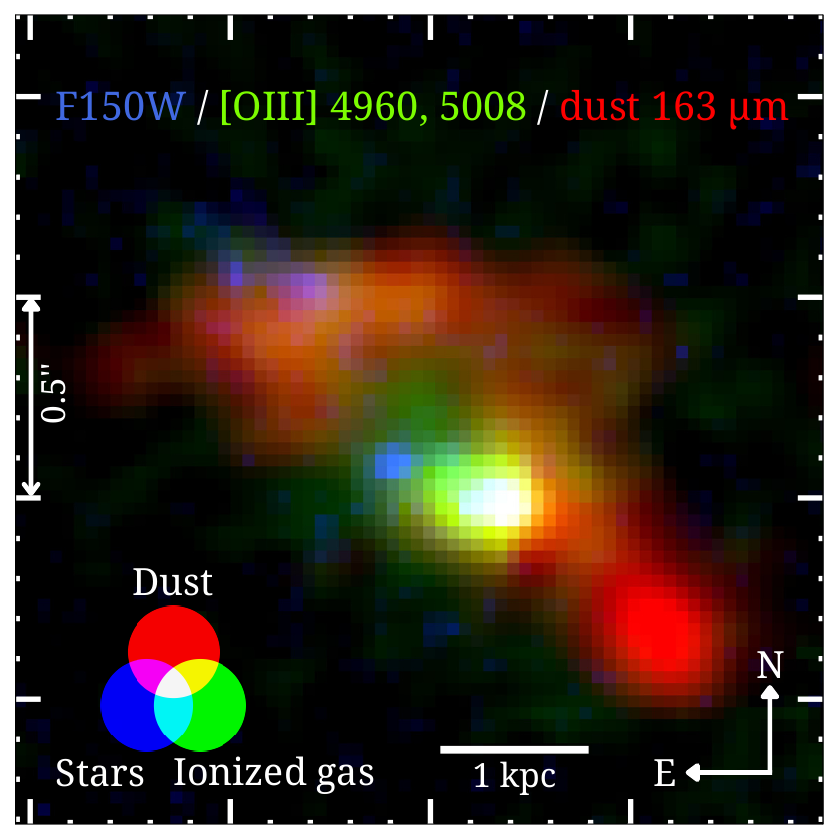}
    \end{minipage}

    \caption{Composite color image of A1689-zD1 combining the F150W (blue) NIRCam image, highlighting the UV emission; the integrated \OiiiAA\ lines (green) from NIRSpec, tracing the ionized gas emission; and the continuum 163\,$\mu$m emission (red) from ALMA, mapping dust continuum emission. Individual component images are shown in the upper panels. The gray ellipses represent the PSF FWHM of each observation. The axes correspond to the observed scale of the emission, while the intrinsic physical scale in kpc is provided for reference.}
    \label{fig:overview}
\end{figure}

The combination of JWST (NIRCam + NIRSpec) and ALMA high angular resolution data provides a comprehensive multi-wavelength view of the A1689-zD1 structure, illustrating its unobscured young stellar, ionized and neutral gas, and dust emission. Figure~\ref{fig:overview} presents a composite color image of the system. The NIRCam F150W image, colored in blue, traces the rest-frame ultraviolet, dominated by the unobscured young (<\,100~Myr) stellar emission. The NIRSpec \OiiiAA\ line map, colored in green, shows the ionized gas structure. The ALMA continuum emission at rest-frame 163\,$\mu$m, colored in red, traces the cold dust heated by the obscured star-formation. 

A1689-zD1 exhibits a complex, clumpy\footnote{The term `clump' is used throughout this work to describe visually bright and compact emitting regions. This definition is purely morphological, without implying any underlying physical or dynamical nature.} morphology across all tracers. The stellar and ionized gas emission extend over $\sim2.6\times2.6$~kpc$^{2}$, with the UV light distributed into two main groups separated by $\sim1.8$~kpc, both showing internal substructure. The ionized gas follows a more diffuse morphology, peaking near the central stellar component and extending toward the northeastern UV group. The dust continuum is detected both co-spatially with the stellar and ionized gas emission and in an additional, spatially offset component at $\sim1$~kpc to the southwest, which appears as the brightest component in the continuum map and may obscure the UV and gas emission in this region. To further characterize this system, we analyze each component separately in Sects.~\ref{sec:UV}, \ref{sec:gas}, and \ref{sec:dust}, and then combine these results to constrain the coevolution of stars, gas, and dust (Sect.~\ref{sec:coevolution}) in this system.

\subsection{Unattenuated young stellar clumps}\label{sec:UV}

\begin{figure}[ht]
\centering
\resizebox{\hsize}{!}{\includegraphics{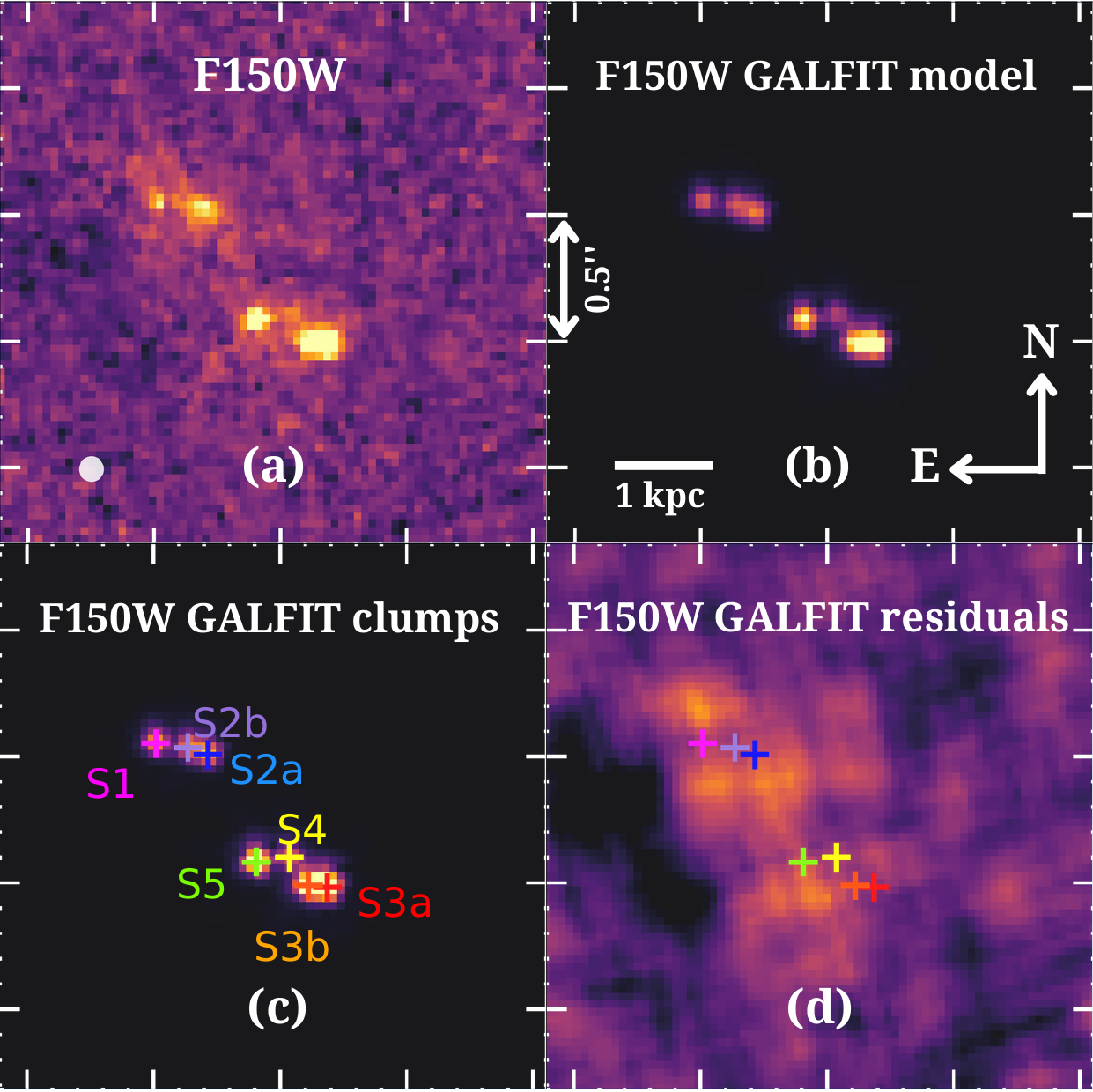}}
\caption{Characterization of the stellar clumps in A1689-zD1 based on the NIRCam F150W image. Panel (a) shows the observed F150W emission, while (b) presents the best-fit \texttt{GALFIT} model for this image, consisting of seven point-like components. The gray filled circle in panel (a) represents the PSF FWHM of the F150W filter, corresponding to the angular scale of the point-like sources. Panel (c) displays the centroid positions of the modeled UV clumps. Panel (d) shows the residual map, smoothed with a $7\times7$ boxcar kernel to enhance faint residual features; the centroids of the modeled clumps are overplotted for reference. The axes correspond to the observed (lensed) scale, while the intrinsic physical scale in kpc is also indicated.}
\label{fig:GALFIT}
\end{figure}

We use the NIRCam F150W image to trace the unobscured young stellar structure of A1689-zD1. At $z\,=\,7.133$ this filter probes rest-frame $\sim1845$\,\AA\ emission dominated by light from young ($<100$~Myr) stars. It also provides the best balance between S/N and spatial resolution among our UV observations (see Appendix~\ref{appendixNIRCam} for the full set of NIRCam images). Visual inspection of the F150W image (Fig.~\ref{fig:GALFIT}, panel a) reveals that the galaxy is composed of at least five UV clumps, arranged into two groups: one toward the northeast (S1, S2; hereafter “S” denotes stellar clumps) and another toward the southwest (S3, S4, S5). The largest projected separation is observed between S1 and S3, with an intrinsic distance of $\sim1.8$~kpc. Two clumps (S2 and S3) appear more extended, possibly indicating the presence of unresolved substructure; however, the current spatial resolution does not allow us to confirm this.

To model this morphology, we use \texttt{GALFIT 3.0.5} \citep{GALFIT}. Our model comprises seven point-like\footnote{Point-like sources are modeled using an empirical PSF (ePSF) constructed from stars within the NIRCam FoV. The F150W ePSF has a FWHM of $0\farcs05$, corresponding to 130 intrinsic pc.} components: the semi-extended clumps S2 and S3 are represented by pairs of closely spaced sources (S2a\,+\,S2b and S3a\,+\,S3b), while S1, S4, and S5 are each described by a single component. Since the clumps are unresolved at this resolution, we derive an upper limit on their intrinsic effective radius of $r_\mathrm{e}\,\lesssim\,65$~pc. We note that this modeling is intentionally restricted to the clumps, which capture the key structural information of the system, and does not include additional diffuse components. 

\begin{figure*}[!ht]
\centering
\includegraphics[width=17cm]{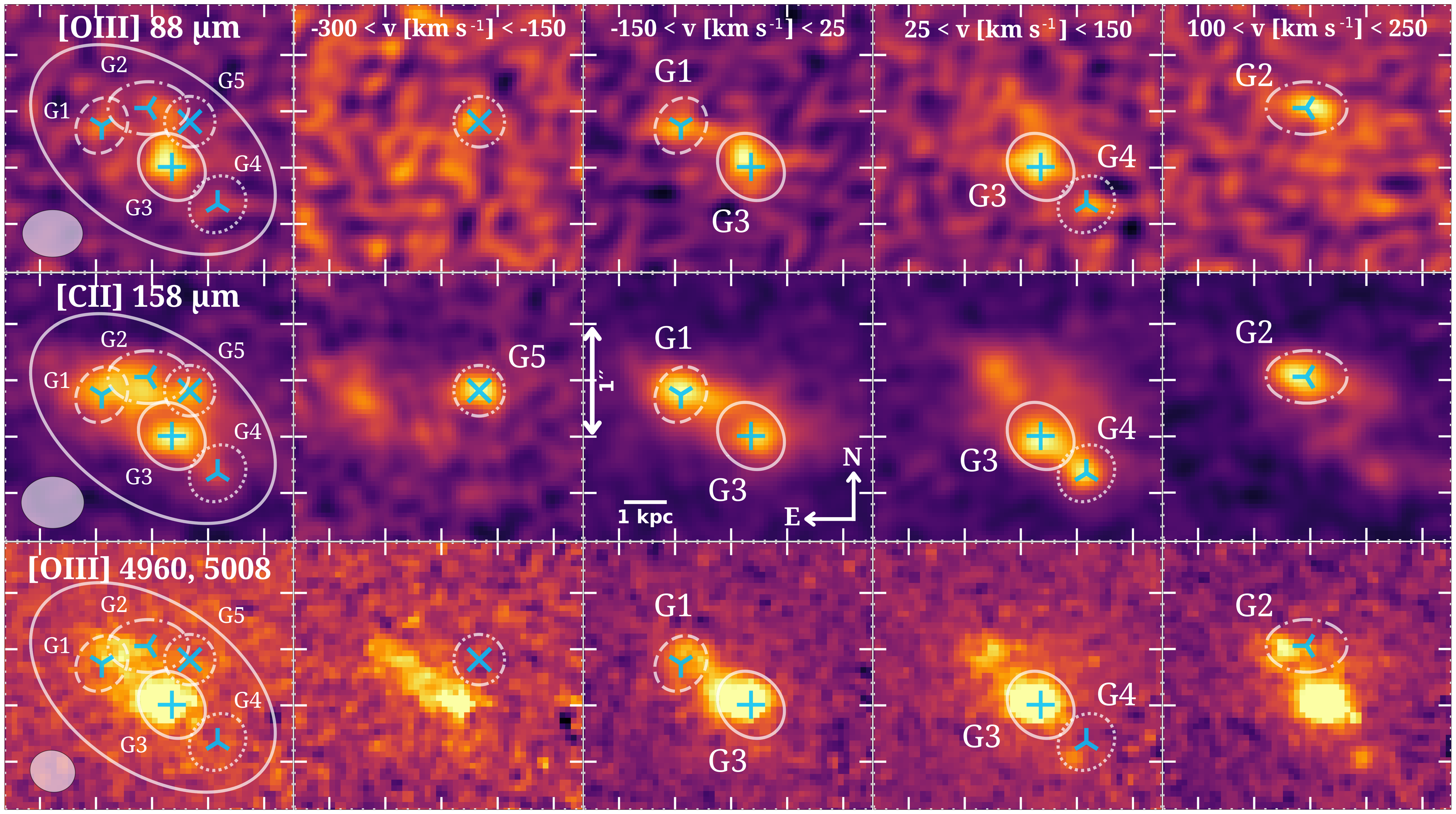}     
\caption{Ionized and neutral gas distribution in A1689-zD1. \textbf{Top:} \Oiiium\ emission. \textbf{Middle:} \Ciium\ emission. \textbf{Bottom:} NIRSpec \OiiiAA. Left panels show the velocity-integrated emission, while right panels display maps integrated over the velocity intervals used to define the individual gas clumps, G1-G5. The markers indicate the adopted clump centroids, and the ellipses show the apertures used for spectral extraction (Appendix~\ref{appendix:analysis}). The large ellipse in the left panels denotes the total aperture encompassing all the emission of the system. The gray filled circles indicate the PSF FWHM of each dataset. Given the velocity resolution of NIRSpec at \OiiiAA\ (about 290\,km\,s$^{-1}$), these images should be considered approximate and do not accurately show the velocity ranges isolated with ALMA.}
\label{fig:velocidades}
\end{figure*}

Figure~\ref{fig:GALFIT} presents the resulting \texttt{GALFIT} best-fit model (panel b), the centroid positions of the seven components (panel c), and the residual map (panel d). The residual map, obtained by subtracting the model from the data, is smoothed with a $7\times7$ boxcar kernel to enhance faint features. The centroids of the model components are overplotted to guide the comparison. The residuals show that the main clumpy structures are well reproduced by the model, while revealing additional extended emission not captured by the point-like components. Using \texttt{photutils} aperture photometry on the F150W image, the \texttt{GALFIT} model, and the residual map, we find that the modeled clumps and the extended residual emission account for $\sim35\%$ and $\sim65\%$ of the total UV flux, respectively (see Sect.~\ref{sec:coevolution}). This diffuse component is also observed in other NIRCam bands (see Appendix~\ref{appendixNIRCam}).

\subsection{Ionized and neutral gas clumps}\label{sec:gas} 

The \Ciium\ and \Oiiium\ emission lines provide complementary tracers of the neutral and ionized gas phases in high-redshift galaxies. We use \Ciium\ as a tracer of the neutral gas in A1689-zD1 \cite{Fudamoto25}, and ALMA \Oiiium\ and NIRSpec \OiiiA\ to probe the ionized gas component. The integrated emission maps (Fig.~\ref{fig:velocidades}, left panels) show that all these gas tracers peak at the location of the brightest UV clump (S3; see Sect.~\ref{sec:UV}), with extended emission toward the southwest, north, and northeast. This morphology is also seen in the NIRCam F444W image (Fig.~\ref{fig:NIRCam}), which is affected by contamination from H$\beta$\,+\,\OiiiAA\ emission.

To further investigate the gas distribution, we analyze the emission as a function of velocity using the ALMA data, whose spectral resolution ($10~\mathrm{km~s^{-1}}$) is substantially higher than that of NIRSpec (at the wavelength of \OiiiAA\ it is~$\sim290~\mathrm{km~s^{-1}}$). We therefore identify the gas clumps and define their velocity ranges exclusively from the ALMA \Oiiium\ and \Ciium\ emission lines. The detailed procedure used to identify the individual gas clumps is described in Appendix~\ref{appendix:gas_clumps}. Briefly, we inspect channel maps constructed in bins of $25~\mathrm{km~s^{-1}}$ and identify spatially distinct emission peaks at different velocity ranges. We retain a clump when its velocity-integrated emission is detected at $\mathrm{S/N}>5$ in at least one of the two ALMA tracers. Based on these criteria, we identify five gas clumps (G1--G5; hereafter, ``G'' denotes gas clumps). Four of them (G1--G4) are detected in both \Oiiium\ and \Ciium, while G5 is detected only in \Ciium. The S/N values measured for each clump are listed in Table~\ref{tab:centroids}.

The clumps span distinct velocity ranges and spatial locations (Fig.~\ref{fig:velocidades}). The zero-velocity reference is defined by the \OiiiA\ centroid measured in the total, integrated aperture. The most blue-shifted clump, G5, is detected only in \Ciium\ at $v\in[-300,-150]$~km~s$^{-1}$ toward the north, with no clear ionized gas counterpart. The remaining four clumps are detected in all tracers, indicating the presence of both neutral and ionized gas. Clump G1 is located in the northeast at $v\in[-150,25]$~km~s$^{-1}$, while G2 traces the reddest velocities in the north, at $v\in[100,250]$~km~s$^{-1}$. The brightest clump, G3, spans the broadest velocity range among the identified gas clumps, $v\in[-150,150]$~km~s$^{-1}$, and lies near the center of the system, coincident with the UV clump S3 and one of the brightest dust-continuum regions (D3; see Sect.~\ref{sec:dust}). The UV morphology of this region is complex, with S3 modeled as two closely separated point sources (Sect.~\ref{sec:UV}). Its broad velocity extent may therefore arise from multiple gas components associated with these UV sources. However, these components cannot be separated even in the ALMA data at the current spatial resolution, preventing us from determining whether G3 represents a single broad component or several unresolved components. Clump G4 is detected in the southwest at $v\in[25,150]$~km~s$^{-1}$. Compared to the other clumps, it is relatively faint in ionized gas while remaining prominent in neutral gas, suggesting different physical conditions or a higher level of obscuration.

The gas clump centroids are measured independently in \Oiiium\ and \Ciium\ using the initial emission-peak positions identified in the channel maps. We determine the centroids with the \texttt{photutils} routine \texttt{centroid\_sources} (see details in Apendix~\ref{appendix:gas_clumps}). The resulting positions are consistent between the two tracers for G1--G4, and we therefore adopt their average as the final clump centroids. For G5, the centroid is derived from \Ciium\ alone. These positions, together with the apertures used for the subsequent analysis of the clumps, are listed in Table~\ref{tab:centroids} and shown in Fig.~\ref{fig:velocidades}.

This complex gas structure is consistent with previous studies of A1689-zD1 \citep{Wong22, Knudsen2025}, which identify the same five clumps\footnote{In \citet{Knudsen2025}, the clumps are labeled as Violet (G5), Blue (G1), Green (G3), Yellow (G4), and Red (G2). We adopt the same color scheme for the spectra shown in Fig.~\ref{fig:spectra} to facilitate comparison.} at compatible velocities.

\subsection{Dust clumps}\label{sec:dust}

\begin{figure}[ht]
\centering
\resizebox{\hsize}{!}{\includegraphics{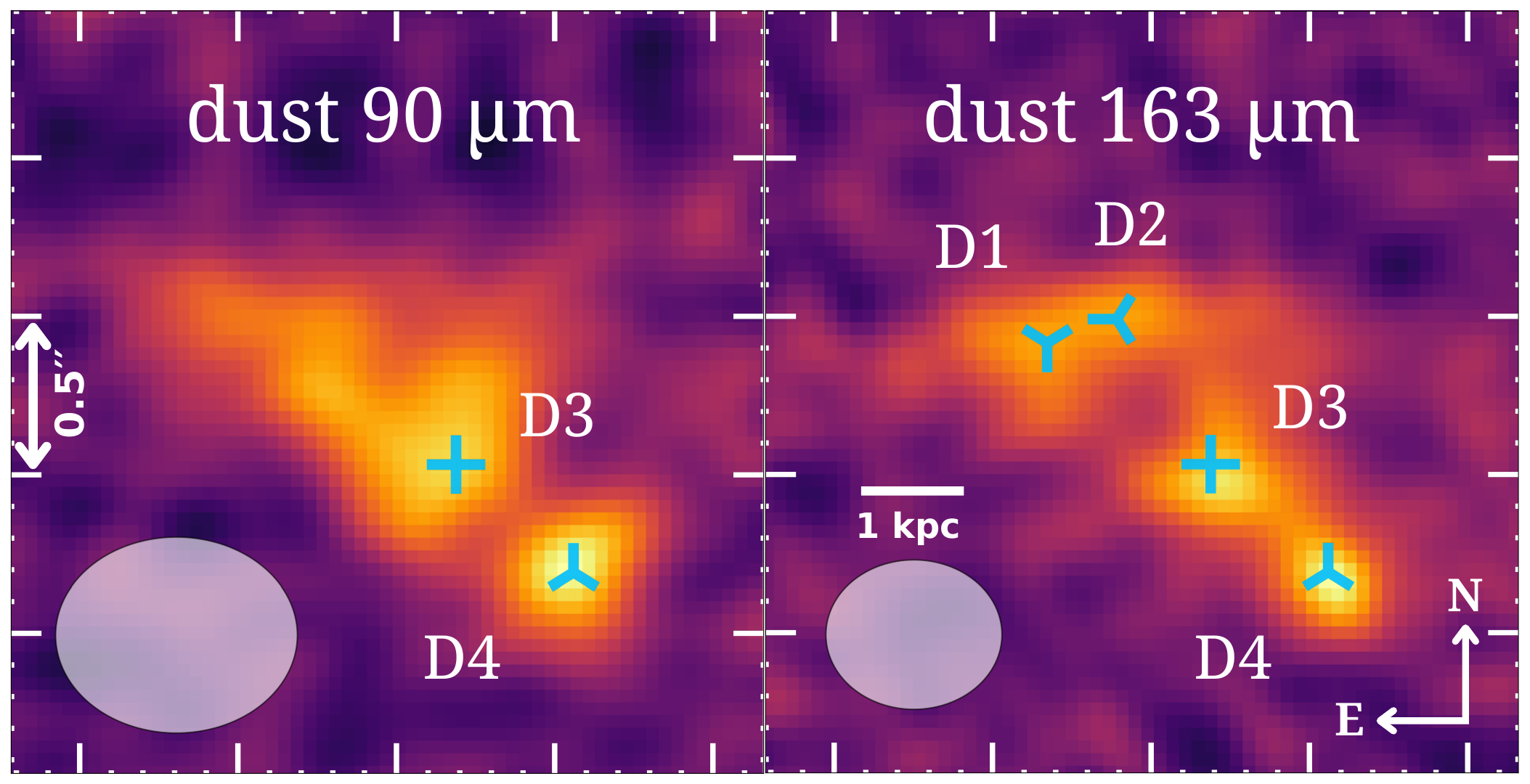}}    
\caption{Comparison between the two continuum ALMA detections at 90\,$\mu$m and 163\,$\mu$m. The centroids represent the average position of the clumps detected at the two wavelengths. The gray filled circles shows the PSF FWHM of each ALMA continuum map.}
\label{fig:dust}
\end{figure}

We trace the dust continuum component of A1689-zD1 with the ALMA 90\,$\mu$m and 163\,$\mu$m continuum maps (Fig.~\ref{fig:dust}), which reveal spatially extended emission at both wavelengths. We determine the spatial peaks of the emission using the \texttt{centroid\_sources} function from the \texttt{photutils} package.

In the 163\,$\mu$m continuum image (Fig. \ref{fig:dust}, right panel), we detect four significant emission peaks, D1--D4 (hereafter “D” denotes dust clumps). The brightest, D4, is located in the southwestern region, while D3 lies near the center of the system. D1 and D2 are found in the northern and northeastern regions, respectively. No significant emission is detected between the northern (D1--D2) and central (D3) regions, leaving a projected separation of 1.7~kpc and suggesting a dust-poor region, where stellar emission is detected. We also identify faint extended emission north of D3, spatially coincident with G5, although its low S/N of $\sim1.6$ prevents us from classifying it as a clump.

In the 90\,$\mu$m continuum map (Fig. \ref{fig:dust}, left panel), two robust peaks are identified, spatially coincident with D3 and D4. In both maps, D4 is the brightest dust component, located toward the southwest.  While faint emission is present toward the northern and northeastern regions, it is diffuse and detected at a low S/N~$\sim$1.8, and is further affected by the larger PSF at this wavelength. As a result, we cannot reliably distinguish additional compact components in these regions, and we do not classify them as independent clumps.

\subsection{Co-spatial distributions of the stellar, dust and gas clumps}\label{sec:coevolution}

\begin{figure}[ht]
\centering
\resizebox{\hsize}{!}{\includegraphics{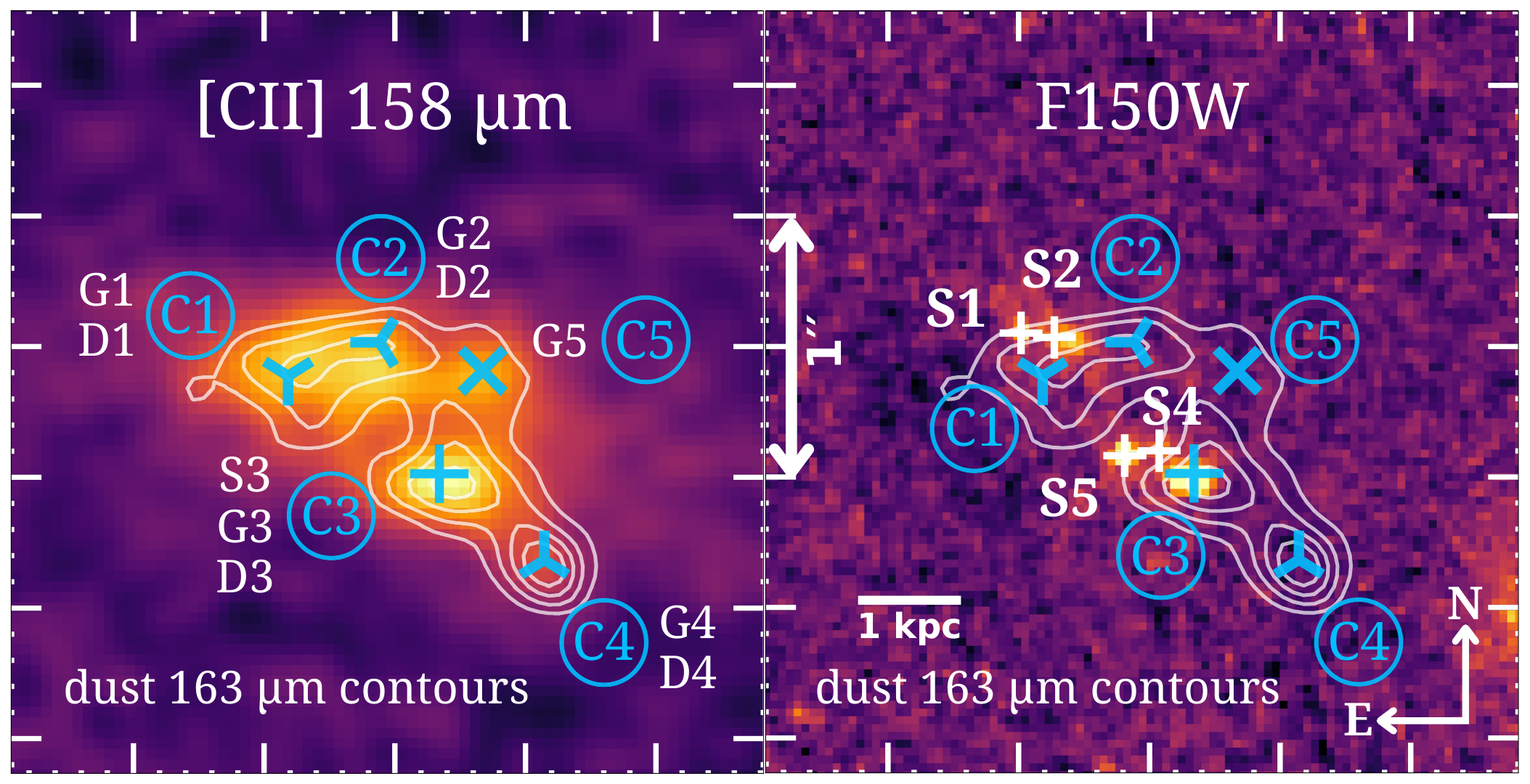}}
\caption{Comparison of the stellar, dust, and gas components in A1689-zD1. \textbf{Left:} Ionized gas versus dust emission. The \Ciium\ map is shown with ALMA 163\,$\mu$m dust-continuum contours overlaid (3, 4, 5, and 6\,$\sigma$). Given the partial spatial correspondence between structures identified in different tracers, we adopt a unified labeling scheme (C1--C5), defined from the average centroid of each component (blue markers). The original clump identifications from individual tracers are indicated for reference. \textbf{Right:} Stellar versus dust emission. The same ALMA 163\,$\mu$m contours are overlaid on the JWST/NIRCam F150W image. Stellar clump centroids, derived with \texttt{GALFIT} (Sect.~\ref{sec:UV}), are shown in white. Only clump C3 spatially coincides with its stellar counterpart (S3), while the remaining components show significant offsets.}
\label{fig:comparativa}
\end{figure}

Figure~\ref{fig:comparativa} presents a spatial comparison of the stellar, dust, and gas clumps in A1689-zD1. The left panel shows ALMA 163\,$\mu$m continuum contours (3, 4, 5, and 6\,$\sigma$) overlaid on the integrated \Ciium\ map, revealing a close spatial correspondence between dust and neutral gas. The emission peaks of the dust clumps (D1\,–\,D4) are co-spatial with the gas clumps (G1--G4), indicating that both tracers probe the same underlying ISM structure. In the following, we refer to these co-spatial components as C1--C4 (hereafter “C” denotes ISM clump). An additional clump (G5) is detected only in \Ciium, with dust detection not robust enough to be considered a clump. For consistency, we refer to this region as C5 in the following.

The right panel in Fig.~\ref{fig:comparativa} compares the dust 163\,$\mu$m continuum emission with the F150W image, tracing the unobscured stellar component.  Given the established correlation between dust and gas emission, this panel allows us to examine how the UV-emitting, stellar clumps relate to the ISM. In contrast to the spatial correspondence between dust and gas, only one clump (C3) shows a clear counterpart across all tracers, coinciding with the brightest UV clump (S3) and with the peak of both the dust (D3) and gas (G3) emission. This suggests that C3 likely represents the dominant mass concentration in the system. The remaining UV clumps lack clear dust and gas counterparts, while several gas-emitting regions show no associated UV emission, pointing to a significant degree of spatial decoupling between the stellar clumps and the ISM.

In the following sections, we perform a spatially resolved analysis of the ISM properties of A1689-zD1, and compare these with literature results and theoretical models to further constrain the nature and evolutionary state of the system.

\section{Spatially resolved properties of A1689-zD1}\label{sec:discussion} 

\subsection{Spectral extraction and analysis}\label{sec:analysis} 

We analyze the spatially resolved physical properties of A1689-zD1 using PSF-homogenized ALMA and NIRSpec IFU data (Sect.~\ref{sec:PSF_homogenization}). We extract aperture-corrected spectra for the five gas–dust clumps (C1--C5; Sect.~\ref{sec:coevolution}) and for the “total” , integrated system. Hereafter, “total” refers to the emission extracted from a single aperture encompassing the entire system, including any diffuse component not associated with the identified clumps, and therefore does not correspond to the sum of the individual clump contributions. The definition of the individual apertures are listed in Table~\ref{tab:centroids}, and shown in Fig.~\ref{fig:velocidades}. A detailed description of the aperture definition, spectral extraction, kinematic decomposition, and line fitting process is provided in Appendix~\ref{appendix:analysis}. In brief, we use the \Ciium\ line, which has the highest S/N, to define the kinematic structure, and apply it consistently to all other emission lines. This provides a common kinematic framework for isolating the emission from individual clumps and accounting for contamination from neighboring components, particularly in regions where their emission spatially overlaps (e.g., C1 and C2). Within this framework, emission-line fluxes and kinematics are derived through Gaussian fitting, allowing us to separate multiple velocity components associated with overlapping clumps. The fitted spectra are shown in Fig.~\ref{fig:spectra}, and the measured aperture-corrected fluxes are reported in Table~\ref{tab:fluxes_aperture}.

We detect \Oiiium, \Ciium, and \OiiiAA\ in all clumps except C5. \OiiAA\ is detected in C1, C2 and C3, and H$\beta$ is only detected in C2 and C3. We are able to decompose the \OiiAA\ doublet in the total aperture (Fig.~\ref{fig:OII_doublet}; Appendix~\ref{sec:line fitting}). In C5, only the \Ciium\ emission can be reliably attributed to the clump; the other lines are contaminated by neighboring components. We therefore include C5 only in analyses based on \Ciium.

Combining the spectroscopic measurements with NIRCam imaging and ALMA continuum data, we derive dust attenuation, star formation rates, ionization parameters, metallicities, and electron temperatures for each clump and for the integrated system. For the latter, we also derive an upper limit on the electron density. The resulting intrinsic quantities are listed in Table~\ref{tab:physical_properties_corrected} and discussed in the following sections.

\subsection{Dust attenuation} \label{sec:dust atenuation}
\begin{figure*}[!h]
\centering
\includegraphics[width=17cm]{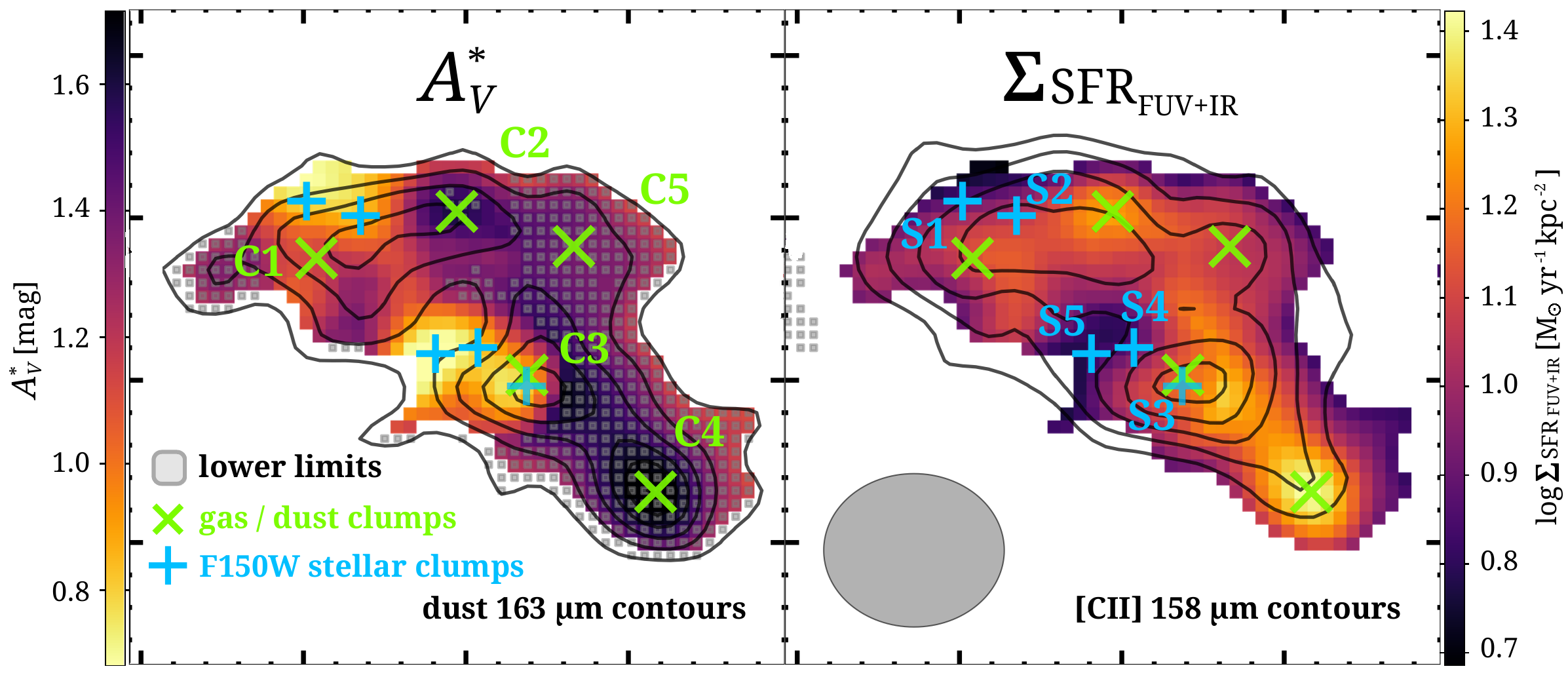}     
\caption{\textbf{Left:} Spatially resolved attenuation map (A$_V^{*}$) of A1689-zD1, derived from the IRX ratio using the F150W image and the ALMA 163\,$\mu$m continuum. The color scale shows the attenuation, while black contours trace the 163\,$\mu$m dust emission at 3, 5, 7, 9, 11, and 13\,$\sigma$. Cyan crosses mark the UV clumps identified in the NIRCam F150W image (S1--S5), and green crosses indicate the positions of the dust and nebular clumps (C1--C5). Grey shaded regions correspond to pixels where only 3\,$\sigma$ lower limits on the attenuation can be derived. \textbf{Right:} Spatially resolved star formation rate $\log{\Sigma\mathrm{SFR}_{\mathrm{FUV+IR}}}$ surface density map. Crosses are as in the left panel. Black contours show the \Ciium\ emission at 9, 12, 15, 18, and 21\,$\sigma$. The gray ellipse indicates the ALMA PSF at 163\,$\mu$m, which defines the effective resolution of both maps.}
\label{fig:Av_SFR}
\end{figure*}

A1689-zD1 remains one of the few galaxies at $z\,>\,7$ with confirmed dust detection, making it an interesting benchmark for studying dust properties in the early Universe (\citealt{michalowski_dust_2015, Watson, Bakx}). Dust attenuation is typically estimated from Balmer decrements, which require at least two detected Balmer lines. In our data, only H$\beta$ is detected in C2, C3, and the total aperture, while fainter Balmer lines remain undetected. As a result, we can only place lower limits on the nebular dust attenuation (A$_{V; \rm \, neb}$) in these three regions, by adopting an upper limit on the H$\gamma$ flux.

For clump C3, we measure H$\gamma$/H$\beta$\,$<$\,0.35. We adopt the Case B recombination ratio of 0.468 for $T_{\rm e}\approx10^4$~K and $n_{\rm e}\approx100~\mathrm{cm^{-3}}$, in agreement with the electron temperature and density derived in Sect.~\ref{sec:electron density and temperature}. Applying the Cardelli extinction law \citep{cardelli_relationship_1989} with $R_V$\,=\,$3.1$ (Milky Way), this yields a lower limit of A$_{V; \rm \, neb}$\,$>$\,1.8~mag. The lower limits derived for C2 and for the total aperture are not physically constraining, since their H$\gamma$/H$\beta$ upper limits are higher than the intrinsic Case B value, leaving C3 as the only region where the Balmer decrement provides a meaningful constraint.

A spatially resolved estimate of the dust attenuation is still required to correct the emission-line fluxes and the physical quantities derived from them. However, a spatially resolved SED-fitting analysis is not feasible with the available data. We therefore use the infrared-to-ultraviolet luminosity ratio (IRX,$\equiv,\log_{10}(L_{\rm IR}/L_{\rm FUV})$; \citealt{IRX}) as an independent tracer of FUV dust attenuation in star-forming galaxies \citep{meurer_dust_1999}. This approach provides a spatially resolved constraint on the balance between obscured and unobscured star formation across the galaxy, which we use to estimate the dust attenuation in regions where the Balmer decrement cannot be reliably measured. We convert IRX into $A_{\rm FUV}$ following Eq.~(5) of \citet{meurer_dust_1999} which provides the FUV dust attenuation (A$_{\rm FUV}$) from the IRX. Once we have the A$_{\rm FUV}$ map, we transform A$_{\rm FUV}$ to A$_{V}^{*}$\footnote{We refer to the stellar attenuation obtained from the IRX as  A$_{V}^{*}$ through the text. We use A$_{V;\rm \, neb}$ for the nebular extinction derived from the Balmer decrement.} following \cite{calzetti_dust_2000}.

We compute the $L_{\mathrm{IR}}$ from the ALMA 163\,$\mu$m continuum image, by normalizing and integrating the FIR model\footnote{We use the modified blackbody fit presented in \cite{Akins}. They fit a modified blackbody spectrum to ALMA continuum fluxes of bands 6, 7, 8 and 9, and assume that the dust temperature and emissivity index is the same across the entire system.} presented in \cite{Akins} for A1689-zD1 to the flux of each pixel of the map. The $L_{\mathrm{FUV}}$ map is derived from the NIRCam F150W image, corresponding to $\sim$1845\,\AA\ in the rest frame, which we adopt as a proxy for the far-ultraviolet (FUV) emission at this redshift. The image is convolved to the ALMA 163\,$\mu$m resolution and resampled to the same pixel grid (see Sect.~\ref{sec:PSF_homogenization}). We then derive the IRX, $A_{\rm FUV}$, and $A_V^{*}$ maps. In addition, we compute the integrated $L_{\mathrm{IR}}$, $L_{\mathrm{FUV}}$, IRX, and $A_V^{*}$ values for each clump and for the total aperture, as reported in Table~\ref{tab:physical_properties_corrected}.

The A$_{V}^{*}$ map (Fig. \ref{fig:Av_SFR})  reveals pronounced spatial variations in the stellar attenuation across A1689-zD1. In regions with no significant F150W detection, we derive 3\,$\sigma$ lower limits. The map includes the centroids of the stellar and gas–dust clumps, as well as the 163\,$\mu$m dust continuum contours, to facilitate a direct spatial comparison between components. We find attenuation values ranging from $\sim0.8$~mag in the brightest UV-emitting regions up to $\gtrsim1.8$~mag in the vicinity of clump C4. Regions of strong UV emission (e.g. S4 and S5) coincide with low attenuation areas, while peaks of dust continuum emission (e.g. C2 and C4) correspond to the most obscured ones. This spatial anti-correlation indicates a highly inhomogeneous dust distribution, where dust is concentrated in compact regions that significantly suppress the local UV emission.

For the clump-integrated apertures, the attenuation across the gas–dust clumps ranges from $A_V^*\,=\,0.82\pm\,0.08$~mag in C1 to the highest values in C4 ($A_V^*\,>\,1.22$~mag; Table~\ref{tab:physical_properties_corrected}). For clump C3, the IRX-based attenuation (A$_{V}^{*}=0.89\pm0.08$~mag) implies a nebular attenuation of A$_{V;\rm \, neb}=2.02\pm0.18$~mag when adopting the when adopting the stellar-to-nebular Calzetti relation ($E(B-V)_{\mathrm{stellar}}=0.44\,E(B-V)_{\mathrm{nebular}}$), consistent with the lower limit derived from the H$\gamma$/H$\beta$ ratio.

Similar spatial variations are increasingly reported in galaxies at $z\,>\,6$ such as COS-3018 ($z\,=\,6.85$; \citealt{scholtz_ga-nifs_2025}), MACS0416-Y1 ($z\,=\,8.3$; \citealt{MACS0416-Y1_Harshan}), or the lensed RELICS galaxy at $z\,=\,6.072$ \citep{GimenezArteaga2024}, where nebular attenuation spans A$_{V;\rm \, neb}\sim0$--2.5~mag. These galaxies also exhibit a spatial anti-correlation between UV and dust emission, consistent with our findings. More extreme cases, such as the proto-cluster core SPT0311–58 \citep{alvarez-marquez_mirijwst_2023, arribas_ga-nifs_2024}, show even larger variations, with attenuation reaching A$_{V; \rm \,neb}\sim\,5.8$~mag in the most obscured regions. Likewise, the REBELS-IFU sample ($z\,\sim\,6.5$--7.7) presents clumpy morphologies and spatial offsets of up to $\sim2$~kpc between UV and dust emission peaks, together with relatively low average stellar attenuation (A$_{V}^{*}\sim\,0.1$--0.6~mag; \citealt{Fisher2025, Rowland2025}). Taken together, these observations show that substantial spatial variations in dust attenuation and a decoupling between UV and dust emission are already common among galaxies in the first billion years of cosmic history. Our results for A1689-zD1 add to this picture, showing that its dust attenuation also varies significantly across individual star-forming regions and is closely linked to the spatially complex distribution of its UV and dust emission.

\subsection{Star formation and burstiness} \label{sec:star formation}

\subsubsection{Unobscured star formation and burstiness} \label{sec:burstiness}

The unobscured star formation in A1689-zD1 is traced by both the rest-frame FUV and the H$\beta$ line, which probe young stellar populations over different timescales. The FUV emission reflects the average star formation over the past $\sim$100~Myr, while H$\beta$ traces more recent activity within $\sim$10~Myr. H$\beta$ is detected in apertures C2, C3, and in the total aperture, and we also report 3\,$\sigma$ upper limits for C1 and C4.  

The SFR$_{\mathrm{H}\beta}$ is computed using the \citet{Murphy2011} calibration for H$\alpha$, converted to H$\beta$ assuming an intrinsic ratio of 2.86. For the total aperture, this yields $\text{SFR}_{\mathrm{H}\beta,\,\,Z=Z_{\odot}}=60\pm9$~M$_{\odot}$~yr$^{-1}$, before correcting for attenuation. Applying the IRX-based A$_V^*$ values, adopting $E(B-V)_{\mathrm{stellar}}=0.44\,E(B-V)_{\mathrm{nebular}}$ and the \citet{cardelli_relationship_1989} extinction law, we obtain $\text{SFR}_{\mathrm{H}\beta,\,\,Z=Z_{\odot}, \,\mathrm{corr}}=109\pm17$~M$_{\odot}$~yr$^{-1}$ for the total aperture. Among the individual clumps, C3 exhibits the highest SFR, $\text{SFR}_{\mathrm{H}\beta,\,Z=Z_{\odot}, \,\mathrm{corr}}=36\pm5$~M$_{\odot}$~yr$^{-1}$, corresponding to about 33\% of the total SFR of the system. Given that A1689-zD1 has a sub-solar metallicity (Sect.~\ref{sec:metallicity}), we compute a metallicity-corrected value by applying a factor of $\sim$1.7 appropriate for 0.29\,Z$_{\odot}$ \citep{Reddy2018}, obtaining $\mathrm{SFR_{H\beta,\,Z=0.29Z_{\odot},\,\mathrm{corr}}}=66\pm10$~M$_{\odot}$~yr$^{-1}$.This value derived assuming sub-solar metallicity is reported for completeness; throughout the following, all SFR tracers are computed assuming solar metallicity to ensure a consistent comparison  between them. 

We derive the FUV-based star formation rate (SFR$_{\mathrm{FUV}}$) using the calibration of \citet{Calzetti2012} and the measured $L_{\mathrm{FUV}}$ luminosity. For the total system, we obtain $\mathrm{SFR_{FUV}}=7.5\pm3.0$~M$_{\odot}$~yr$^{-1}$. We then correct this value for dust attenuation using the IRX-based $A_V^*$ estimate listed in Table~\ref{tab:physical_properties_corrected}, finding $\mathrm{SFR_{FUV,\,corr}}=62\pm24$~M$_{\odot}$~yr$^{-1}$. The SFR values for all clumps, corrected and uncorrected for attenuation, are listed in Table~\ref{tab:physical_properties_corrected}. 

The different timescales probed by the FUV and H$\beta$ tracers offer a way to investigate short-term variations in the star-formation history of A1689-zD1. The ratio between these two indicators, known as the burstiness parameter ($b=\mathrm{SFR_{H\beta,\,corr}} / \mathrm{SFR_{FUV,\,corr}}$), quantifies deviations from a constant star-formation history: values of $b\,>\,1$ indicate recent enhancement or a burst of star formation, while $b\,<\,1$ suggests a decline or suppression of recent activity. For the integrated system, we find that $\mathrm{SFR_{FUV,\,corr}}$ and $\mathrm{SFR_{H\beta,\,Z=Z_{\odot},\,corr}}$ are consistent within $2\sigma$ given the uncertainties in the calibrations and attenuation corrections, and yield a burstiness parameter $b=1.8\pm0.8$. This implies that the overall star-formation activity has increased over the past $\sim$100~Myr. 

On smaller scales, we find spatial variations. Clump C3 shows the highest burstiness value ($b=2.2\pm0.4$), consistent with ongoing or recent localized enhancements in star formation. In contrast, C1 and C2 exhibit lower ratios ($b\,<\,0.5$ and $0.9\pm0.3$), indicative of comparatively reduced SFR activity in the short time scales, with no clear evidence of a recent global burst.  

Such variations in burstiness are consistent with results from recent surveys of $z\,\sim\,7$ galaxies, which show that star formation at these epochs is highly stochastic. For instance, the BoRG-JWST survey finds a wide diversity in star-formation histories and ionizing properties among UV-bright galaxies \citep{RojasRuiz2025, Komarova2025}, supporting a picture in which star formation proceeds in short, fluctuating episodes. In comparison with other $z\sim6$--7 systems, such as MACS1149-JD1 \citep{Hashimoto2018, MACS1149-JD1-stiavelli_puzzling_2023, MACS1149-JD1-bradac_star_2024, MACS1149-Marconcini, MACS1149-JD1-alvarez-marquez_2024}, COS-3018 \citep{scholtz_ga-nifs_2025}, and CR7 \citep{Marconcini_CR7}, A1689-zD1 exhibits similarly large spatial variations in burstiness. In this context, the differences observed between clumps in A1689-zD1 can be interpreted as spatial variations in the recent star-formation history within a single system, consistent with a merger or interaction scenario (see Sect.~\ref{sec:FINAL}).

\subsubsection{Obscured and total star formation} \label{sec:obscured and total SFR}

The obscured star-formation component in A1689-zD1 is traced by the FIR continuum, which captures dust-reprocessed emission from young stars, allowing us to probe star formation that is largely hidden from UV and optical observations. The FIR-based SFR is derived from the total infrared luminosity, $L_{\rm IR}$, using the calibration of \citet{Murphy2011} for solar metallicities. For the integrated system we find $\mathrm{SFR_{IR}}=77\pm23~\mathrm{M_\odot~yr^{-1}}$.

To capture the total star-formation activity in A1689-zD1, we combine unobscured and obscured tracers. First, combining the rest-frame FUV and IR-based SFRs accounts for both components over longer timescales ($\sim$100~Myr). We compute $\mathrm{SFR_{FUV+IR}}=\mathrm{SFR_{FUV}} + \mathrm{SFR_{IR}}$, yielding a total of $\mathrm{SFR_{FUV+IR}} = 85 \pm 24~\mathrm{M_\odot~yr^{-1}}$. The high IR-to-UV ratio ($\sim$10) indicates that 90\% of the SFR is obscured by dust. Such high obscured fractions are consistent with recent studies of massive galaxies at $z\,\gtrsim\,6$. Surveys such as REBELS and ALPINE report dust-obscured star-formation fractions of $\sim$56--78\% and stellar-to-nebular attenuation ratios of $f \approx 0.5$, indicating rapid dust enrichment through supernovae and efficient grain growth in the interstellar medium \citep{Algera2025, tsujita25, Fisher2026}. In extreme cases such as REBELS-25, a dynamically cold disc galaxy at $z\,=\,7.31$, up to $\sim$90\% of the UV emission is obscured, with the FIR-emitting component spatially offset from the UV-bright regions \citep{Hygate2023, rowland_rebels-25_2024}, closely resembling what we observe in A1689-zD1.

We compute a hybrid tracer combining the observed H$\beta$ emission with the IR-based SFR following \citet{CatalanTorrecilla2015, Kennicutt2009, Calzetti2012}. This yields $\mathrm{SFR_{H\beta+IR}} = 137 \pm 24~\mathrm{M_\odot~yr^{-1}}$, which agrees within uncertainties with both the attenuation-corrected $\text{SFR}_{\mathrm{H}\beta,\,Z=Z_{\odot},\,\mathrm{corr}}$ and $\mathrm{SFR_{FUV+IR}}$.

We also estimate the total star-formation rate using the \Ciium\ emission line, which serves as an independent SFR indicator in high-redshift galaxies \citep{DeLooze2014, Schaerer2020}. Using the high-redshift calibration of \citet{DeLooze2014} for the \Ciium\ line, we obtain $\mathrm{SFR_{[CII]}} = 166 _{-100}^{+250}~\mathrm{M_\odot~yr^{-1}}$ for the integrated system. The large uncertainty reflects the $\sim$0.4~dex intrinsic scatter in the \Cii--SFR relation, which limits the precision of SFR measurements for individual clumps, but makes it also consistent with the other estimates.

Overall, the total SFR of A1689-zD1 is $\sim$60--170~M$_\odot$~yr$^{-1}$, with good agreement between FUV+IR, H$\beta$, and \Ciium. However, this consistency breaks down on kpc scales, where the different tracers reveal significant spatial variations in the distribution of star formation. From the UV analysis (Sect.~\ref{sec:UV}), the identified clumps contribute only $\sim35\%$ of the total FUV emission, with the remaining fraction arising from a diffuse extended component (see the residual emission in panel (h) of Fig.~\ref{fig:GALFIT}). A similarly diffuse distribution is inferred from the \Ciium-based SFR, for which the individual clumps account for only $\sim30\%$ of the total integrated value. In contrast, the IR-derived SFRs are more strongly concentrated within the clumps, which contribute to $\sim80\%$ of the total emission.

These differences in the spatial distribution of the SFR tracers are also observed in other well-studied $z\sim6$--7 systems, such as MACS1149-JD1 \citep{Hashimoto2018, MACS1149-JD1-stiavelli_puzzling_2023, MACS1149-JD1-bradac_star_2024, MACS1149-Marconcini, MACS1149-JD1-alvarez-marquez_2024}, COS-3018 \citep{scholtz_ga-nifs_2025}, and CR7 \citep{Marconcini_CR7}. What makes A1689-zD1 stand out from these galaxies is its systematically higher SFR and dust content. These systems are relatively dust-poor, with $A_V\approx0$--0.2\,mag in CR7 and MACS1149-JD1. In contrast, A1689-zD1 is a luminous infrared galaxy (LIRG; $L_{\rm IR}=5.2\times10^{11}\,L_\odot$) with a total SFR of $137\pm24\,M_\odot\,\mathrm{yr}^{-1}$ (from the hybrid H$\beta$+IR indicator) and a dominant obscured component (IR-to-UV ratio $\sim$10). This combination of high star-formation activity and substantial dust obscuration suggests a distinct, dust-enshrouded mode of star formation, already in place during the EoR.

\subsubsection{Star formation surface density} \label{sfr density}

We present a spatially resolved SFR$_{\mathrm{FUV+IR}}$ density map\footnote{We first derive the corresponding $\mathrm{SFR}_{\mathrm{IR}}$ and $\mathrm{SFR}_{\mathrm{FUV}}$ maps using the already mentioned calibrations, from the $L_{\mathrm{IR}}$ and $L_{\mathrm{FUV}}$ maps used to derive the A$_V^\ast$ distribution in Sect.~\ref{sec:dust atenuation} (see Fig.~\ref{fig:Av_SFR}). The total SFR map is then obtained as the pixel–by–pixel sum of these two components, yielding the $\Sigma{\mathrm{SFR}}_{\mathrm{FUV+IR}}$ distribution. This map is converted into physical units of $\mathrm{M_\odot~yr^{-1}~kpc^{-2}}$ by adopting the luminosity distance corresponding to $z\,=\,7.133$ and by computing the physical area associated with each ALMA pixel. The area was corrected for the effect of gravitational lensing by dividing by $\sqrt{\mu}$.}, $\Sigma_{\mathrm{SFR}}$ (see Figure \ref{fig:Av_SFR}). We find that the region with the highest A$_V^*$ (C4, A$_V^*\,>\,1.22$~mag), also exhibits the highest SFR density, highlighting its prominent role in the overall star formation activity of the system. C3, the region with larger burstiness in the system, also correspond to high SFR surface densities ($b=2.2\pm0.4$, $\log\Sigma_{\mathrm{SFR}}\sim1.3$). A clear correlation is observed between the gas and dust clumps and the peaks of star formation activity, as expected given that the SFR is dominated by the infrared emission. We additionally overlay the \Ciium\ contours and find that the brightest \Cii-emitting regions are co-spatial with the locations of maximum SFR surface density, in agreement with the SFR values inferred from this tracer.

The resolved $\Sigma_{\rm SFR}$ map reveals the highly heterogeneous distribution of star-forming activity in A1689-zD1, where intense obscured growth is concentrated within discrete clumps. These ranges are consistent with the starburst regime observed in other dusty systems at high redshift. For instance, the clumpy structure of GN20 ($z \sim 4$) shows multiple CO and dust peaks with similarly elevated densities \citep[$\log\Sigma_{\mathrm{SFR}}\sim1.3$--$2.0$;][]{Hodge2012}, while the protocluster core SPT0311--58 ($z \sim 6.9$) hosts more extreme conditions, with individual kpc-scale clumps forming stars at rates of $100-400$~$M_{\odot}$~yr$^{-1}$  \citep{Spilker2022}. This configuration is also aligned with interaction-driven assembly, as seen in other complex systems such as COS-3018 \citep{scholtz_ga-nifs_2025}, HZ10 \citep{Jones_ga-nifs}, and B14-65666 \citep{B14-Jones, CARLOTA-B14, Sugahara-RIOJA}. In these objects, tidal forces trigger localized gas compression, leading to the observed spatial decoupling between FUV and IR-traced star formation. A1689-zD1 follows this trend, with its $\Sigma_{\rm SFR}$ peaks closely tracing the neutral gas and obscured dust reservoirs.

\subsection{Ionized gas diagnostics and physical conditions} \label{sec:ISM diagnostics}

We combine our NIRSpec R1000 and ALMA measured line fluxes (see Table \ref{tab:fluxes_aperture}) to derive the following key diagnostic line ratios:
\begin{align*}
    \mathrm{R2} &= [\mathrm{O\,\textsc{ii}}]\,3727,3730\,\text{\AA} \,/\, \mathrm{H}\beta \\ 
    \mathrm{R3} &=  [\mathrm{O\,\textsc{iii}}]\,5008\,\text{\AA} \,/\, \mathrm{H}\beta \\    
    \mathrm{R23} &= ([\mathrm{O\,\textsc{iii}}]\,4960,5008\,\text{\AA} + [\mathrm{O\,\textsc{ii}}]\,3727,3730\,\text{\AA}) \,/\, \mathrm{H}\beta   \\
    \mathrm{O32}  &= [\mathrm{O\,\textsc{iii}}]\,4960,5008\,\text{\AA} \,/\, [\mathrm{O\,\textsc{ii}}]\,3727,3730\,\text{\AA} \\
    \mathrm{O33} &=  [\mathrm{O\,\textsc{iii}}]\,88\,\mu \mathrm{m} \,/\,[\mathrm{O\,\textsc{iii}}]\,5008\,\text{\AA}  \\
    \mathrm{O22} &=  [\mathrm{O\,\textsc{ii}}]\,3730\,\text{\AA} \,/\, [\mathrm{O\,\textsc{ii}}]\,3727\,\text{\AA}   
\end{align*}
The emission line ratios and their associated uncertainties are listed in Table~\ref{tab:ratios_updated}. We correct R2, R23, O32, and O33 for dust attenuation using the IRX-based A$_V^*$ values for each aperture (see Table~\ref{tab:physical_properties_corrected}), adopting $E(B-V)_{\mathrm{stellar}} = 0.44\,E(B-V)_{\mathrm{nebular}}$ and the \citet{cardelli_relationship_1989} extinction law for each line. The R3 and O22 ratio are not corrected for dust attenuation, as they involve lines at close wavelengths, making the correction negligible. 

\begin{table*}[!h]
\caption{ISM diagnostic ratios derived for each of the clumps, corrected for attenuation using the IRX-derived A$_{V}^{*}$ converted to nebular and then for each line from Table \ref{tab:physical_properties_corrected} for each aperture.}
\label{tab:ratios_updated}
\centering
\begin{tabular}{ccccccc}
\hline
\hline
\multirow{2}{*}{Line Ratio}  & \multicolumn{6}{c}{Flux Ratio}                                                                                    \\ \cline{2-7} 
                             & C1                 & C2              & C3              & C4                  & C5             & TOTAL A1689-zD1    \\ \hline
$\log_{10}$R2                           & \textgreater\,0.48 & $0.53\pm0.14$   & $0.16\pm0.09$   & \textellipsis       & \textellipsis  & $0.36\pm0.09$    \\
$\log_{10}$R3 $^{*}$                    & \textgreater\,0.90 & $0.82\pm0.10$   & $0.82\pm0.05$   & \textgreater\,0.48  & \textellipsis  & $0.80\pm0.07$   \\
$\log_{10}$R23                          & \textgreater\,1.13 & $1.08\pm0.10$   & $1.01\pm0.06$   & \textellipsis       & \textellipsis  & $1.02\pm0.07$   \\
$\log_{10}$O32                          & \textgreater\,0.54 & $0.41\pm0.17$   & $0.77\pm0.11$   & \textellipsis       & \textellipsis  & $0.55\pm0.11$   \\
$\log_{10}$O33                          & $-0.37\pm0.03$     & $-0.43\pm0.05$  & $-0.56\pm0.02$  & <$-0.57$            & \textellipsis  & $-0.57\pm0.03$  \\ 
O22 $^{*}$                   & \textellipsis      & \textellipsis   & \textellipsis   & \textellipsis       & \textellipsis  & $1.31\pm0.55$   \\
H${\gamma}$ / H${\beta}$ & \textellipsis     & \textless\,0.83  & \textless\,0.35 & \textellipsis       & \textellipsis  & \textless\,0.60 \\ \hline
\end{tabular}
\tablefoot{($^{*}$) Ratios not corrected for dust attenuation, as they involve emission lines at nearby wavelengths. For clump C4, attenuation-corrected quantities are not reported (except O33), since the lower limit on $A_V^*$ leads to unconstrained values when combined with upper or lower limits in the line fluxes.}
\end{table*}

\subsubsection{Electron temperature and density}\label{sec:electron density and temperature}

The physical conditions of the ionized interstellar medium are characterized by the electron temperature ($T_e$) and density ($n_e$), which regulate its cooling, ionization, and emission-line properties. Therefore, these quantities can be constrained through emission-line diagnostics, with optical and FIR tracers probing complementary regimes of the ionized gas. In particular, the \OiiAA\ doublet is widely used to probe electron densities in the range $\sim10$--$10^{4}$~cm$^{-3}$, due to the different critical densities of its components \citep{isobe_redshift_2023}. Similarly, ratios involving \Oiii\ transitions are sensitive to the thermal state of the gas, although they can be affected by degeneracies between $T_e$ and $n_e$. The combination of optical and FIR tracers therefore enables a multi-phase characterization of the ISM, which has become a hot topic of discussion in the study of high-redshift galaxies \citep[e.g.,][]{Harikane2025, Usui_RIOJA, Alex2025}.

{We first estimate $n_{\rm e}$ using the \OiiAA\ doublet measured in the total aperture. Although the doublet is not fully resolved with the JWST/NIRSpec $R\sim1000$ grating, we are able to decompose its two components in the integrated spectrum (Fig.~\ref{fig:OII_doublet}; Appendix~\ref{sec:line fitting}). The resulting ratio, $\mathrm{O22}=1.31\pm0.55$, corresponds to an electron density of $n_{\rm e}=131^{+1097}_{-130}$~cm$^{-3}$ according to \texttt{PyNeb}. However, because of the large uncertainty in the doublet ratio, this estimate provides only a weak constraint on the electron density. It is nevertheless consistent within its uncertainties with the independent FIR upper limit of $n_{\rm e}<260$~cm$^{-3}$ derived from the \Oiii~52\,$\mu$m/\Oiiium\ ratio by \citet{killi_solar_2023}. Since the optical and FIR diagnostics may probe gas at different characteristic densities, their comparison should be interpreted with caution. FIR lines are generally sensitive to lower-density gas ($n_{\rm crit}\sim10^2$--$10^3$~cm$^{-3}$), whereas optical tracers such as \Oii\ preferentially probe denser ionized regions. We therefore adopt $n_{\rm e}<260$~cm$^{-3}$ as a conservative upper limit in the following analysis.

We then estimate $T_{\rm e}$ using the optical-to-FIR O33 ratio for each clump and the whole system. The observed line ratios, corrected for dust attenuation (Table~\ref{tab:ratios_updated}), are compared with the predictions from \texttt{PyNeb} over the temperature range $T_{\rm e}=8$--$50\times10^{3}$~K. We explore electron densities from $10$ to $260$~cm$^{-3}$, adopting $n_{\rm e}<260$~cm$^{-3}$ as constrained by the \Oii\ doublet above.

\begin{figure}[ht]
\centering
\resizebox{\hsize}{!}{\includegraphics{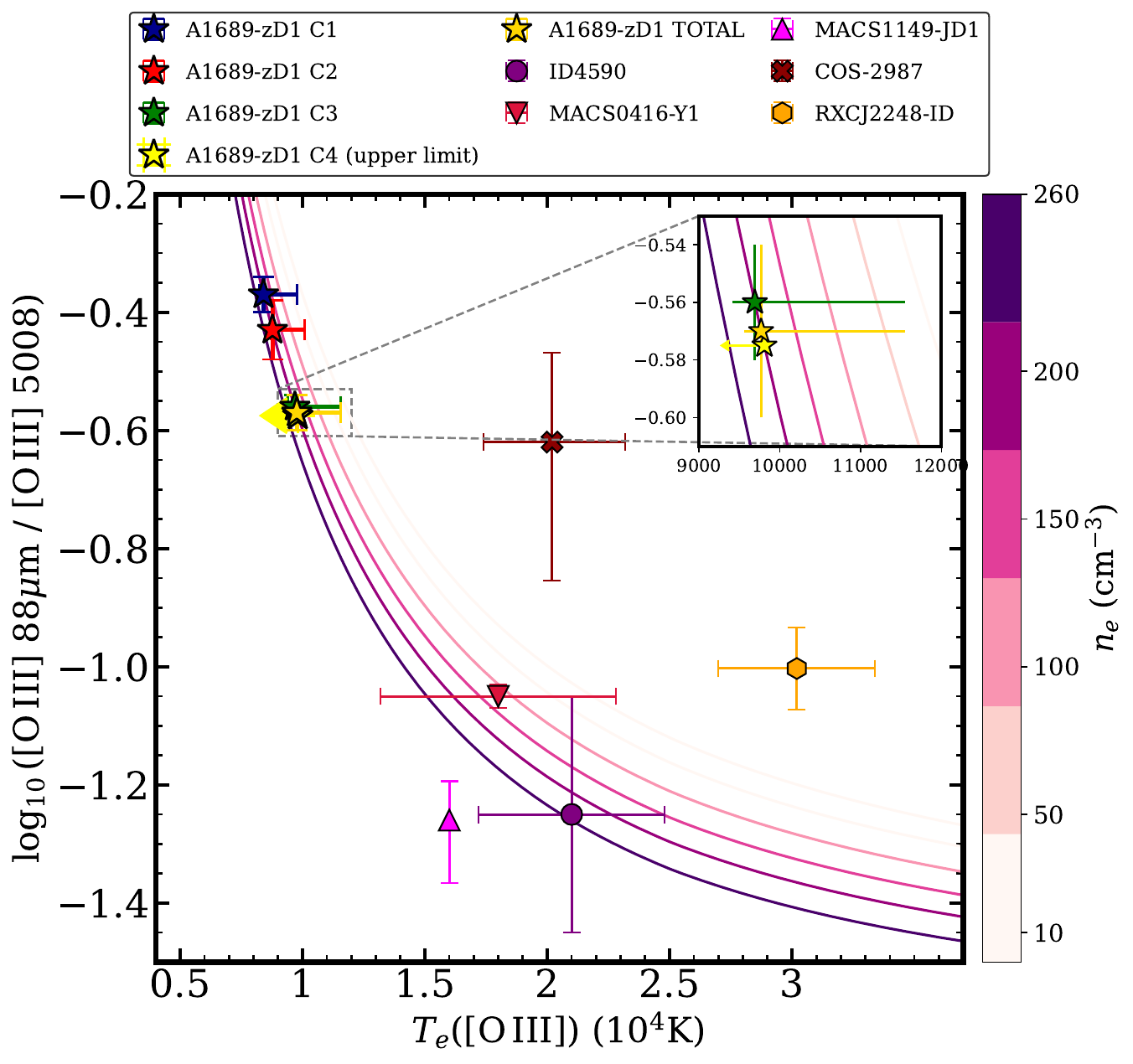}}
\caption{Spatially resolved electron temperature $T_e$ measurement for A1689-zD1 via the \Oiiium\ / \OiiiA\ line ratio enabled by JWST and ALMA. The theoretical line ratio is obtained as a function of electron temperature $T_e$  for a range of electron densities from 10 to 260~cm$^{-3}$, calculated with the nebular emission code \texttt{PyNeb}. We include the values obtained by \citet{SEIJI_SMACS}, \cite{MACS1149-JD1-stiavelli_puzzling_2023}, \citet{MACS0416-Y1_Harshan}, \citet{Alex2025} and \citet{Usui_RIOJA} for comparison.}
\label{fig:densities}
\end{figure}

The results are shown in Fig.~\ref{fig:densities} and listed in Table \ref{tab:physical_properties_corrected}. The electron temperature is broadly uniform across the system, with $T_{\rm e} \lesssim 10^{4}$~K. C1 and C2 show slightly lower values ($T_{\rm e} \sim 8.6\times10^{3}$~K), while C3 is consistent with the integrated value ($T_{\rm e} \sim 9.7\times10^{3}$~K), as expected given that it dominates the total \Oiii\ emission. For C4, only an upper limit can be derived, which remains fully consistent with the global range.

The electron density places A1689-zD1 at the low end of the observed redshift evolution ($n_{\rm e} \propto (1+z)^{1.2}$; \citealt{isobe_redshift_2023}). Our value is significantly below those typically found in $z \sim 7$--9 galaxies ($n_{\rm e} \sim 500$--$1000$~cm$^{-3}$; e.g. \citealt{MACS1149-JD1-stiavelli_puzzling_2023}), and instead indicates a more extended and diffuse ionized medium \citep{Usui_RIOJA}. This is consistent with the fact that we find no evidence for strong ISM stratification in A1689-zD1. $T_{\rm e}$ is remarkably uniform across the resolved clumps, and optical and FIR density tracers are consistent within uncertainties. This contrasts with scenarios where clumpy morphologies necessarily imply multi-phase, stratified ISMs due to differing critical densities of emission lines \citep{Harikane2025}. This behavior is likely linked to its relatively extended structure compared to more compact, stratified systems such as COS-2987 and RXCJ2248-ID \citep{Usui_RIOJA, Alex2025}. Instead, A1689-zD1 shows that morphological clumpiness does not directly translate into physical stratification.

\subsubsection{Metallicity} \label{sec:metallicity}

We derive gas-phase oxygen abundances\footnote{The oxygen abundances are converted to metallicity using the solar reference values $12 + \log(\mathrm{O/H})_\odot = 8.69$ \citep{asplund_chemical_2021}.} using the $\mathrm{R23}$, $\mathrm{R3}$, and $\mathrm{O32}$ line ratios (Table~\ref{tab:ratios_updated}), which probe the relative strengths of oxygen emission lines and are sensitive to both metallicity and ionization conditions \citep{kewley_understanding_2019}. We adopt the empirical metallicity calibrations of \citet{sanders_aurora_2025}, which are specifically derived for high-redshift star-forming galaxies. The $\mathrm{R3}$ and $\mathrm{R23}$ diagnostics are affected by the well-known upper–lower branch degeneracy and do not provide reliable constraints for all clumps. We therefore use $\mathrm{O32}$ to break this degeneracy, as even though this ratio is more sensitive to the ionization parameter than to the metallicity (see Sect.~\ref{sec:ionization}), it helps us identify the branch most consistent with the observed line ratios. 

The obtained gas-phase metallicities of A1689-zD1 are consistently sub-solar across the system, with an integrated value of $Z \sim 0.2\,Z_\odot$ derived from the available strong-line diagnostics (Table~\ref{tab:physical_properties_corrected}). At the clump level, C2 and C3 show comparable metallicities ($Z \sim 0.16\,Z_\odot$), while C1 and C4 are only contrained by upper limits of $Z < 0.32\,Z_\odot$ and $Z < 0.65\,Z_\odot$, respectively. However, the bright dust continuum emission of C4 suggests a more enriched and chemical evolved region, compared to the other clumps. Overall, these measurements are in line with recent JWST studies of star-forming galaxies in the EoR, which typically find sub-solar abundances ($Z \sim 0.1$–$0.3,Z_\odot$; e.g., \citealt{Mascia2023, sanders_aurora_2025}). 

Our sub-solar gas-phase metallicity estimates, derived from optical emission-line ratios, contrast with the solar metallicity ($Z = 1.1 \pm 0.2\,Z_\odot$) reported by \citet{killi_solar_2023}, which was inferred from the FIR \Oiiium/[N\,{\sc ii}]\,122\,$\mu$m line ratio. This discrepancy between the near-solar FIR-based metallicity and the lower optical and SED-based values likely arises from the different ISM phases probed by these diagnostics. Optical tracers preferentially sample less obscured regions, while FIR emission traces the deeply embedded, dust-enshrouded ISM \citep{Ferrara2022}. Moreover, strong spatial variations in dust extinction across A1689-zD1 further complicate a direct comparison between these measurements. The discrepancy may also be linked to the nature of the $[\mathrm{N\,\textsc{ii}}] \,122\mu\mathrm{m}$ detection, which is found to be concentrated in a small, unresolved region for A1689-zD1. Ultimately, despite not reaching solar metallicity, A1689-zD1 stands out as an enriched system at $z\,>\,7$, consistent with a massive galaxy that has already undergone rapid and efficient chemical assembly within the first billion years of cosmic history (see Sect.~\ref{sec:merger}).

\subsubsection{Ionization parameter and nature of the ionizing source} \label{sec:ionization}

The $\mathrm{O32}$ ratio is widely used as a tracer of the ionization parameter, $U$, as it probes the relative abundance of O$^{++}$ to O$^{+}$ and is therefore sensitive to the hardness and intensity of the ionizing radiation field \citep{kewley_understanding_2019}. It has a strong dependence on the gas-phase metallicity, so we adopt the range of gas-phase metallicities derived in Sect.~\ref{sec:metallicity} to define the metallicity range explored in the calculation of $U$. High $\mathrm{O32}$ values are typically associated with highly ionized, low-metallicity systems dominated by young stellar populations, while lower values indicate more moderate ionization conditions or chemically enriched gas. We estimate the ionization parameter using the empirical $\mathrm{O32}$–$\log U$ calibration of \citet{Berg2021}, valid over $0.05$--$0.40\,Z_\odot$ for star-forming $\mathrm{H\,\textsc{ii}}$ regions. The derived $\log U$ values for each clump and the integrated system are reported in Table~\ref{tab:physical_properties_corrected}.

We find ionization parameters spanning $\log U \sim -2.6$\,to\,$-2.3$. Clumps C1 and C2 exhibit moderate ionization levels ($\log U \sim -2.5\pm 0.2$ and $-2.6\pm 0.2$, respectively), while clump C3 reaches higher values, with $\log\,U\,=\,-2.3\pm0.2$, consistent with more intense or recent star formation. For clump C4, we cannot constrain the ionization parameter with this diagnostic because \OiiAA\ is not detected, and any upper limit becomes non-constraining after correcting for dust attenuation. Overall, these values indicate moderately high ionization conditions across the system, typical of star-forming galaxies in the EoR (e.g., \citealt{Cameron2023, Tang2023}).

Our derived $\log\,U$ values are consistent within uncertainties with those obtained by \citet{heintz_inefficient_2025} via SED fitting, including NIRCam, NIRSpec, and HST data, who report $\log U = -2.7^{+0.7}_{-0.5}$. However, these values are systematically lower than the ionization parameters inferred by \citet{killi_solar_2023} using the $[\mathrm{O\,\textsc{iii}}]\,88\mu\mathrm{m} / [\mathrm{N\,\textsc{ii}}]\,122\mu\mathrm{m}$ line ratio, who employed two different models yielding $\log U \sim -0.5$\,to\,$-2$ and $\sim -1.7$\,to\,$-0.8$, respectively. Nevertheless, the limitations of the results derived from this data were discussed in Sect.~\ref{sec:metallicity}, and uncertainties in the adopted ionization calibration may further affect these results, as the N/O--metallicity relation at $z\sim7$ remains poorly constrained.

\begin{figure}[h!]
\centering
\resizebox{\hsize}{!}{\includegraphics{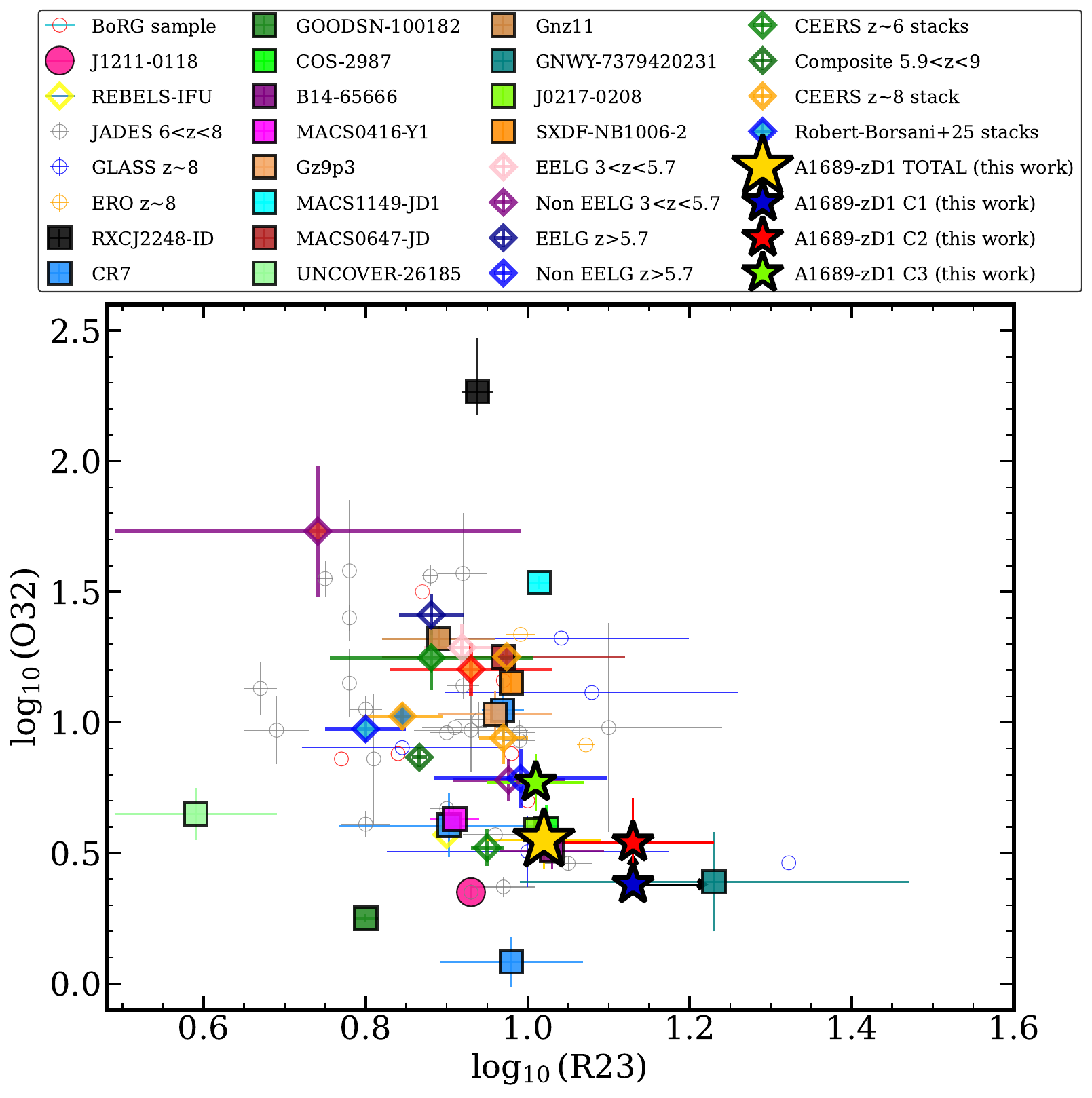}}    
\caption{O32 versus R23 diagnostic diagram for A1689-zD1 (integrated) and its individual clumps (C1–C3), shown as colored stars, compared to a compilation of galaxies at $z\,>\,4$. Open circles represent individual sources from the JADES, GLASS, ERO, and BoRG surveys, while open diamonds correspond to stacked measurements. Blue, orange, red, green, and purple diamonds indicate stacked values for galaxy subsamples at $z\,>\,5$, 6, 7, 8, and 9 from \citet{RobertsBorsani2025}, respectively. Coloured squares mark individual, well-studied galaxies at $z\,\gtrsim\,6$ (see Sect.~\ref{sec:ionization}).}
\label{fig:ratios}
\end{figure}

To place A1689-zD1 in a broader context, we present the $\mathrm{R23}$--$\mathrm{O32}$ diagnostic diagram in Fig.~\ref{fig:ratios}. This diagram combines sensitivity to both metallicity ($\mathrm{R23}$) and ionization ($\mathrm{O32}$). We include a compilation of galaxies and stacked samples spanning $3\,\lesssim\,z\,\lesssim\,11$. At intermediate redshifts ($z \sim 3$--6), the comparison includes stacked spectra of normal and extreme emission-line galaxies (EELGs) from \citet{Boyett2024}, as well as individual Lyman-break galaxies from JADES \citep{Cameron2023} and stacked CEERS measurements \citep{Sanders2023}. These samples trace the typical main‑sequence star‑forming galaxies at cosmic noon and slightly beyond. At higher redshift ($z \sim 7$--9), we incorporate additional JADES and GLASS–JWST galaxies \citep{Cameron2023, Mascia2023}, together with low-mass systems from the ERO sample \citep{Nakajima2023}, the BoRG sample, consisting of UV-bright $7\,<\,z\,<\,10$ galaxies \citep{RojasRuiz2025}, and the REBELS‑IFU stack of metal‑rich, massive galaxies at $z \sim 6$--8 from \citet{Rowland2025}. We further include composite spectra from CEERS \citep{Sanders2023}, the large composite stack of 63 galaxies at $5.9\,<\,z\,<\,9$ from \citet{Hu2024} and the stacked values for the $z=[5, 6, 7, 8, 9]$ galaxy subsamples from \citet{RobertsBorsani2025}. 

The comparison sample also includes well-studied star-forming galaxies at $z\,\gtrsim\,6$, such as RXCJ2248-ID \citep{Alex2025}, GOODS-N-100182 \citep{shapley_jwstnirspec_2023}, COS-2987 \citep{Usui_RIOJA}, the Ly$\alpha$ emitter CR7 \citep{Marconcini_CR7} and sources from \citet{Harikane2025}, as well as dusty and merging systems including GNWY-7379420231 \citep{Ormerod2025} and B14-65666 \citep{Jones_ga-nifs, Sugahara-RIOJA, CARLOTA-B14}. At even higher redshifts, $z \sim 8$--10, we include MACS0416-Y1 \citep{MACS0416-Y1_Harshan}, MACS1149-JD1 \citep{MACS1149-JD1-stiavelli_puzzling_2023}, Gz9p3 \citep{Birk2026}, MACS0647-JD \citep{abdurrouf_jwst_2024} and UNCOVER-26185 \citep{Javier2026}. Finally, at $z \sim 11$, we include GN‑z11 \citep{alvarez-marquez_insight_2024}.

In the $\mathrm{R23}$--$\mathrm{O32}$ plane, A1689-zD1 occupies a region characterized by moderate $\mathrm{O32}$ values ($\lesssim\,0.8$) and relatively high $\mathrm{R23}$ ($\gtrsim\,1.1$), consistent with moderately ionized gas at sub-solar metallicity. Compared to other high-redshift systems, the system lies systematically below EELGs stacks and highly ionized sources such as GN-z11 and RXCJ2248-ID, which exhibit $\mathrm{O32} \gtrsim 1$ and $\log U \gtrsim -2$. Instead, its position overlaps with more chemically enriched and dustier star-forming galaxies at similar redshifts, such as GOODSN-100182, which are characterized by lower excitation conditions ($\log U \sim -3$\,to\,$-2.5$) and more evolved stellar populations.

Among the individual clumps, C3 stands out as the most excited, with elevated $\mathrm{O32}$ and slightly lower $\mathrm{R23}$, approaching the locus of intensely star-forming systems in the EoR, such as COS-2987 and B14-65666, which are typically associated with compact starbursts and young stellar populations. In contrast, C1 and C2 show lower $\mathrm{O32}$ ratios, consistent with softer radiation fields and a reduced contribution from very massive, short-lived stars. This dichotomy aligns with the burstiness analysis (Sect.~\ref{sec:burstiness}): C3 exhibits a clear starburst phase ($b\,>\,2$), while C1 and C2 show more quiescent recent star formation ($b\,<\,1$).

Overall, both the absolute $\log U$ values and the position in the $\mathrm{R23}$--$\mathrm{O32}$ diagram indicate that A1689-zD1 hosts moderately ionized gas, with significant internal variations in the hardness and intensity of the ionizing radiation field, and different burstiness. The lack of extreme $\mathrm{O32}$ values across the system suggests that the ionization is driven by stellar populations with a range of star formation histories, rather than by very young, metal-poor bursts or AGN activity, consistent with a composite, spatially extended star-forming system.

\section{Discussion} \label{sec:FINAL}

\subsection{A1689-zD1 in the context of early galaxy evolution} \label{sec:depletion time}

The gas depletion time, $t_{\rm dep} = M_{\rm gas}/{\rm SFR}$, offers a simple observational probe of whether A1689-zD1's intense star formation reflects an unusually large gas supply or a burst of high-efficiency star formation; for instance, one triggered by a merger or interaction. Empirically, $t_{\rm dep}$ scales with redshift, stellar mass, and offset from the star-forming main sequence (MS) \citep{Liu2019, Tacconi2020}. We therefore use the system's location relative to the MS at $z\,=\,7$ and its implied depletion time to assess its evolutionary state.

We estimate the total gas mass of each clump and of the integrated system from the \Cii\ fluxes reported in Table \ref{tab:fluxes_aperture}, applying the empirical \Cii--to--gas conversion $\alpha_{\rm [CII]} = 31~M_\odot~L_\odot^{-1}$ from \citet{zanella_c_2018}. Star-formation rates are taken from the SFR$_{\rm FUV+IR}$ values listed in Table \ref{tab:physical_properties_corrected}. To compute $t_{\rm dep}$, we follow the prescription of \citet{Liu2019}, calibrated with ALMA observations up to $z\,\simeq\,6$. Stellar mass cannot be measured for individual clumps, as we lack spatially resolved constraints. We therefore refer to the integrated value from \citet{heintz_inefficient_2025} for A1689-zD1, derived from SED fitting, and rescale it to our adopted gravitational magnification. This yields an intrinsic stellar mass of $\log(M_\ast/M_\odot)=9.7$, which is consistent with the median stellar mass of the REBELS sample \citep{Aravena2024}, allowing for a direct comparison with similarly dusty galaxies at $z\sim7$. We derive two relations for the expected evolution of the gas depletion time: one corresponding to MS galaxies ($\Delta_{\rm MS}=0$) and one to starburst systems, defined as lying 1 dex above the MS ($\Delta_{\rm MS}=1$; \citealt{Sargent2014, Liu2019}). These relations are shown in Fig.~\ref{fig:tdep}, together with the depletion times measured for A1689‑zD1. For comparison, we also include measurements from high‑redshift galaxy samples and well‑studied individual systems in the literature, including ALPINE \citep{Dessauges-Zavadsky2020}, REBELS \citep{vallini_spatially_2024}, CR7 \citep{Matthee_2017, Marconcini_CR7},  SPT0311--58 \citep{Jarugula2021}),  and B14‑65666 \citep{B14-Hashimoto, CARLOTA-B14}.

We further compare our results with those predicted by simulations, including an analog of A1689-zD1 identified in the FirstLight simulations \citep{Ceverino2017, Ceverino2018, Hashimoto-RIOJA}, FL957 (see Appendix~\ref{sec: firstlight}). At $z\,=\,7.47$, with a stellar mass of $4.2\times10^9~M_\odot$ FL957 reproduces both the morphology and global properties of A1689-zD1: it consists of two dominant clumps separated by $\sim2$~kpc, with a similar total SFR ($71.5~M_\odot~\mathrm{yr}^{-1}$). To trace the temporal evolution of the gas depletion time in this analog, we also include in Fig. \ref{fig:tdep} the values measured at $z\,=\,6.692$ and $z\,=\,8.009$, corresponding to 110~Myr after and 59~Myr before the merger, respectively.

\begin{figure}[ht]
\centering
\resizebox{\hsize}{!}{\includegraphics{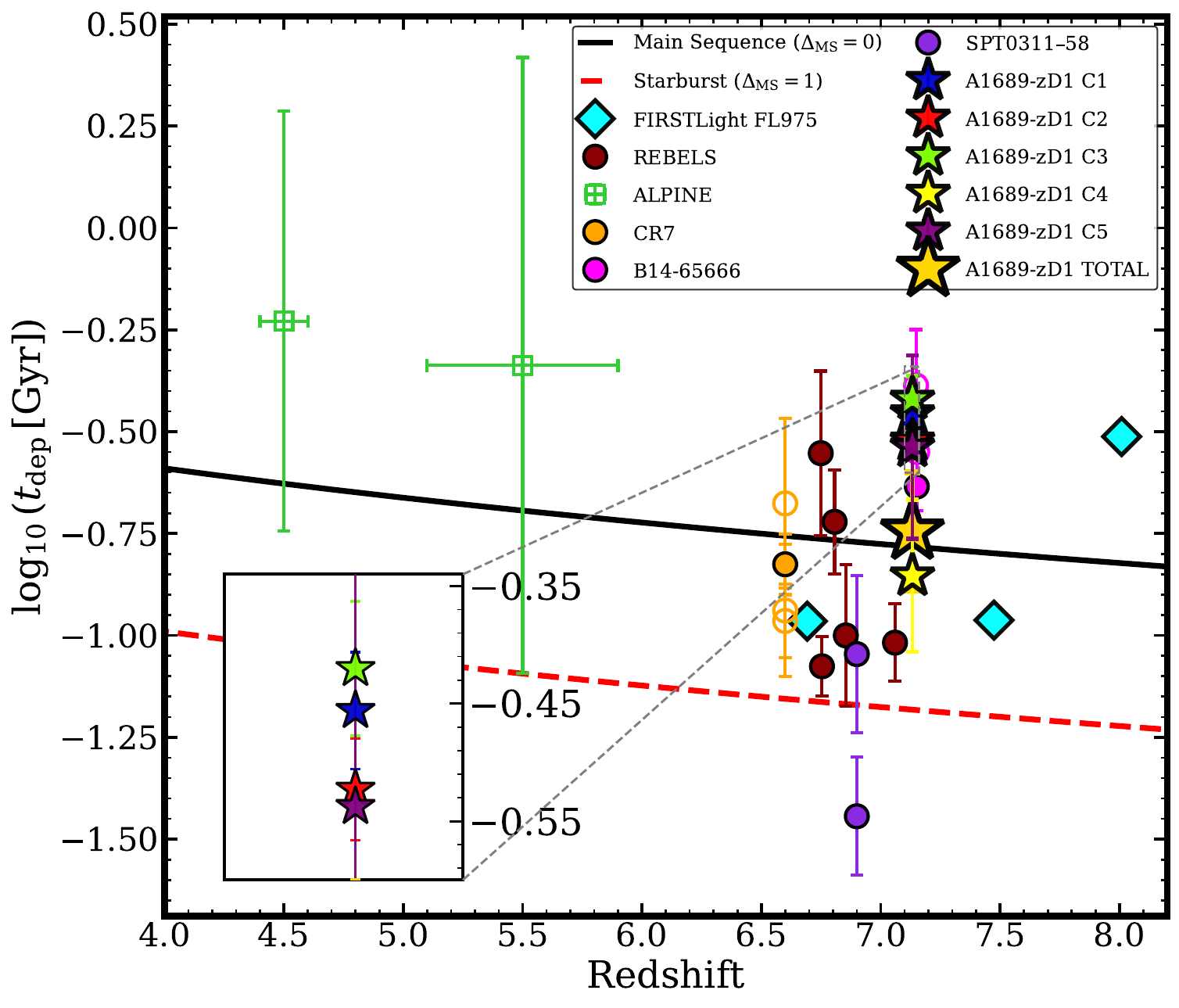}}
\caption{Gas depletion time ($t_{\rm dep}$) as a function of redshift. The solid black line indicates the expected evolution for main-sequence galaxies ($\Delta_{\rm MS}=0$), while the dashed red line corresponds to starburst systems ($\Delta_{\rm MS}=1$), following \citet{Liu2019}. We have assumed a stellar mass of $\log_{10}(M_*/M_{\odot})=9.7$. Individual clumps of A1689-zD1 are shown alongside literature samples and the FirstLight \citep{Ceverino2017, Ceverino2018} analog FL957. Filled symbols represent the integrated values of each system, while open symbols correspond to measurements of individual clumps within those systems.}
\label{fig:tdep}
\end{figure}

For a MS galaxy with $\log(M_\ast/M_\odot)=9.7$ at $z=7.13$, the prescription of \citet{Liu2019} predicts $\log(t_{\rm dep}/{\rm Gyr}) \approx -0.83$. A similar value, $\log(t_{\rm dep}/{\rm Gyr}) \sim -0.8$ ($\approx 150$~Myr), is found for MS galaxies at $z\,=\,6$ in the FirstLight simulations, while starburst systems above the MS reach $\log(t_{\rm dep}/{\rm Gyr}) \sim -1$ ($\approx 100$~Myr) \citep{Ceverino2018}. The integrated depletion time of A1689-zD1, $\log(t_{\rm dep}/{\rm Gyr}) = -0.74$, places the system close to the MS expectation for its epoch, comparable to other $z\sim7$ sources in the EoR such as CR7, B14-65666, and several massive galaxies from the REBELS survey (Fig.~\ref{fig:tdep}). At $\sim$kpc scales, the system splits into two distinct regimes. Clumps C1, C2, C3, and C5 have similar depletion times ($t_{\rm dep} \sim 0.3$--$0.4$~Gyr), while C4 is offset toward shorter depletion times, with $t_{\rm dep} = 0.14$~Gyr. This places C4 close to the MS, while the remaining clumps exhibit longer depletion times than typical MS galaxies. This suggests that star formation in A1689-zD1 is not uniform: C4 is forming stars at a typical pace, while the rest of the system assembles at a more moderate and less efficient rate.

This internal duality is consistent with FirstLight simulation predictions, where compact, opaque clumps (characterized by high gas densities and short $t_{\rm dep}$) are embedded within more extended, less dense structures, reflecting the stochastic and non-uniform nature of galaxy growth during the EoR \citep{Nakazato2026}. This is also reminiscent of the multi-component star-forming structure observed in systems such as B14-65666 \citep{B14-Hashimoto} and SPT0311--58 \citep{Jarugula2021}, where distinct regions within the same galaxy exhibit different star-formation regimes. In the latter, components E and W show markedly different gas depletion times, with E exhibiting significantly reduced $t_{\rm dep}$ for its epoch ($\log(t_{\rm dep}/{\rm Gyr}) \sim -1.4$), highlighting both its extreme star-formation efficiency and the strong internal heterogeneity that can be observed in EoR galaxies. 

Taken together, the depletion times, MS offset, and comparison with both simulations and observations point to A1689-zD1 as a system caught in transition. Rather than a uniform starburst, what we see is a galaxy assembling through distinct, spatially separated modes: compact, efficient SF in C4, interacting with a larger structure that is still forming stars at a more moderate pace. This duality may be a common feature of massive galaxy assembly at $z\sim7$, and A1689-zD1 offers one of the clearest spatially resolved views of it to date.

\subsection{A1689-zD1: evidence for a merger-driven starburst} \label{sec:merger}
\begin{figure*}[ht!]
\centering
\includegraphics[width=\textwidth]{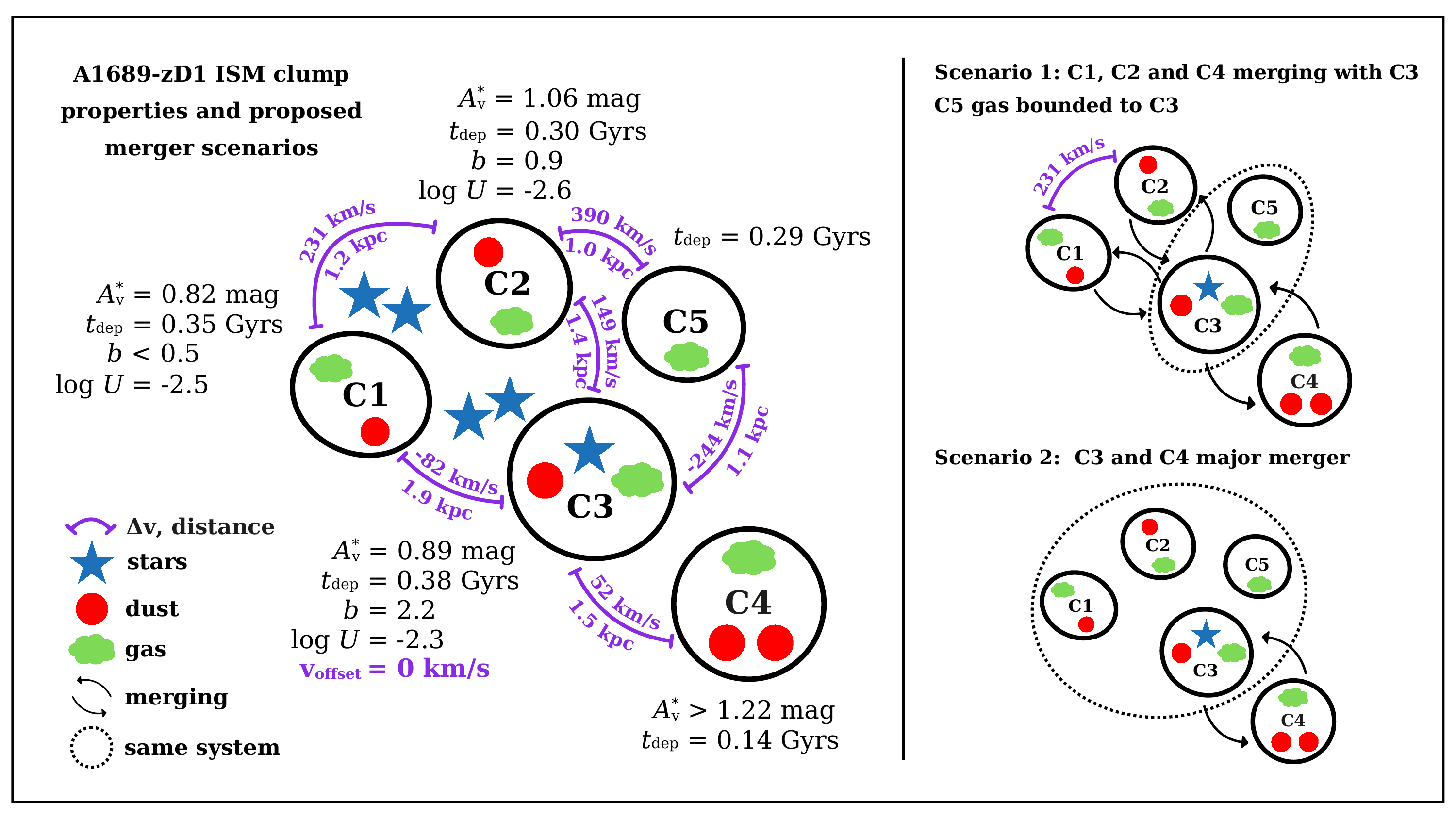}
\caption{Schematic summary of the resolved ISM properties and proposed merger scenarios of A1689-zD1. \textbf{Left:} relative spatial distribution of the UV stellar components (blue stars), dust-continuum peaks (red circles), and gas clumps (green clouds) of the five clumps (C1--C5). Purple brackets indicate the line-of-sight velocity offsets between selected components (in km\,s$^{-1}$) and the intrinsic distance between their centroids (listed in Tab~\ref{tab:centroids}) in kpc. Where available, we report the stellar attenuation ($A_V^\ast$), depletion time ($t_{\rm dep}$), burstiness ($b$), and ionization parameter ($\log U$) of each clump. C3 contains overlapping stellar, gas, and dust emission and has the highest burstiness and ionization parameter. C4 is the most obscured component and has the shortest depletion time, whereas C5 is detected predominantly through its neutral gas emission. \textbf{Right:} two merger scenarios compatible with the resolved morphology and kinematics. In Scenario 1, C1, C2, and C4 are independent components falling toward C3, with the gas of C5 bound to C3. In Scenario 2, C3 and C4 form the primary interacting pair (major merger), while C1, C2, and C5 are tidal fragments or secondary structures produced during the interaction. Dotted contours group the components considered part of the same system, and black arrows indicate the proposed interactions or infall. The diagram is schematic and not drawn to physical scale.}
\label{fig:merger_schematic}
\end{figure*}

Combining the physical properties of A1689-zD1 derived in the previous sections, we can assess its evolutionary nature and evaluate whether they favor a merger or a dynamically settled disk. These include its morphology (Sect.~\ref{sec:coevolution}) and kinematics (Sect.~\ref{sec:gas}), together with the dust obscuration (Sect.~\ref{sec:dust}), star formation and burstiness (Sect.~\ref{sec:star formation}), metallicity (Sect.~\ref{sec:metallicity}), ionization (Sect.~\ref{sec:ionization}), and depletion times (Sect.~\ref{sec:depletion time}) of the individual clumps. Fig.~\ref{fig:merger_schematic} summarizes these properties in a schematic view that shows the relative distribution of the stellar, gas, and dust components of each clump, the velocity offsets between them, and their ISM properties. The figure is not drawn to physical scale, but the intrinsic distances between the centroids of the clumps are included for reference.

A1689-zD1 is composed of several compact UV clumps (Sect.~\ref{sec:UV}) embedded in an extended diffuse stellar component. The relative contribution of the clumps and the diffuse component varies with wavelength: the clumps account for only $\sim35\%$ of the total FUV emission (and $\sim30\%$ of \Ciium\ and $\lesssim48\%$ of H$\beta$), but for $\sim80\%$ of the infrared continuum (Sect.~\ref{sec:obscured and total SFR}). The stellar, ionized-gas, and dust components are spatially offset by up to 1.5\,kpc. This morphology goes together with disturbed kinematics: \Ciium\ shows multiple kinematic components with velocity offsets of up to $\sim$390\,km\,s$^{-1}$ between clumps (the largest between C2 and C5; Table~\ref{tab:centroids}) and no coherent velocity gradient (Sect.~\ref{sec:gas}).

The physical ISM properties of the individual clumps are heterogeneous (Fig.~\ref{fig:merger_schematic}, left), suggesting that they are in different evolutionary stages, rather than being regions of a single homogeneous system. The brightest clump, C3, where stellar, gas, and dust emission overlap, has the highest burstiness ($b\sim2.2$) and ionization parameter ($\log U\sim-2.3$), which points to a younger stellar population producing a harder radiation field (Sect.~\ref{sec:burstiness}). On the other hand, C1 and C2 show lower burstiness ($b<0.5$ and $b\sim0.9$) and lower ionization parameters ($\log U\sim-2.5$ and $-2.6$), indicating softer radiation fields.

The obscuration and the depletion times also differ between clumps. C4, the most obscured component ($A_V^\ast>1.22$\,mag, Sect.~\ref{sec:dust atenuation}), has the shortest depletion time ($t_{\rm dep}\sim0.14$\,Gyr), close to the main-sequence value at this epoch (Sect.~\ref{sec:depletion time}), while C1, C2, C3, and C5 show longer values ($t_{\rm dep}\sim0.3$--$0.4$\,Gyr). The metallicity, however, is similar in the clumps where it can be measured ($12+\log({\rm O/H})\sim7.9$ in C2 and C3). The upper limits in C1 ($12+\log({\rm O/H})<8.1$) and C4 ($12+\log({\rm O/H})<8.5$, i.e. $Z<0.65\,Z_\odot$) are compatible with this value, although in C4 the limit also allows for higher metallicities, which could favor its high dust content (Sect.~\ref{sec:metallicity}).

These properties can be placed in context by comparison with other high-$z$ systems. A diffuse UV component and offsets between tracers are found in both disks and mergers at high $z$. Rotating disks such as REBELS-25 at $z=7.3$ and GN20 at $z=4.05$ show UV emission displaced by $\sim$3--4\,kpc from the dust and gas \citep{rowland_rebels-25_2024, Alex2024}, and the Cosmic Grapes at $z=6.07$ show UV clumps embedded in a smooth rotating gas disk \citep{fujimoto_primordial_2025}. At the other extreme, the Cosmic Gems at $z=9.625$ form most of their stellar mass in a few compact star clusters \citep{adamo_bound_2024, Vanzella2026, Messa2026}.

Despite this variety in UV morphology, what these disks have in common is their kinematics. In REBELS-25, the offset UV clumps are accompanied by a smooth \Ciium\ disk with a clear velocity gradient and a low velocity dispersion ($\sigma\sim33$\,km\,s$^{-1}$, $V_{\rm rot}/\sigma\sim11$; \citealt{rowland_rebels-25_2024}), and GN20 and the Cosmic Grapes also show ordered velocity fields, with $V_{\rm rot}\sim550$ and $\sim70$\,km\,s$^{-1}$, respectively \citep{Bik2024, fujimoto_primordial_2025}, over a wide range of dynamical masses ($\sim2\times10^{9}$--$5\times10^{11}\,M_\odot$). In A1689-zD1, by contrast, a UV morphology like that of these disks coexists with the large velocity offsets and the lack of a coherent gradient described above, so the gas is split into several kinematic components instead of showing ordered rotation. This was already found in the ALMA data by \citet{Knudsen2025}, who reported multiple kinematic components in \Ciium, velocity offsets of up to 395\,km\,s$^{-1}$ between clumps, and no ordered rotation. In a rotating disk, the velocity differences between clumps follow the rotation curve and are organized into a gradient whose amplitude is set by the mass of the system. The dynamical mass of A1689-zD1 ($M_{\rm dyn}\sim2\times10^{10}\,M_\odot$; \citealt{Knudsen2025})\footnote{This mass was derived for $\mu=9.6$, so it should be taken as indicative given the lower magnification adopted here.} is closer to that of the Cosmic Grapes than to that of GN20, so a disk would not be expected to show velocity differences as large as those observed. Moreover, maintaining several massive clumps within such a compact region is difficult in a rotating disk, where shear and dynamical friction are expected to disperse or merge clumps on short timescales \citep{Ceverino2012,Tamburello2015,Inoue2018}.

The ISM properties of the clumps are what we would expect in a merger. Interactions can trigger bursts of star formation through gas compression \citep{Puskas2025}, and the differences in burstiness, ionization parameter, and depletion time between clumps indicate that star formation is not proceeding in the same way across the system, as expected if it is triggered at different times in different regions. In contrast, the similar metallicity of the clumps where it can be measured is expected if gas mixing during the interaction homogenizes the metals \citep{Venturi2024}. A similar chemical enrichment combined with different star-formation histories is therefore typical of a merger-driven system.

The combination of morphology, kinematics, and heterogeneous ISM properties observed in A1689-zD1 is seen in an increasing number of mergers at high redshift. The most similar system is B14-65666 at $z=7.15$ \citep{B14-Jones, B14-Hashimoto, Sugahara-RIOJA, CARLOTA-B14}, a major merger in a dusty starburst phase, where the two main components show different dust and ionized-gas properties and one of them is surrounded by diffuse emission interpreted as tidal tails. A similar picture is found in COS-2987030247 at $z=6.81$ \citep{Usui_RIOJA, Mawatari_RIOJA}, which is formed by two bright and three faint clumps within $\sim$10\,kpc, with dust attenuation, metal enrichment, and ionization parameter enhanced in the star-formation peaks, as in C3. SPT0311--58 \citep{alvarez-marquez_mirijwst_2023, arribas_ga-nifs_2024} is a more massive system, but it also shows a clumpy and heavily obscured structure with kinematics that deviate from regular rotation. Himiko and CR7 at $z=6.6$ \citep{Kiyota2025, Marconcini_CR7} are blue and dust-poor, but they show several clumps with separations of a few kpc and velocity offsets of $<$\,220\,km\,s$^{-1}$, with gas-phase metallicities of $12+\log({\rm O/H})\sim7.9$--$8.1$, similar to those of A1689-zD1, and with the \Ciium\ emission not coinciding with the stellar clumps. HFLS3 \citep{Jones2024-HFLS3} and A2744-z7p9OD \citep{Hashimoto-RIOJA} are also interpreted as mergers, and HZ4 at $z=5.5$ \citep{Eleonora_ga-nifs} shows the same combination of features. Thus, although the morphology alone could be compatible with a disk, its combination with the kinematics, the ISM properties, and the comparison with other observed systems is better matched by a merger. Observationally, this already indicates that A1689-zD1 is a merger, and we consider it as such in the following.

Simulations point in the same direction. In the FirstLight simulations \citep{nakazato_merger-driven_2024}, most of the [O\,{\sc iii}]-bright clumps at $z\sim6$--9 form in major mergers and unite within $\sim$50\,Myr. Such clumpy phases are short-lived but common, representing $\sim$10--20\% of the simulated galaxies with $M_\ast\gtrsim10^9\,M_\odot$ at any given time. These simulations also predict a distinct dust distribution: the clumps have dust column densities about an order of magnitude higher than the system-integrated values, whereas the diffuse regions are optically thin \citep{Nakazato2026}. As a result, the infrared emission is expected to be concentrated in the clumps, while the UV emission is dominated by the diffuse regions. This is what we observe in A1689-zD1, where the clumps hold $\sim80\%$ of the infrared continuum but only $\sim35\%$ of the FUV emission. The most extreme case is C4, which is heavily attenuated ($A_V^\ast>1.22$\,mag) and lacks a UV counterpart. This contrast between optically thick, dust-obscured clumps and an optically thin diffuse component links A1689-zD1 to the merger-driven clumpy phases of the simulations.

Beyond these general trends, the FirstLight simulations contain a close analog of A1689-zD1, FL957 (Appendix~\ref{sec: firstlight}). At $z=7.47$ ($\sim$\,699\,Myr after the Big Bang), its global properties are comparable to those of A1689-zD1 ($\mathrm{SFR}=71.5$ vs. 85\,$M_\odot\,\mathrm{yr^{-1}}$; $M_\ast=4.2\times10^{9}\,M_\odot$ vs. $\log(M_\ast/M_\odot)=9.7$), and it is resolved into two dominant star-forming clumps separated by $\sim2$\,kpc, with clump sizes, separations, and $\Sigma_{\rm SFR}$ morphology similar to those observed in A1689-zD1 (Figs.~\ref{fig:Av_SFR} and~\ref{fig:FIRSTLight}). Its clumpy morphology is the result of a major merger \citep{nakazato_merger-driven_2024}: the clumps form during the interaction, several of them coexist for a few tens of Myr, and they finally merge into a single, more disk-like system by $z\simeq7.0$, only $\sim$50\,Myr after the snapshot that resembles A1689-zD1. We follow its gas depletion time before and after this snapshot, at $z=8.009$ ($\sim$59\,Myr earlier) and $z=6.692$ ($\sim$110\,Myr later), as shown in Sect.~\ref{sec:depletion time} and Fig.~\ref{fig:tdep}. FL957 thus shows how a system like A1689-zD1 can be observed during a short-lived, merger-driven phase in which several clumps coexist before merging into a single system.

Observations and simulations therefore consistently support a merger scenario. Given this agreement, we propose two possible merger configurations consistent with the resolved observations, illustrated in Fig.~\ref{fig:merger_schematic} (right). In both of them, C3 and C4 are the components that are already interacting. C3 has the highest burstiness and ionization parameter, while C4 is the most heavily obscured region, with the shortest depletion time and no UV counterpart, and their projected separation ($\sim$1.5\,kpc) and relative velocity ($\sim$52\,km\,s$^{-1}$) are consistent with an ongoing interaction. The two configurations differ in the nature of C1, C2, and C5.

\begin{itemize}

\item[(i)] C3 is the main galaxy, and C1, C2, and C4 are independent galaxies falling toward its potential well, with C4 already interacting with it. C1 and C2 have not yet started to interact, as shown by their lower burstiness and softer radiation fields compared with C3. The large velocity offsets between components, up to $\sim$390\,km\,s$^{-1}$ (C2--C5), and the absence of a coherent velocity gradient indicate that C1 and C2 are not interacting with each other, nor with C3 and C4, but are independently approaching C3. C5, detected only in \Ciium\ and dust emission, traces cold gas or tidally stripped material associated with the interaction.

\item[(ii)] C3 and C4 are the two nuclei of a major merger. C3 coincides with the dynamical center, where stars, ionized gas, and dust are approximately co-spatial, while C4 has no UV counterpart. C1, C2, and C5 are tidal fragments or secondary structures produced during the interaction, which explains why their star formation, velocities, and ISM properties differ from those of the main interacting pair.

\end{itemize}

These configurations can be compared with the three scenarios proposed by \citet{Knudsen2025} from the ALMA data alone. The early assembly of a single galaxy from several small clumps is not supported by our observations: the clumps differ in burstiness, ionization parameter, and depletion time, and are separated by large velocity offsets, so they are components in different evolutionary stages rather than substructures of a single system. Their merger of two or three galaxies, with a tail-like gas structure pulled toward the main components, resembles our scenario (ii). Their combined scenario, in which part of the components form the main galaxy while the rest are being accreted onto it, is closest to our scenario (i). The JWST observations therefore rule out one of the three scenarios and specify the nature of the clumps in the other two.

In both scenarios, A1689-zD1 is not a dynamically settled disk but a system being assembled through the interaction of several components with distinct star-formation modes and ISM conditions, as expected from simulations of merger-driven phases and as observed in other mergers at $z>6$. Deeper NIRSpec IFS observations with the high-resolution grating ($R\sim2700$) could distinguish between them by measuring the velocity of the ionized gas in each clump and in the diffuse component, which would reveal whether C1, C2, and C5 are independent systems falling toward C3 or tidal fragments of a single interacting pair. A1689-zD1 thus adds to the growing number of observed mergers at $z$\,>\,6, providing a detailed, spatially resolved view of merger-driven assembly at $z$\,=\,7.13, just $\sim$0.75\,Gyr after the Big Bang.

\section{Conclusions} \label{sec:conclusions}

In this work, we exploit the synergy of JWST and ALMA to perform a spatially resolved analysis of the lensed ($\mu = 4.14 \pm 0.36$) galaxy A1689-zD1 at $z = 7.1333 \pm 0.0002$. We combine JWST/NIRCam UV–optical imaging tracing young stars ($<\,100$~Myr), JWST/NIRSpec IFU spectroscopy resolving  \OiiAA, H$\beta$, and \OiiiAA\ emission across the system's ionized gas, and ALMA archival FIR continuum and \Ciium/\Oiiium\  observations tracing dust and neutral/ionized gas. This dataset provides a sub-kiloparsec view of its internal structure, enabling a direct comparison between stars, ionized and neutral gas, and dust on sub-kpc scales. Our main results are summarized as follows:

\begin{itemize}

\item[(i)] A1689-zD1 exhibits a complex, multi-phase structure composed of five compact stellar clumps, five gas clumps, and four dust continuum clumps distributed over $\sim$2~kpc. The gas and dust tracers are co-spatial, but not the UV: only the brightest clump, C3, shows a full spatial coincidence between stellar, gas, and dust emission. For the other clumps the UV and gas/dust are fully decoupled. We find large velocity offsets ($\sim 390$ km s$^{-1}$) between individual clumps. A significant fraction of the \Ciium\ and UV emission ($\sim$55–65\%) arises from an extended diffuse component, suggesting the presence of a reservoir of stars and neutral gas surrounding the compact regions. 

\item[(ii)] The total star formation rate, derived from FUV+IR assuming solar metallicity, is $85~M_\odot~\mathrm{yr}^{-1}$, with $\sim$90\% of the activity obscured by dust and traced in the infrared. The galaxy shows a global stellar attenuation of $A_V^{*} = 0.99 \pm 0.21$ mag with clump-to-clump variations from $A_V^{*} = 0.82 \pm 0.08$~mag (C1) and $0.89 \pm 0.08$~mag (C3) up to $A_V^{*} > 1.22$ in C4. Strong spatial variations are observed: C3 shows enhanced burstiness ($b>2$), consistent with a recent starburst, C1 and C2 display more moderate or declining activity, and C4 hosts the highest star formation surface density despite its heavy obscuration. Overall, star formation in A1689-zD1 is inhomogeneous, spanning diffuse extended activity and compact, obscured starburst regions.

\item[(iii)] Strong-line diagnostics consistently indicate subsolar metallicities ($Z \simeq 0.1$–$0.3\,Z_\odot$) and moderate ionization parameters ($\log U \sim -2.6$ to $-2.3$), with C3 showing the highest ionization level,  consistent with its more pronounced bursty star formation history. Both electron densities and temperatures remain low  $n_e \lesssim 260\,\mathrm{cm^{-3}}$ and $T_e \approx (8$–$10)\times10^3$\,K, where $T_e$ is uniform across the system.

\item[(iv)] Gas depletion times are short across the system ($t_{\rm dep} \sim 0.14$--$0.38$~Gyr), pointing to efficient star formation at $z\sim7$. Clump C4 shows the shortest depletion time ($0.14$~Gyr), placing it on the main sequence at $z=7$, whereas the remaining clumps assemble at a slower, more moderate pace, revealing the coexistence of two distinct star-formation regimes within the system.
\end{itemize}

The combined evidence from spatial offsets between tracers, kinematic differences between clumps, heterogeneous dust attenuation, SFRs, burstiness, ionization conditions, and depletion times consistently favors a merger interpretation for A1689-zD1. In this context, A1689-zD1 provides a unique, detailed picture of galaxy assembly during the EoR, capturing a system in which intense yet spatially decoupled star formation, rapid gas consumption, and substantial dust obscuration coexist within a dynamically evolving multi-phase ISM. More broadly,  These results demonstrate that spatially resolved diagnostics and the combination of multi-wavelength data are essential to disentangle the physical processes driving the assembly of massive galaxies during the first billion years of cosmic history.

\begin{acknowledgements}
C.B.-P. acknowledges the support of the Consejer\'ia de Educaci\'on, Ciencia y Universidades de la Comunidad de Madrid through grants No. PEJ-2021-AI/TIC-21517 and PIPF-2023/TEC29505. C.B.-P. and J.A.-M. acknowledge support by grant PID2024-158856NA-I00. C.B.-P., J.A.-M. , L.C., S.A. acknowledge support by grant PID2021-127718NB-100 from the Spanish Ministry of Science and Innovation/State Agency of Research MCIN/AEI/10.13039/501100011033 and by “ERDF A way of making Europe”. C.B.-P., J.A.-M., L.C., and S.A. acknowledge support by grant CSIC/BILATERALES2025/BIJSP25022. T.H. was supported by Leading Initiative for Excellent Young Researchers, MEXT, Japan (HJH02007) and by JSPS KAKENHI Grant Numbers 23K22529 and 25K00020, as well as by NAOJ ALMA joint research program 2025-28A. Y.F. acknowledges support from JSPS KAKENHI Grant Numbers JP22K21349 and JP23K13149. D.C. is supported by research grant PID2024-156100NB-C21 financed by MICIU/AEI /10.13039/501100011033 / FEDER, EU., and the research grant CNS2024-154550 funded by MI-CIU/AEI/10.13039/501100011033. Y.N. acknowledges support from the Flatiron Research Fellowship. The Flatiron Institute is a division of the Simons Foundation. L.C. acknowledges that the project that gave rise to these results received the support of a fellowship from the ``la Caixa'' Foundation (ID 100010434). The fellowship code is LCF/BQ/PR24/12050015. A.K.I is supported by JSPS KAKENHI Grant No. 23H00131. Y.S. is supported by JSPS KAKENHI Grant Number JP26K17200. Y.T. and M.H. are supported by JSPS KAKENHI Grant No. 22H04939. C.B.-P. thanks Carlota Prieto-Jim\'{e}nez, Leonor Arriscado, Ana Varo-O’Ferrall and Pablo \'{A}lvarez for the endless emotional support and scientific discussion. This work made use of Astropy: \footnote{http://www.astropy.org} a community-developed core Python package and an ecosystem of tools and resources for astronomy \citep{astropy:2013, astropy:2018, astropy:2022}. and Photutils, an Astropy package for detection and photometry of astronomical sources \citep{bradley_2026_19636730}. We also acknowledge the use of Matplotlib \citep{Hunter2007}, Scipy \citep{Virtanen2020}, \texttt{PyNeb} \citep{Luridiana2015, Morisset2020}.
\end{acknowledgements}

\bibliographystyle{aa} 
\bibliography{bibliography}{}

\begin{thebibliography}{147}
\expandafter\ifx\csname natexlab\endcsname\relax\def\natexlab#1{#1}\fi

\bibitem[{Abdurro'uf {et~al.}(2024)Abdurro'uf, Larson, Coe, Hsiao, Álvarez
  Márquez, Gómez, Adamo, Bhatawdekar, Bik, Bradley, \&
  et~al.}]{abdurrouf_jwst_2024}
Abdurro'uf, Larson, R.~L., Coe, D., {et~al.} 2024, \apj, 973, 47

\bibitem[{{Adamo} {et~al.}(2024){Adamo}, {Bradley}, {Vanzella}, {Claeyssens},
  {Welch}, {Diego}, {Mahler}, {Oguri}, {Sharon}, {Abdurro'uf}, {Hsiao}, {Xu},
  \& et~al.}]{adamo_bound_2024}
{Adamo}, A., {Bradley}, L.~D., {Vanzella}, E., {et~al.} 2024, Nature, 632, 513

\bibitem[{Akins {et~al.}(2022)Akins, Fujimoto, Finlator, Watson, Knudsen,
  Richard, Bakx, Hashimoto, Inoue, Matsuo, Micha{\l}owski, \& Tamura}]{Akins}
Akins, H.~B., Fujimoto, S., Finlator, K., {et~al.} 2022, \apj, 934, 64

\bibitem[{{Algera} {et~al.}(2023){Algera}, {Inami}, {Oesch}, {Sommovigo},
  {Bouwens}, {Topping}, {Schouws}, {Stefanon}, {Stark}, {Aravena}, {Barrufet},
  {da Cunha}, {Dayal}, {Endsley}, {Ferrara}, {Fudamoto}, {Gonzalez},
  {Graziani}, {Hodge}, {Hygate}, {de Looze}, {Nanayakkara}, {Schneider}, \&
  {van der Werf}}]{Algera2023}
{Algera}, H. S.~B., {Inami}, H., {Oesch}, P.~A., {et~al.} 2023, \mnras, 518,
  6142

\bibitem[{{Algera} {et~al.}(2026){Algera}, {Rowland}, {Stefanon}, {Palla},
  {Sommovigo}, {Inami}, {Bouwens}, {Aravena}, {Bowler}, {Dayal}, {De Looze},
  {Ferrara}, {Fisher}, {Graziani}, {Gulis}, {Heintz}, {Hodge}, {Laza-Ramos},
  {van Leeuwen}, {Pallottini}, {Phillips}, {Schouws}, {Smit}, {Stark}, \& {van
  der Werf}}]{Algera2025}
{Algera}, H. S.~B., {Rowland}, L., {Stefanon}, M., {et~al.} 2026, \mnras, 545,
  staf1897

\bibitem[{{{\'A}lvarez-M{\'a}rquez} {et~al.}(2026){{\'A}lvarez-M{\'a}rquez},
  {Colina}, {Crespo G{\'o}mez}, {Kendrew}, {Zavala}, {Marques-Chaves},
  {Prieto-Jim{\'e}nez}, {Abdurro'uf}, {Blanco-Prieto}, {Boogaard},
  {Castellano}, {Fontana}, {Fudamoto}, {Fujimoto}, {Garc{\'\i}a-Mar{\'\i}n},
  {Harikane}, {Harish}, {Hashimoto}, {Hsiao}, {Iani}, {Inoue}, {Langeroodi},
  {Lin}, {Melinder}, {Napolitano}, {Ostlin}, {P{\'e}rez-Gonz{\'a}lez},
  {Rinaldi}, {Rodr{\'\i}guez Del Pino}, {Santini}, {Sugahara}, {Treu},
  {Varo-O'ferral}, \& {Wright}}]{Javier2026}
{{\'A}lvarez-M{\'a}rquez}, J., {Colina}, L., {Crespo G{\'o}mez}, A., {et~al.}
  2026, arXiv e-prints, arXiv:2602.02323

\bibitem[{{\'A}lvarez-M{\'a}rquez
  {et~al.}(2024{\natexlab{a}}){\'A}lvarez-M{\'a}rquez, Colina,
  Crespo~G{\'o}mez, Rinaldi, Melinder, Östlin, Annunziatella, Labiano, Bik,
  Bosman, Greve, Wright, Alonso-Herrero, Boogaard, Azollini, Caputi, Costantin,
  Eckart, García-Marín, Gillman, Hjorth, Iani, Ilbert, Jermann, Langeroodi,
  Meyer, Peißker, Pérez-González, Pye, Tikkanen, Topinka, van~der Werf,
  Walter, Henning, \& Ray}]{MACS1149-JD1-alvarez-marquez_2024}
{\'A}lvarez-M{\'a}rquez, J., Colina, L., Crespo~G{\'o}mez, A., {et~al.}
  2024{\natexlab{a}}, \aap, 686, A85

\bibitem[{{{\'A}lvarez-M{\'a}rquez} {et~al.}(2023){{\'A}lvarez-M{\'a}rquez},
  {Crespo G{\'o}mez}, {Colina}, {Neeleman}, {Walter}, {Labiano},
  {P{\'e}rez-Gonz{\'a}lez}, {Bik}, {Noorgaard-Nielsen}, {Ostlin}, {Wright},
  {Alonso-Herrero}, {Azollini}, {Caputi}, {Eckart}, {Le F{\`e}vre},
  {Garc{\'\i}a-Mar{\'\i}n}, {Greve}, {Hjorth}, {Ilbert}, {Kendrew}, {Pye},
  {Tikkanen}, {Topinka}, {van der Werf}, {Ward}, {van Dishoeck}, {G{\"u}del},
  {Henning}, {Lagage}, {Ray}, \& {Waelkens}}]{alvarez-marquez_mirijwst_2023}
{{\'A}lvarez-M{\'a}rquez}, J., {Crespo G{\'o}mez}, A., {Colina}, L., {et~al.}
  2023, \aap, 671, A105

\bibitem[{{\'A}lvarez-M{\'a}rquez
  {et~al.}(2024{\natexlab{b}}){\'A}lvarez-M{\'a}rquez, Gómez, Colina,
  Langeroodi, Marques-Chaves, Prieto-Jiménez, Bik, Alonso-Herrero, Boogaard,
  Costantin, \& et~al.}]{alvarez-marquez_insight_2024}
{\'A}lvarez-M{\'a}rquez, J., Gómez, A.~C., Colina, L., {et~al.}
  2024{\natexlab{b}}, \aap

\bibitem[{{Arata} {et~al.}(2020){Arata}, {Yajima}, {Nagamine}, {Abe}, \&
  {Khochfar}}]{Arata2020}
{Arata}, S., {Yajima}, H., {Nagamine}, K., {Abe}, M., \& {Khochfar}, S. 2020,
  \mnras, 498, 5541

\bibitem[{{Aravena} {et~al.}(2024){Aravena}, {Heintz}, {Dessauges-Zavadsky},
  {Oesch}, {Algera}, {Bouwens}, {da Cunha}, {Dayal}, {De Looze}, {Ferrara},
  {Fudamoto}, {Gonzalez}, {Graziani}, {Hygate}, {Inami}, {Pallottini},
  {Schneider}, {Schouws}, {Sommovigo}, {Topping}, {van der Werf}, \&
  {Palla}}]{Aravena2024}
{Aravena}, M., {Heintz}, K., {Dessauges-Zavadsky}, M., {et~al.} 2024, \aap,
  682, A24

\bibitem[{Arribas {et~al.}(2024)Arribas, Perna, Rodr{\'\i}guez~del Pino,
  Lamperti, D'Eugenio, {et~al.}}]{arribas_ga-nifs_2024}
Arribas, S., Perna, M., Rodr{\'\i}guez~del Pino, B., {et~al.} 2024, \aap, 688,
  A146

\bibitem[{Asplund {et~al.}(2021)Asplund, Amarsi, \&
  Grevesse}]{asplund_chemical_2021}
Asplund, M., Amarsi, A.~M., \& Grevesse, N. 2021, \aap, 653, A141

\bibitem[{{Astropy Collaboration} {et~al.}(2022){Astropy Collaboration},
  {Price-Whelan}, {Lim}, {Earl}, {Starkman}, {Bradley}, {Shupe}, {Patil},
  {Corrales}, {Brasseur}, {N{"o}the}, {Donath}, {Tollerud}, {Morris},
  {Ginsburg}, {Vaher}, {Weaver}, {Tocknell}, {Jamieson}, {van Kerkwijk},
  {Robitaille}, {Merry}, {Bachetti}, {G{"u}nther}, {Aldcroft},
  {Alvarado-Montes}, {Archibald}, {B{'o}di}, {Bapat}, {Barentsen}, {Baz{'a}n},
  {Biswas}, {Boquien}, {Burke}, {Cara}, {Cara}, {Conroy}, {Conseil}, {Craig},
  {Cross}, {Cruz}, {D'Eugenio}, {Dencheva}, {Devillepoix}, {Dietrich},
  {Eigenbrot}, {Erben}, {Ferreira}, {Foreman-Mackey}, {Fox}, {Freij}, {Garg},
  {Geda}, {Glattly}, {Gondhalekar}, {Gordon}, {Grant}, {Greenfield}, {Groener},
  {Guest}, {Gurovich}, {Handberg}, {Hart}, {Hatfield-Dodds}, {Homeier},
  {Hosseinzadeh}, {Jenness}, {Jones}, {Joseph}, {Kalmbach}, {Karamehmetoglu},
  {Ka{l}uszy{'n}ski}, {Kelley}, {Kern}, {Kerzendorf}, {Koch}, {Kulumani},
  {Lee}, {Ly}, {Ma}, {MacBride}, {Maljaars}, {Muna}, {Murphy}, {Norman},
  {O'Steen}, {Oman}, {Pacifici}, {Pascual}, {Pascual-Granado}, {Patil},
  {Perren}, {Pickering}, {Rastogi}, {Roulston}, {Ryan}, {Rykoff}, {Sabater},
  {Sakurikar}, {Salgado}, {Sanghi}, {Saunders}, {Savchenko}, {Schwardt},
  {Seifert-Eckert}, {Shih}, {Jain}, {Shukla}, {Sick}, {Simpson},
  {Singanamalla}, {Singer}, {Singhal}, {Sinha}, {Sip{H{o}}cz}, {Spitler},
  {Stansby}, {Streicher}, {{{S}}umak}, {Swinbank}, {Taranu}, {Tewary},
  {Tremblay}, {Val-Borro}, {Van Kooten}, {Vasovi{'c}}, {Verma}, {de Miranda
  Cardoso}, {Williams}, {Wilson}, {Winkel}, {Wood-Vasey}, {Xue}, {Yoachim},
  {Zhang}, {Zonca}, \& {Astropy Project Contributors}}]{astropy:2022}
{Astropy Collaboration}, {Price-Whelan}, A.~M., {Lim}, P.~L., {et~al.} 2022,
  \apj, 935, 167

\bibitem[{{Astropy Collaboration} {et~al.}(2018){Astropy Collaboration},
  {Price-Whelan}, {Sip{\H{o}}cz}, {G{\"u}nther}, {Lim}, {Crawford}, {Conseil},
  {Shupe}, {Craig}, {Dencheva}, {Ginsburg}, {Vand erPlas}, {Bradley},
  {P{\'e}rez-Su{\'a}rez}, {de Val-Borro}, {Aldcroft}, {Cruz}, {Robitaille},
  {Tollerud}, {Ardelean}, {Babej}, {Bach}, {Bachetti}, {Bakanov}, {Bamford},
  {Barentsen}, {Barmby}, {Baumbach}, {Berry}, {Biscani}, {Boquien}, {Bostroem},
  {Bouma}, {Brammer}, {Bray}, {Breytenbach}, {Buddelmeijer}, {Burke},
  {Calderone}, {Cano Rodr{\'\i}guez}, {Cara}, {Cardoso}, {Cheedella}, {Copin},
  {Corrales}, {Crichton}, {D'Avella}, {Deil}, {Depagne}, {Dietrich}, {Donath},
  {Droettboom}, {Earl}, {Erben}, {Fabbro}, {Ferreira}, {Finethy}, {Fox},
  {Garrison}, {Gibbons}, {Goldstein}, {Gommers}, {Greco}, {Greenfield},
  {Groener}, {Grollier}, {Hagen}, {Hirst}, {Homeier}, {Horton}, {Hosseinzadeh},
  {Hu}, {Hunkeler}, {Ivezi{\'c}}, {Jain}, {Jenness}, {Kanarek}, {Kendrew},
  {Kern}, {Kerzendorf}, {Khvalko}, {King}, {Kirkby}, {Kulkarni}, {Kumar},
  {Lee}, {Lenz}, {Littlefair}, {Ma}, {Macleod}, {Mastropietro}, {McCully},
  {Montagnac}, {Morris}, {Mueller}, {Mumford}, {Muna}, {Murphy}, {Nelson},
  {Nguyen}, {Ninan}, {N{\"o}the}, {Ogaz}, {Oh}, {Parejko}, {Parley}, {Pascual},
  {Patil}, {Patil}, {Plunkett}, {Prochaska}, {Rastogi}, {Reddy Janga},
  {Sabater}, {Sakurikar}, {Seifert}, {Sherbert}, {Sherwood-Taylor}, {Shih},
  {Sick}, {Silbiger}, {Singanamalla}, {Singer}, {Sladen}, {Sooley},
  {Sornarajah}, {Streicher}, {Teuben}, {Thomas}, {Tremblay}, {Turner},
  {Terr{\'o}n}, {van Kerkwijk}, {de la Vega}, {Watkins}, {Weaver}, {Whitmore},
  {Woillez}, {Zabalza}, \& {Astropy Contributors}}]{astropy:2018}
{Astropy Collaboration}, {Price-Whelan}, A.~M., {Sip{\H{o}}cz}, B.~M., {et~al.}
  2018, \aj, 156, 123

\bibitem[{{Astropy Collaboration} {et~al.}(2013){Astropy Collaboration},
  {Robitaille}, {Tollerud}, {Greenfield}, {Droettboom}, {Bray}, {Aldcroft},
  {Davis}, {Ginsburg}, {Price-Whelan}, {Kerzendorf}, {Conley}, {Crighton},
  {Barbary}, {Muna}, {Ferguson}, {Grollier}, {Parikh}, {Nair}, {Unther},
  {Deil}, {Woillez}, {Conseil}, {Kramer}, {Turner}, {Singer}, {Fox}, {Weaver},
  {Zabalza}, {Edwards}, {Azalee Bostroem}, {Burke}, {Casey}, {Crawford},
  {Dencheva}, {Ely}, {Jenness}, {Labrie}, {Lim}, {Pierfederici}, {Pontzen},
  {Ptak}, {Refsdal}, {Servillat}, \& {Streicher}}]{astropy:2013}
{Astropy Collaboration}, {Robitaille}, T.~P., {Tollerud}, E.~J., {et~al.} 2013,
  \aap, 558, A33

\bibitem[{Bagley {et~al.}(2023)Bagley, Finkelstein, Koekemoer, Ferguson,
  Arrabal~Haro, Dickinson, Kartaltepe, Papovich, P{\'e}rez-Gonz{\'a}lez,
  Pirzkal, Somerville, Willmer, Yang, Yung, Fontana, Grazian, Grogin,
  Hirschmann, Kewley, Kirkpatrick, Kocevski, Lotz, Medrano, Morales,
  Pentericci, Ravindranath, Trump, Wilkins, Calabr{\`o}, Cooper, Costantin,
  de~la Vega, Hilbert, Hutchison, Larson, Lucas, McGrath, Ryan, Wang, \&
  Wuyts}]{Bagley.M:2023}
Bagley, M.~B., Finkelstein, S.~L., Koekemoer, A.~M., {et~al.} 2023, \apjl, 946,
  L12

\bibitem[{{Bakx} {et~al.}(2021){Bakx}, {Sommovigo}, {Carniani}, {Ferrara},
  {Akins}, {Fujimoto}, {Hagimoto}, {Knudsen}, {Pallottini}, {Tamura}, \&
  {Watson}}]{Bakx}
{Bakx}, T. J. L.~C., {Sommovigo}, L., {Carniani}, S., {et~al.} 2021, \mnras,
  508, L58

\bibitem[{Berg {et~al.}(2021)Berg, Chisholm, Erb, Skillman, Pogge, \&
  Olivier}]{Berg2021}
Berg, D.~A., Chisholm, J., Erb, D.~K., {et~al.} 2021, \apj, 922, 170

\bibitem[{{Bik} {et~al.}(2024){Bik}, {{\'A}lvarez-M{\'a}rquez}, {Colina},
  {Crespo G{\'o}mez}, {Peissker}, {Walter}, {Boogaard}, {{\"O}stlin}, {Greve},
  {Wright}, \& et~al.}]{Bik2024}
{Bik}, A., {{\'A}lvarez-M{\'a}rquez}, J., {Colina}, L., {et~al.} 2024, \aap,
  686, A3

\bibitem[{{Bik} {et~al.}(2026){Bik}, {{\'A}lvarez-M{\'a}rquez}, {Crespo
  G{\'o}mez}, {Colina}, {P{\'e}rez-Gonz{\'a}lez}, {{\"O}stlin}, {Blanco
  Prieto}, {Melinder}, {Langeroodi}, {Wright}, {Algera}, {Boogaard}, {Caputi},
  {Gillman}, {Greve}, {Hjorth}, {Iani}, {Kendrew}, {Labiano Ortega}, {Perna},
  {Prieto Jimenez}, {Pye}, {Rinaldi}, {van der Werf}, {Walter}, {Pei{\ss}ker},
  {Eckart}, {Henning}, \& {G{\"u}del}}]{Birk2026}
{Bik}, A., {{\'A}lvarez-M{\'a}rquez}, J., {Crespo G{\'o}mez}, A., {et~al.}
  2026, arXiv e-prints, arXiv:2604.22460

\bibitem[{B{\"o}ker {et~al.}(2023)B{\"o}ker, Beck, Birkmann, Giardino, Keyes,
  Kumari, Muzerolle, Rawle, Zeidler, Abul-Huda, de~Oliveira, Arribas, Bechtold,
  Bhatawdekar, Bonaventura, Bunker, Cameron, Carniani, Charlot, Curti,
  Espinoza, Ferruit, Franx, Jakobsen, Karakla, L{\'o}pez-Caniego,
  L{\"u}tzgendorf, Maiolino, Manjavacas, Marston, Moseley, Ogle, Perna,
  Pe{\~n}a-Guerrero, Pirzkal, Plesha, Proffitt, Rauscher, Rix, Rodr{\'\i}guez
  Del~Pino, Rustamkulov, Sabbi, Sing, Sirianni, te~Plate, {\'U}beda, Wahlgren,
  Wislowski, Wu, \& Willott}]{NIRSpec}
B{\"o}ker, T., Beck, T.~L., Birkmann, S.~M., {et~al.} 2023, \pasp, 135, 038001

\bibitem[{{Bowler} {et~al.}(2024){Bowler}, {Inami}, {Sommovigo}, {Smit},
  {Algera}, {Aravena}, {Barrufet}, {Bouwens}, {da Cunha}, {Cullen}, {Dayal},
  {De Looze}, {Dunlop}, {Fudamoto}, {Mauerhofer}, {McLure}, {Stefanon},
  {Schneider}, {Ferrara}, {Graziani}, {Hodge}, {Nanayakkara}, {Palla},
  {Schouws}, {Stark}, \& {van der Werf}}]{Bowler2024}
{Bowler}, R.~A.~A., {Inami}, H., {Sommovigo}, L., {et~al.} 2024, \mnras, 527,
  5808

\bibitem[{{Boyett} {et~al.}(2024){Boyett}, {Bunker}, {Curtis-Lake},
  {Chevallard}, {Cameron}, {Jones}, {Saxena}, {Charlot}, {Curti}, {Wallace},
  {Arribas}, {Carniani}, {Willott}, {Alberts}, {Eisenstein}, {Hainline},
  {Hausen}, {Johnson}, {Rieke}, {Robertson}, {Stark}, {Tacchella}, {Williams},
  {Chen}, {Egami}, {Endsley}, {Kumari}, {Laseter}, {Looser}, {Maseda},
  {Scholtz}, {Shivaei}, {Simmonds}, {Smit}, {{\"U}bler}, \&
  {Witstok}}]{Boyett2024}
{Boyett}, K., {Bunker}, A.~J., {Curtis-Lake}, E., {et~al.} 2024, \mnras, 535,
  1796

\bibitem[{Bradač {et~al.}(2024)Bradač, Strait, Mowla, Iyer, Noirot, Willott,
  Brammer, Abraham, Asada, Desprez, Estrada-Carpenter, Harshan, Martis,
  Matharu, Muzzin, Rihtaršič, Sarrouh, \&
  Sawicki}]{MACS1149-JD1-bradac_star_2024}
Bradač, M., Strait, V., Mowla, L., {et~al.} 2024, \apj, 961, L21

\bibitem[{Bradley {et~al.}(2026)Bradley, Sipőcz, Robitaille, Tollerud,
  Vinícius, Deil, Barbary, Wilson, Busko, Donath, Günther, Cara, Lim,
  Meßlinger, Conseil, Droettboom, Bostroem, Bray, Bratholm, Burnett, Jamieson,
  Ginsburg, Taranu, Barentsen, Craig, Morris, Perrin, \&
  Rathi}]{bradley_2026_19636730}
Bradley, L., Sipőcz, B.~M., Robitaille, T.~P., {et~al.} 2026, Photutils,
  Zenodo, v3.0.0,
  doi:\href{https://doi.org/10.5281/zenodo.19636730}{10.5281/zenodo.19636730}

\bibitem[{{Bradley} {et~al.}(2008){Bradley}, {Bouwens}, {Ford}, {Illingworth},
  {Jee}, {Benítez}, {Broadhurst}, {Franx}, {Frye}, {Infante}, {Motta},
  {Rosati}, {White}, \& {Zheng}}]{bradley_discovery_2008}
{Bradley}, L.~D., {Bouwens}, R.~J., {Ford}, H.~C., {et~al.} 2008, \apj, 678,
  647

\bibitem[{Buat \& Xu(1996)}]{IRX}
Buat, V. \& Xu, C. 1996, \aap, 306, 61

\bibitem[{Bushouse {et~al.}(2023)Bushouse, Eisenhamer, Dencheva, Davies,
  Greenfield, Morrison, Hodge, Simon, Grumm, Droettboom, Slavich, Sosey, Pauly,
  Miller, Jedrzejewski, Hack, Davis, Crawford, Law, Gordon, Regan, Cara,
  MacDonald, Bradley, Shanahan, Jamieson, Teodoro, \&
  Williams}]{Bushouse.H:2023}
Bushouse, H., Eisenhamer, J., Dencheva, N., {et~al.} 2023, JWST Calibration
  Pipeline

\bibitem[{{Calzetti}(2013)}]{Calzetti2012}
{Calzetti}, D. 2013, in Secular Evolution of Galaxies, ed.
  J.~{Falc{\'o}n-Barroso} \& J.~H. {Knapen}, 419

\bibitem[{Calzetti {et~al.}(2000)Calzetti, Armus, Bohlin, Kinney, Koornneef, \&
  Storchi-Bergmann}]{calzetti_dust_2000}
Calzetti, D., Armus, L., Bohlin, R.~C., {et~al.} 2000, \apj, 533, 682

\bibitem[{Cameron {et~al.}(2023)}]{Cameron2023}
Cameron, A.~J. {et~al.} 2023, \aap, 677, A115

\bibitem[{Cardelli {et~al.}(1989)Cardelli, Clayton, \&
  Mathis}]{cardelli_relationship_1989}
Cardelli, J.~A., Clayton, G.~C., \& Mathis, J.~S. 1989, \apj, 345, 245

\bibitem[{{Catal{\'a}n-Torrecilla} {et~al.}(2015){Catal{\'a}n-Torrecilla}, {Gil
  de Paz}, {Castillo-Morales}, {Iglesias-P{\'a}ramo}, {S{\'a}nchez},
  {Kennicutt}, {P{\'e}rez-Gonz{\'a}lez}, {Marino}, {Walcher}, {Husemann},
  {Garc{\'\i}a-Benito}, {Mast}, {Gonz{\'a}lez Delgado}, {Mu{\~n}oz-Mateos},
  {Bland-Hawthorn}, {Bomans}, {Del Olmo}, {Galbany}, {Gomes}, {Kehrig},
  {L{\'o}pez-S{\'a}nchez}, {Mendoza}, {Monreal-Ibero}, {P{\'e}rez-Torres},
  {S{\'a}nchez-Bl{\'a}zquez}, {Vilchez}, \& {CALIFA
  Collaboration}}]{CatalanTorrecilla2015}
{Catal{\'a}n-Torrecilla}, C., {Gil de Paz}, A., {Castillo-Morales}, A.,
  {et~al.} 2015, \aap, 584, A87

\bibitem[{{Ceverino} {et~al.}(2012){Ceverino}, {Dekel}, {Mandelker},
  {Bournaud}, {Burkert}, {Genzel}, \& {Primack}}]{Ceverino2012}
{Ceverino}, D., {Dekel}, A., {Mandelker}, N., {et~al.} 2012, \mnras, 420, 3490

\bibitem[{{Ceverino} {et~al.}(2017){Ceverino}, {Glover}, \&
  {Klessen}}]{Ceverino2017}
{Ceverino}, D., {Glover}, S. C.~O., \& {Klessen}, R.~S. 2017, \mnras, 470, 2791

\bibitem[{{Ceverino} {et~al.}(2018){Ceverino}, {Klessen}, \&
  {Glover}}]{Ceverino2018}
{Ceverino}, D., {Klessen}, R.~S., \& {Glover}, S. C.~O. 2018, \mnras, 480, 4842

\bibitem[{Cormier {et~al.}(2015)Cormier, Madden, Lebouteiller, Abel, Hony,
  {et~al.}}]{Cormier2015}
Cormier, D., Madden, S.~C., Lebouteiller, V., {et~al.} 2015, \aap, 578, A53

\bibitem[{Cortes {et~al.}(2025)Cortes, Carpenter, Kameno, Loomis, Vila-Vilaro,
  Immer, Vlahakis, Law, Stoehr, Saini, \& Hales}]{ALMAHandbook2025}
Cortes, P.~C., Carpenter, J., Kameno, S., {et~al.} 2025, ALMA Technical
  Handbook, ALMA Doc. 12.3, ver. 1.5

\bibitem[{{Crespo G{\'o}mez} {et~al.}(2024){Crespo G{\'o}mez}, {Colina},
  {{\'A}lvarez-M{\'a}rquez}, {Bik}, {Boogaard}, {{\"O}stlin}, {Pei{\ss}ker},
  {Walter}, {Labiano}, {P{\'e}rez-Gonz{\'a}lez}, \& et~al.}]{Alex2024}
{Crespo G{\'o}mez}, A., {Colina}, L., {{\'A}lvarez-M{\'a}rquez}, J., {et~al.}
  2024, \aap, 691, A325

\bibitem[{{Crespo G{\'o}mez} {et~al.}(2025){Crespo G{\'o}mez}, {Tamura},
  {Colina}, {{\'A}lvarez-M{\'a}rquez}, {Hashimoto}, {Marques-Chaves},
  {Nakazato}, {Blanco-Prieto}, {Sunaga}, {Costantin}, {Inoue}, {Hamada},
  {Arribas}, {Ceverino}, {Hagimoto}, {Mawatari}, {Osone}, {Sugahara},
  {Harikane}, {Lee}, {Taniguchi}, \& {Umehata}}]{Alex2025}
{Crespo G{\'o}mez}, A., {Tamura}, Y., {Colina}, L., {et~al.} 2025, arXiv
  e-prints, arXiv:2511.14658

\bibitem[{De~Looze {et~al.}(2014)De~Looze, Cormier, Lebouteiller,
  {et~al.}}]{DeLooze2014}
De~Looze, I., Cormier, D., Lebouteiller, V., {et~al.} 2014, \aap, 568

\bibitem[{Dessauges-Zavadsky {et~al.}(2020)Dessauges-Zavadsky, Ginolfi, Pozzi,
  Béthermin, Fudamoto, Oesch, Richard, Schaerer, Faisst, Khusanova, Loiacono,
  Le~Fèvre, Capak, Cassata, Silverman, Yan, Amorin, Bardelli, Boquien,
  Cimatti, Davidzon, Enia, Fujimoto, Giavalisco, Hathi, Ibar, Jones, Koekemoer,
  Lagache, Lemaux, Magdis, Maiolino, Mancini, Narayanan, Morselli,
  Mendez-Hernandez, Pentericci, Riechers, Sánchez, Talia, Tasca, Thomas, Toft,
  Vallini, Vergani, Zamorani, \& Zucca}]{Dessauges-Zavadsky2020}
Dessauges-Zavadsky, M., Ginolfi, M., Pozzi, F., {et~al.} 2020, \aap, 643, A5

\bibitem[{{D'Eugenio} {et~al.}(2024){D'Eugenio}, {P{\'e}rez-Gonz{\'a}lez},
  {Maiolino}, {Scholtz}, {Perna}, {Circosta}, {{\"U}bler}, {Arribas},
  {B{\"o}ker}, {Bunker}, {Carniani}, {Charlot}, {Chevallard}, {Cresci},
  {Curtis-Lake}, {Jones}, {Kumari}, {Lamperti}, {Looser}, {Parlanti}, {Rix},
  {Robertson}, {Rodr{\'\i}guez Del Pino}, {Tacchella}, {Venturi}, \&
  {Willott}}]{DEugenio2024}
{D'Eugenio}, F., {P{\'e}rez-Gonz{\'a}lez}, P.~G., {Maiolino}, R., {et~al.}
  2024, Nature Astronomy, 8, 1443

\bibitem[{{Duan} {et~al.}(2025){Duan}, {Conselice}, {Li}, {Austin}, {Harvey},
  {Adams}, {Duncan}, {Trussler}, {Ferreira}, {Westcott}, {Harris}, {Windhorst},
  {Holwerda}, {Broadhurst}, {Coe}, {Cohen}, {Du}, {Driver}, {Frye}, {Grogin},
  {Hathi}, {Jansen}, {Koekemoer}, {Marshall}, {Nonino}, {Ortiz}, {Pirzkal},
  {Robotham}, {Ryan}, {Summers}, {D'Silva}, {Willmer}, \& {Yan}}]{Duan2025}
{Duan}, Q., {Conselice}, C.~J., {Li}, Q., {et~al.} 2025, \mnras, 540, 774

\bibitem[{{Ferrara} {et~al.}(2022){Ferrara}, {Sommovigo}, {Dayal},
  {Pallottini}, {Bouwens}, {Gonzalez}, {Inami}, {Smit}, {Bowler}, {Endsley},
  {Oesch}, {Schouws}, {Stark}, {Stefanon}, {Aravena}, {da Cunha}, {De Looze},
  {Fudamoto}, {Graziani}, {Hodge}, {Riechers}, {Schneider}, {Algera},
  {Barrufet}, {Hygate}, {Labb{\'e}}, {Li}, {Nanayakkara}, {Topping}, \& {van
  der Werf}}]{Ferrara2022}
{Ferrara}, A., {Sommovigo}, L., {Dayal}, P., {et~al.} 2022, \mnras, 512, 58

\bibitem[{{Finkelstein} {et~al.}(2023){Finkelstein}, {Bagley}, {Ferguson},
  {Wilkins}, {Kartaltepe}, {Papovich}, {Yung}, {Arrabal Haro}, {Behroozi},
  {Dickinson}, {Kocevski}, {Koekemoer}, {Larson}, {Le Bail}, {Morales},
  {{P{\'e}rez-Gonz{\'a}lez}}, {Burgarella}, {Dav{\'e}}, {Hirschmann},
  {Somerville}, {Wuyts}, {Bromm}, {Casey}, {Fontana}, {Fujimoto}, {Gardner},
  {Giavalisco}, {Grazian}, {Grogin}, {Hathi}, {Hutchison}, {Jha}, {Jogee},
  {Kewley}, {Kirkpatrick}, {Long}, {Lotz}, {Pentericci}, {Pierel}, {Pirzkal},
  {Ravindranath}, {Ryan}, {Trump}, {Yang}, {Bhatawdekar}, {Bisigello}, {Buat},
  {Calabr{\`o}}, {Castellano}, {Cleri}, {Cooper}, {Croton}, {Daddi}, {Dekel},
  {Elbaz}, {Franco}, {Gawiser}, {Holwerda}, {Huertas-Company}, {Jaskot},
  {Leung}, {Lucas}, {Mobasher}, {Pandya}, {Tacchella}, {Weiner}, \&
  {Zavala}}]{finkelstein_ceers_2023}
{Finkelstein}, S.~L., {Bagley}, M.~B., {Ferguson}, H.~C., {et~al.} 2023, \apjl,
  946, L13

\bibitem[{Fisher {et~al.}(2026)Fisher, Bowler, Cochrane, Rowland, Stefanon,
  {et~al.}}]{Fisher2026}
Fisher, R., Bowler, R. A.~A., Cochrane, R.~K., {et~al.} 2026, \mnras, 546,
  stag049

\bibitem[{Fisher {et~al.}(2025{\natexlab{a}})Fisher, Bowler, Stefanon, Rowland,
  Algera, {et~al.}}]{fisher_rebels-ifu_2025}
Fisher, R., Bowler, R. A.~A., Stefanon, M., {et~al.} 2025{\natexlab{a}},
  \mnras, 539, 109

\bibitem[{Fisher {et~al.}(2025{\natexlab{b}})Fisher, Bowler, Stefanon, Rowland,
  Algera, {et~al.}}]{Fisher2025}
Fisher, R., Bowler, R. A.~A., Stefanon, M., {et~al.} 2025{\natexlab{b}},
  \mnras, 539, 109

\bibitem[{{Fudamoto} {et~al.}(2026){Fudamoto}, {Inoue}, {Bouwens}, {Inami},
  {Smit}, {Stark}, {Aravena}, {Pallottini}, {Hashimoto}, {Oguri}, {Algera},
  {Bowler}, {da Cunha}, {Dayal}, {Ferrara}, {Fujimoto}, {Heintz}, {Hygate},
  {van Leeuwen}, {De Looze}, {Rowland}, {Stefanon}, {Sugahara}, {Witstok}, \&
  {van der Werf}}]{Fudamoto25}
{Fudamoto}, Y., {Inoue}, A.~K., {Bouwens}, R., {et~al.} 2026, \apj, 1004, 194

\bibitem[{{Fujimoto} {et~al.}(2025){Fujimoto}, {Ouchi}, {Kohno}, {Valentino},
  {Giménez-Arteaga}, {Brammer}, {Furtak}, {Kohandel}, {Oguri}, {Pallottini},
  {Richard}, {Zitrin}, {Bauer}, {Boylan-Kolchin}, {Dessauges-Zavadsky},
  {Egami}, {Finkelstein}, {Ma}, {Smail}, {Watson}, {Hutchison}, {Rigby},
  {Welch}, \& et~al.}]{fujimoto_primordial_2025}
{Fujimoto}, S., {Ouchi}, M., {Kohno}, K., {et~al.} 2025, Nature Astronomy, 9,
  1553

\bibitem[{Fujimoto {et~al.}(2024)Fujimoto, Ouchi, Nakajima, Harikane, Isobe,
  Brammer, Oguri, {et~al.}}]{SEIJI_SMACS}
Fujimoto, S., Ouchi, M., Nakajima, K., {et~al.} 2024, \apj, 964, 146

\bibitem[{{Gaia Collaboration}(2023)}]{GaiaCollaboration2023}
{Gaia Collaboration}. 2023, \aap, 674, A1

\bibitem[{{Gim{\'e}nez-Arteaga} {et~al.}(2024){Gim{\'e}nez-Arteaga},
  {Fujimoto}, {Valentino}, {Brammer}, {Mason}, {Rizzo}, {Rusakov}, {Colina},
  {Prieto-Lyon}, {Oesch}, {Espada}, {Heintz}, {Knudsen}, {Dessauges-Zavadsky},
  {Laporte}, {Lee}, {Magdis}, {Ono}, {Ao}, {Ouchi}, {Kohno}, \&
  {Koekemoer}}]{GimenezArteaga2024}
{Gim{\'e}nez-Arteaga}, C., {Fujimoto}, S., {Valentino}, F., {et~al.} 2024,
  \aap, 686, A63

\bibitem[{{Harikane} {et~al.}(2025){Harikane}, {Sanders}, {Ellis}, {Jones},
  {Ouchi}, {Laporte}, {Roberts-Borsani}, {Katz}, {Nakajima}, {Ono}, \&
  {Gupta}}]{Harikane2025}
{Harikane}, Y., {Sanders}, R.~L., {Ellis}, R., {et~al.} 2025, \apj, 993, 204

\bibitem[{{Harshan} {et~al.}(2024){Harshan}, {Tripodi}, {Martis},
  {Rihtar{\v{s}}i{\v{c}}}, {Brada{\v{c}}}, {Asada}, {Brammer}, {Desprez},
  {Estrada-Carpenter}, {Matharu}, {Markov}, {Muzzin}, {Mowla}, {Noirot},
  {Sarrouh}, {Sawicki}, {Strait}, \& {Willott}}]{MACS0416-Y1_Harshan}
{Harshan}, A., {Tripodi}, R., {Martis}, N.~S., {et~al.} 2024, \apjl, 977, L36

\bibitem[{Hashimoto {et~al.}(2023)Hashimoto, {\'A}lvarez-M{\'a}rquez, Fudamoto,
  Colina, Inoue, Nakazato, Ceverino, Yoshida, Costantin, Sugahara,
  Crespo~G{\'o}mez, Blanco-Prieto, Mawatari, Arribas, Marques-Chaves,
  Pereira-Santaella, Bakx, Hagimoto, Hashigaya, Matsuo, Tamura, Usui, \&
  Ren}]{Hashimoto-RIOJA}
Hashimoto, T., {\'A}lvarez-M{\'a}rquez, J., Fudamoto, Y., {et~al.} 2023, \apjl,
  955, L2

\bibitem[{Hashimoto {et~al.}(2019)Hashimoto, Inoue, Mawatari, Tamura, Matsuo,
  Furusawa, Harikane, Shibuya, Knudsen, Kohno, Ono, Zackrisson, Okamoto,
  Kashikawa, Oesch, Ouchi, Ota, Shimizu, Taniguchi, Umehata, \&
  Watson}]{B14-Hashimoto}
Hashimoto, T., Inoue, A.~K., Mawatari, K., {et~al.} 2019, \pasj, 71, 71

\bibitem[{{Hashimoto} {et~al.}(2018){Hashimoto}, {Laporte}, {Mawatari},
  {Ellis}, {Inoue}, {Zackrisson}, {Roberts-Borsani}, {Zheng}, {Tamura},
  {Bauer}, {Fletcher}, {Harikane}, {Hatsukade}, {Hayatsu}, {Matsuda}, {Matsuo},
  {Okamoto}, {Ouchi}, {Pell{\'o}}, {Rydberg}, {Shimizu}, {Taniguchi},
  {Umehata}, \& {Yoshida}}]{Hashimoto2018}
{Hashimoto}, T., {Laporte}, N., {Mawatari}, K., {et~al.} 2018, \nat, 557, 392

\bibitem[{Heintz {et~al.}(2025)Heintz, Watson, Valentino, Gottumukkala,
  Narayanan, Yates, Terp, Nezhad, Weaver, Witstok, Brammer, Andersen, Sneppen,
  Pollock, Algera, Rowland, Oesch, Magdis, Nikopoulos, \&
  Knudsen}]{heintz_inefficient_2025}
Heintz, K.~E., Watson, D., Valentino, F., {et~al.} 2025, arXiv e-prints
  [\eprint[arXiv]{2510.07936}]

\bibitem[{{Hodge} {et~al.}(2012){Hodge}, {Carilli}, {Walter}, {de Blok},
  {Riechers}, {Daddi}, \& {Lentati}}]{Hodge2012}
{Hodge}, J.~A., {Carilli}, C.~L., {Walter}, F., {et~al.} 2012, \apj, 760, 11

\bibitem[{{Hu} {et~al.}(2024){Hu}, {Papovich}, {Dickinson}, {Kennicutt},
  {Shen}, {Amor{\'\i}n}, {Arrabal Haro}, {Bagley}, {Bhatawdekar}, {Cleri},
  {Cole}, {Dekel}, {de la Vega}, {Finkelstein}, {Grogin}, {Hathi},
  {Hirschmann}, {Holwerda}, {Hutchison}, {Jung}, {Koekemoer}, {Kartaltepe},
  {Lucas}, {Llerena}, {Mascia}, {Mobasher}, {Napolitano}, {Newman},
  {Pentericci}, {P{\'e}rez-Gonz{\'a}lez}, {Trump}, {Wilkins}, \&
  {Yung}}]{Hu2024}
{Hu}, W., {Papovich}, C., {Dickinson}, M., {et~al.} 2024, \apj, 971, 21

\bibitem[{{Hunter}(2007)}]{Hunter2007}
{Hunter}, J.~D. 2007, Computing in Science and Engineering, 9, 90

\bibitem[{Hygate {et~al.}(2023)Hygate, Hodge, da~Cunha, Rybak, Schouws,
  {et~al.}}]{Hygate2023}
Hygate, A. P.~S., Hodge, J.~A., da~Cunha, E., {et~al.} 2023, \mnras, 524, 1775

\bibitem[{Inami {et~al.}(2022)Inami, Algera, Schouws, Sommovigo, Bouwens, Smit,
  Stefanon, Bowler, Endsley, Ferrara, Oesch, Stark, {et~al.}}]{Inami-REBELS}
Inami, H., Algera, H. S.~B., Schouws, S., {et~al.} 2022, \mnras, 515, 3126

\bibitem[{{Inoue} {et~al.}(2020){Inoue}, {Hashimoto}, {Chihara}, \&
  {Koike}}]{Akio2020}
{Inoue}, A.~K., {Hashimoto}, T., {Chihara}, H., \& {Koike}, C. 2020, \mnras,
  495, 1577

\bibitem[{{Inoue} \& {Yoshida}(2018)}]{Inoue2018}
{Inoue}, S. \& {Yoshida}, N. 2018, \mnras, 474, 3466

\bibitem[{Isobe {et~al.}(2023)Isobe, Ouchi, Nakajima, Harikane, Ono, Xu, Zhang,
  \& Umeda}]{isobe_redshift_2023}
Isobe, Y., Ouchi, M., Nakajima, K., {et~al.} 2023, \apj, 956, 139

\bibitem[{Jakobsen {et~al.}(2022)Jakobsen, Ferruit, Alves~de Oliveira, Arribas,
  Bagnasco, Barho, Beck, Birkmann, B{\"o}ker, Bunker, Charlot, de~Jong,
  de~Marchi, Ehrenwinkler, Falcolini, Fels, Franx, Franz, Funke, Giardino,
  Gnata, Holota, Honnen, Jensen, Jentsch, Johnson, Jollet, Karl, Kling,
  K{\"o}hler, Kolm, Kumari, Lander, Lemke, L{\'o}pez-Caniego, L{\"u}tzgendorf,
  Maiolino, Manjavacas, Marston, Maschmann, Maurer, Messerschmidt, Moseley,
  Mosner, Mott, Muzerolle, Pirzkal, Pittet, Plitzke, Posselt, Rapp, Rauscher,
  Rawle, Rix, R{\"o}del, Rumler, Sabbi, Salvignol, Schmid, Sirianni, Smith,
  Strada, te~Plate, Valenti, Wettemann, Wiehe, Wiesmayer, Willott, Wright,
  Zeidler, \& Zincke}]{jakobsen_near-infrared_2022}
Jakobsen, P., Ferruit, P., Alves~de Oliveira, C., {et~al.} 2022, \aap, 661, A80

\bibitem[{{Jarugula} {et~al.}(2021){Jarugula}, {Vieira}, {Weiss}, {Spilker},
  {Aravena}, {Archipley}, {B{\'e}thermin}, {Chapman}, {Dong}, {Greve},
  {Harrington}, {Hayward}, {Hezaveh}, {Hill}, {Litke}, {Malkan}, {Marrone},
  {Narayanan}, {Phadke}, {Reuter}, \& {Rotermund}}]{Jarugula2021}
{Jarugula}, S., {Vieira}, J.~D., {Weiss}, A., {et~al.} 2021, \apj, 921, 97

\bibitem[{{Jones} {et~al.}(2026{\natexlab{a}}){Jones}, {Bowler}, {Bunker},
  {Curti}, {Arribas}, {Carniani}, {Charlot}, {Perna}, {Rodr{\'\i}guez Del
  Pino}, {{\"U}bler}, {Willott}, {Chevallard}, {Cresci}, {Parlanti}, {Scholtz},
  \& {Venturi}}]{B14-Jones}
{Jones}, G.~C., {Bowler}, R. A.~A., {Bunker}, A.~J., {et~al.}
  2026{\natexlab{a}}, \mnras, 547, stag336

\bibitem[{Jones {et~al.}(2025)Jones, Bunker, Telikova, Arribas, Carniani,
  Charlot, D'Eugenio, Maiolino, Perna, Rodríguez Del~Pino, Übler, Willott,
  Aravena, Böker, Cresci, Curti, González-López, Herrera-Camus, Lamperti,
  Parlanti, Pérez-González, \& Villanueva}]{Jones_ga-nifs}
Jones, G.~C., Bunker, A.~J., Telikova, K., {et~al.} 2025, \mnras, 540, 3311

\bibitem[{{Jones} {et~al.}(2026{\natexlab{b}}){Jones}, {{\"U}bler}, {Maiolino},
  {Ji}, {Marconi}, {D'Eugenio}, {Arribas}, {Bunker}, {Carniani}, {Charlot},
  {Cresci}, {Inayoshi}, {Isobe}, {Juod{\v{z}}balis}, {Mazzolari},
  {P{\'e}rez-Gonz{\'a}lez}, {Perna}, {Schneider}, {Scholtz}, \&
  {Tacchella}}]{Jones2026}
{Jones}, G.~C., {{\"U}bler}, H., {Maiolino}, R., {et~al.} 2026{\natexlab{b}},
  \mnras, 546, stag115

\bibitem[{{Jones} {et~al.}(2024){Jones}, {{\"U}bler}, {Perna}, {Arribas},
  {Bunker}, {Carniani}, {Charlot}, {Maiolino}, {Del Pino}, {Willott}, {Bowler},
  {B{\"o}ker}, {Cameron}, {Chevallard}, {Cresci}, {Curti}, {D'Eugenio},
  {Kumari}, {Saxena}, {Scholtz}, {Venturi}, \& {Witstok}}]{Jones2024-HFLS3}
{Jones}, G.~C., {{\"U}bler}, H., {Perna}, M., {et~al.} 2024, \aap, 682, A122

\bibitem[{{Kennicutt} \& {Evans}(2012)}]{Kennicutt2009}
{Kennicutt}, R.~C. \& {Evans}, N.~J. 2012, \araa, 50, 531

\bibitem[{Kewley {et~al.}(2019)Kewley, Nicholls, \&
  Sutherland}]{kewley_understanding_2019}
Kewley, L.~J., Nicholls, D.~C., \& Sutherland, R.~S. 2019, \araa, 57, 511

\bibitem[{Killi {et~al.}(2023)Killi, Watson, Fujimoto, Akins, Knudsen, Richard,
  Harikane, Rigopoulou, Rizzo, Ginolfi, Popping, \& Kokorev}]{killi_solar_2023}
Killi, M., Watson, D., Fujimoto, S., {et~al.} 2023, \mnras, 521, 2526

\bibitem[{{Kiyota} {et~al.}(2025){Kiyota}, {Ouchi}, {Xu}, {Nakazato}, {Soga},
  {Yajima}, {Fujimoto}, {Harikane}, {Nakajima}, {Ono}, {Sun}, {Kusakabe},
  {Ceverino}, {Hatsukade}, {Iono}, {Kohno}, \& {Nakanishi}}]{Kiyota2025}
{Kiyota}, T., {Ouchi}, M., {Xu}, Y., {et~al.} 2025, \apj, 995, 150

\bibitem[{{Knudsen} {et~al.}(2017){Knudsen}, {Watson}, {Frayer}, {Christensen},
  {Gallazzi}, {Michałowski}, {Richard}, \& {Zavala}}]{knudsen_merger_2017}
{Knudsen}, K.~K., {Watson}, D., {Frayer}, D., {et~al.} 2017, \mnras, 466, 138

\bibitem[{Knudsen {et~al.}(2025)Knudsen, Watson, Richard, Frayer, Fujimoto,
  {et~al.}}]{Knudsen2025}
Knudsen, K.~K., Watson, D., Richard, J., {et~al.} 2025, \aap, 701, A85

\bibitem[{{Komarova} {et~al.}(2026){Komarova}, {Stefanon}, {Laza-Ramos},
  {Algera}, {Aravena}, {Bouwens}, {Bowler}, {da Cunha}, {Dayal}, {Ferrara},
  {Fisher}, {Nanayakkara}, {Rowland}, {Schouws}, {Smit}, {Sommovigo}, {Stark},
  \& {van der Werf}}]{Komarova2025}
{Komarova}, L., {Stefanon}, M., {Laza-Ramos}, A., {et~al.} 2026, \apj, 1000,
  228

\bibitem[{Kroupa(2001)}]{Kroupa2001}
Kroupa, P. 2001, \mnras, 322, 231

\bibitem[{Law {et~al.}(2023)Law, Morrison, Argyriou, Patapis,
  {\'A}lvarez-M{\'a}rquez, Labiano, \& Vandenbussche}]{Law_2023}
Law, D.~R., Morrison, J.~E., Argyriou, I., {et~al.} 2023, \aj, 166, 45

\bibitem[{{Liu} {et~al.}(2019){Liu}, {Schinnerer}, {Groves}, {Magnelli},
  {Lang}, {Leslie}, {Jim{\'e}nez-Andrade}, {Riechers}, {Popping}, {Magdis},
  {Daddi}, {Sargent}, {Gao}, {Fudamoto}, {Oesch}, \& {Bertoldi}}]{Liu2019}
{Liu}, D., {Schinnerer}, E., {Groves}, B., {et~al.} 2019, \apj, 887, 235

\bibitem[{{Luridiana} {et~al.}(2015){Luridiana}, {Morisset}, \&
  {Shaw}}]{Luridiana2015}
{Luridiana}, V., {Morisset}, C., \& {Shaw}, R.~A. 2015, \aap, 573, A42

\bibitem[{{Marconcini} {et~al.}(2025){Marconcini}, {D'Eugenio}, {Maiolino},
  {Arribas}, {Bunker}, {Carniani}, {Charlot}, {Perna}, {Rodr{\'\i}guez Del
  Pino}, {{\"U}bler}, {P{\'e}rez-Gonz{\'a}lez}, {Willott}, {B{\"o}ker},
  {Cresci}, {Curti}, {Lamperti}, {Scholtz}, {Parlanti}, \&
  {Venturi}}]{Marconcini_CR7}
{Marconcini}, C., {D'Eugenio}, F., {Maiolino}, R., {et~al.} 2025, \aap, 699,
  A154

\bibitem[{Marconcini {et~al.}(2024)Marconcini, D’Eugenio, Maiolino, Arribas,
  Bunker, Carniani, Charlot, Perna, Rodríguez Del~Pino, Übler, Willott,
  Böker, Cresci, Curti, Jones, Lamperti, Parlanti, \&
  Venturi}]{MACS1149-Marconcini}
Marconcini, C., D’Eugenio, F., Maiolino, R., {et~al.} 2024, \mnras, 533, 2488

\bibitem[{{Marques-Chaves} {et~al.}(2026){Marques-Chaves}, {Schaerer},
  {Dessauges-Zavadsky}, {{\'A}lvarez-M{\'a}rquez}, {Hashimoto}, {Colina},
  {Inoue}, {Blanco-Prieto}, {Nakazato}, {Costantin}, {Arribas}, {Bakx},
  {Ceverino}, {Crespo G{\'o}mez}, {Fudamoto}, {Hagimoto}, {Hamada}, {Matsuoka},
  {Mawatari}, {Onoue}, {Osone}, {Ren}, {Sugahara}, {Terui}, \&
  {Yoshida}}]{RuiSHELLQs}
{Marques-Chaves}, R., {Schaerer}, D., {Dessauges-Zavadsky}, M., {et~al.} 2026,
  \aap, 711, A112

\bibitem[{{Marshall} {et~al.}(2023){Marshall}, {Perna}, {Willott}, {Maiolino},
  {Scholtz}, {{\"U}bler}, {Carniani}, {Arribas}, {L{\"u}tzgendorf}, {Bunker},
  {Charlot}, {Ferruit}, {Jakobsen}, {Rix}, {Rodr{\'\i}guez Del Pino},
  {B{\"o}ker}, {Cameron}, {Cresci}, {Curtis-Lake}, {Jones}, {Kumari},
  {P{\'e}rez-Gonz{\'a}lez}, \& {Reed}}]{Marshall2023}
{Marshall}, M.~A., {Perna}, M., {Willott}, C.~J., {et~al.} 2023, \aap, 678,
  A191

\bibitem[{{Mascia} {et~al.}(2023){Mascia}, {Pentericci}, {Saxena}, {Belfiori},
  {Calabr{\`o}}, {Castellano}, {Saldana-Lopez}, {Talia}, {Amor{\'\i}n},
  {Cullen}, {Garilli}, {Guaita}, {LLerena}, {McLure}, {Moresco}, {Santini}, \&
  {Schaerer}}]{Mascia2023}
{Mascia}, S., {Pentericci}, L., {Saxena}, A., {et~al.} 2023, \aap, 674, A221

\bibitem[{Matthee {et~al.}(2017)Matthee, Sobral, Boone, Röttgering, Schaerer,
  Girard, Pallottini, Vallini, Ferrara, Darvish, \& Mobasher}]{Matthee_2017}
Matthee, J., Sobral, D., Boone, F., {et~al.} 2017, \apj, 851, 145

\bibitem[{{Mawatari} {et~al.}(2026){Mawatari}, {Costantin}, {Usui},
  {Hashimoto}, {{\'A}lvarez-M{\'a}rquez}, {Sugahara}, {Colina}, {Inoue},
  {Osone}, {Arribas}, {Marques-Chaves}, {Nakazato}, {Hagimoto}, {Hashigaya},
  {Ceverino}, {Yoshida}, {Bakx}, {Fudamoto}, {Crespo G{\'o}mez}, {Matsuo},
  {Pereira-Santaella}, {Blanco-Prieto}, {Ren}, \& {Tamura}}]{Mawatari_RIOJA}
{Mawatari}, K., {Costantin}, L., {Usui}, M., {et~al.} 2026, \apj, 998, 119

\bibitem[{{Messa} {et~al.}(2026){Messa}, {Vanzella}, {Loiacono}, {Adamo},
  {Oguri}, {Sharon}, {Bradley}, {Christensen}, {Claeyssens}, {Richard},
  {Abdurro'uf}, {Bauer}, {Bergamini}, {Bolamperti}, {Brada{\v{c}}}, {Calura},
  {Coe}, {Diego}, {Grillo}, {Hsiao}, {Inoue}, {Fujimoto}, {Lombardi},
  {Meneghetti}, {Resseguier}, {Ricotti}, {Rosati}, {Welch}, {Windhorst}, {Xu},
  {Zackrisson}, {Zanella}, \& {Zitrin}}]{Messa2026}
{Messa}, M., {Vanzella}, E., {Loiacono}, F., {et~al.} 2026, \aap, 705, A173

\bibitem[{{Meurer} {et~al.}(1999){Meurer}, {Heckman}, \&
  {Calzetti}}]{meurer_dust_1999}
{Meurer}, G.~R., {Heckman}, T.~M., \& {Calzetti}, D. 1999, \apj, 521, 64

\bibitem[{{Micha{\l}owski}(2015)}]{michalowski_dust_2015}
{Micha{\l}owski}, M.~J. 2015, \aap, 577, A80

\bibitem[{{Morisset} {et~al.}(2020){Morisset}, {Luridiana},
  {Garc{\'\i}a-Rojas}, {G{\'o}mez-Llanos}, {Bautista}, \&
  {Mendoza}}]{Morisset2020}
{Morisset}, C., {Luridiana}, V., {Garc{\'\i}a-Rojas}, J., {et~al.} 2020, Atoms,
  8, 66

\bibitem[{Murphy {et~al.}(2011)Murphy, Condon, Schinnerer, Kennicutt, Calzetti,
  {et~al.}}]{Murphy2011}
Murphy, E.~J., Condon, J.~J., Schinnerer, E., {et~al.} 2011, \apj, 737, 67

\bibitem[{{Nakajima} {et~al.}(2023){Nakajima}, {Ouchi}, {Isobe}, {Harikane},
  {Zhang}, {Ono}, {Umeda}, \& {Oguri}}]{Nakajima2023}
{Nakajima}, K., {Ouchi}, M., {Isobe}, Y., {et~al.} 2023, \apjs, 269, 33

\bibitem[{{Nakazato} {et~al.}(2024){Nakazato}, {Ceverino}, \&
  {Yoshida}}]{nakazato_merger-driven_2024}
{Nakazato}, Y., {Ceverino}, D., \& {Yoshida}, N. 2024, \apj, 975, 238

\bibitem[{{Nakazato} {et~al.}(2026{\natexlab{a}}){Nakazato}, {Matsumoto},
  {Inoue}, {Ceverino}, {Hosokawa}, \& {Toyouchi}}]{Nakazato2026}
{Nakazato}, Y., {Matsumoto}, K., {Inoue}, A.~K., {et~al.} 2026{\natexlab{a}},
  arXiv e-prints, arXiv:2602.07347

\bibitem[{{Nakazato} {et~al.}(2026{\natexlab{b}}){Nakazato}, {Sugimura},
  {Inoue}, \& {Ricotti}}]{Nakazato25}
{Nakazato}, Y., {Sugimura}, K., {Inoue}, A.~K., \& {Ricotti}, M.
  2026{\natexlab{b}}, \apj, 998, 26

\bibitem[{Ormerod {et~al.}(2025)Ormerod, Witstok, Smit, de~Graaff, Helton,
  Maseda, Shivaei, Bunker, Carniani, D’Eugenio, Bhatawdekar, Chevallard,
  Franx, Kumari, Maiolino, Rinaldi, Robertson, \& Tacchella}]{Ormerod2025}
Ormerod, K., Witstok, J., Smit, R., {et~al.} 2025, \mnras, 542, 1136

\bibitem[{{Osone} {et~al.}(2026){Osone}, {Hashimoto},
  {{\'A}lvarez-M{\'a}rquez}, {Colina}, {Inoue}, {Mawatari}, {Sugahara},
  {Blanco-Prieto}, {Hashigaya}, {Morishita}, {Stiavelli}, {Arribas}, {Bakx},
  {Ceverino}, {Crespo G{\'o}mez}, {Fudamoto}, {Hagimoto}, {Hamada},
  {Marques-Chaves}, {Nakazato}, {Umehata}, {Yajima}, {Matsuo}, {Yoshida},
  {Ren}, \& {Tamura}}]{Wataru_RIOJA}
{Osone}, W., {Hashimoto}, T., {{\'A}lvarez-M{\'a}rquez}, J., {et~al.} 2026,
  arXiv e-prints, arXiv:2608.16343

\bibitem[{{Pallottini} {et~al.}(2022){Pallottini}, {Ferrara}, {Gallerani},
  {Behrens}, {Kohandel}, {Carniani}, {Vallini}, {Salvadori}, {Gelli},
  {Sommovigo}, {D'Odorico}, {Di Mascia}, \& {Pizzati}}]{SERRA2022}
{Pallottini}, A., {Ferrara}, A., {Gallerani}, S., {et~al.} 2022, \mnras, 513,
  5621

\bibitem[{{Parlanti} {et~al.}(2025){Parlanti}, {Carniani}, {Venturi},
  {Herrera-Camus}, {Arribas}, {Bunker}, {Charlot}, {D'Eugenio}, {Maiolino},
  {Perna}, {{\"U}bler}, {B{\"o}ker}, {Cresci}, {Curti}, {Jones}, {Lamperti},
  {{P{\'e}rez-Gonz{\'a}lez}}, {Del Pino}, \& {Zamora}}]{Eleonora_ga-nifs}
{Parlanti}, E., {Carniani}, S., {Venturi}, G., {et~al.} 2025, \aap, 695, A6

\bibitem[{{Peng} {et~al.}(2010){Peng}, {Ho}, {Impey}, \& {Rix}}]{GALFIT}
{Peng}, C.~Y., {Ho}, L.~C., {Impey}, C.~D., \& {Rix}, H.-W. 2010, \aj, 139,
  2097

\bibitem[{{P{\'e}rez-Gonz{\'a}lez} {et~al.}(2023){P{\'e}rez-Gonz{\'a}lez},
  {Costantin}, {Langeroodi}, {Rinaldi}, {Annunziatella}, {Ilbert}, {Colina},
  {N{\o}rgaard-Nielsen}, {Greve}, {{\"O}stlin}, {Wright}, {Alonso-Herrero},
  {{\'A}lvarez-M{\'a}rquez}, {Caputi}, {Eckart}, {Le F{\`e}vre}, {Labiano},
  {Garc{\'\i}a-Mar{\'\i}n}, {Hjorth}, {Kendrew}, {Pye}, {Tikkanen}, {van der
  Werf}, {Walter}, {Ward}, {Bik}, {Boogaard}, {Bosman}, {G{\'o}mez}, {Gillman},
  {Iani}, {Jermann}, {Melinder}, {Meyer}, {Moutard}, {van Dishoek}, {Henning},
  {Lagage}, {Guedel}, {Peissker}, {Ray}, {Vandenbussche},
  {Garc{\'\i}a-Argum{\'a}nez}, \& {Mar{\'\i}a
  M{\'e}rida}}]{Perez-Gonzalez.P:2023}
{P{\'e}rez-Gonz{\'a}lez}, P.~G., {Costantin}, L., {Langeroodi}, D., {et~al.}
  2023, \apjl, 951, L1

\bibitem[{{P{\'e}rez-Gonz{\'a}lez} {et~al.}(2025){P{\'e}rez-Gonz{\'a}lez},
  {{\"O}stlin}, {Costantin}, {Melinder}, {Finkelstein}, {Somerville},
  {Annunziatella}, {{\'A}lvarez-M{\'a}rquez}, {Colina}, {Dekel}, {Ferguson},
  {Li}, {Yung}, {Bagley}, {Boogaard}, {Burgarella}, {Calabr{\`o}}, {Caputi},
  {Cheng}, {Dickinson}, {Eckart}, {Giavalisco}, {Gillman}, {Greve}, {Hamed},
  {Hathi}, {Hjorth}, {Huertas-Company}, {Kartaltepe}, {Koekemoer}, {Kokorev},
  {Labiano}, {Langeroodi}, {Leung}, {Natarajan}, {Papovich}, {Peissker},
  {Pentericci}, {Pirzkal}, {Rinaldi}, {van der Werf}, \&
  {Walter}}]{Perez-Gonzalez.P:2025}
{P{\'e}rez-Gonz{\'a}lez}, P.~G., {{\"O}stlin}, G., {Costantin}, L., {et~al.}
  2025, \apj, 991, 179

\bibitem[{{Perna} {et~al.}(2023){Perna}, {Arribas}, {Marshall}, {D'Eugenio},
  {{\"U}bler}, {Bunker}, {Charlot}, {Carniani}, {Jakobsen}, {Maiolino},
  {Rodr{\'\i}guez Del Pino}, {Willott}, {B{\"o}ker}, {Circosta}, {Cresci},
  {Curti}, {Husemann}, {Kumari}, {Lamperti}, {P{\'e}rez-Gonz{\'a}lez}, \&
  {Scholtz}}]{Perna2023}
{Perna}, M., {Arribas}, S., {Marshall}, M., {et~al.} 2023, \aap, 679, A89

\bibitem[{{Planck Collaboration} {et~al.}(2020){Planck Collaboration}, Aghanim,
  Akrami, Ashdown, Aumont, Baccigalupi, Ballardini, Banday, Barreiro, Bartolo,
  Basak, Battye, Benabed, Bernard, Bersanelli, Bielewicz, Bock, Bond, Borrill,
  Bouchet, Boulanger, Bucher, Burigana, Butler, Calabrese, Cardoso, Carron,
  Challinor, Chiang, Chluba, Colombo, Combet, Contreras, Crill, Cuttaia,
  de~Bernardis, de~Zotti, Delabrouille, Delouis, Di~Valentino, Diego, Dor{\'e},
  Douspis, Ducout, Dupac, Dusini, Efstathiou, Elsner, En{\ss}lin, Eriksen,
  Fantaye, Farhang, Fergusson, Fernandez-Cobos, Finelli, Forastieri, Frailis,
  Fraisse, Franceschi, Frolov, Galeotta, Galli, Ganga, G{\'e}nova-Santos,
  Gerbino, Ghosh, Gonz{\'a}lez-Nuevo, G{\'o}rski, Gratton, Gruppuso,
  Gudmundsson, Hamann, Handley, Hansen, Herranz, Hildebrandt, Hivon, Huang,
  Jaffe, Jones, Karakci, Keih{\"a}nen, Keskitalo, Kiiveri, Kim, Kisner, Knox,
  Krachmalnicoff, Kunz, Kurki-Suonio, Lagache, Lamarre, Lasenby, Lattanzi,
  Lawrence, Le~Jeune, Lemos, Lesgourgues, Levrier, Lewis, Liguori, Lilje,
  Lilley, Lindholm, L{\'o}pez-Caniego, Lubin, Ma, Mac{\'\i}as-P{\'e}rez,
  Maggio, Maino, Mandolesi, Mangilli, Marcos-Caballero, Maris, Martin,
  Martinelli, Mart{\'\i}nez-Gonz{\'a}lez, Matarrese, Mauri, McEwen, Meinhold,
  Melchiorri, Mennella, Migliaccio, Millea, Mitra, Miville-Desch{\^e}nes,
  Molinari, Montier, Morgante, Moss, Natoli, N{\o}rgaard-Nielsen, Pagano,
  Paoletti, Partridge, Patanchon, Peiris, Perrotta, Pettorino, Piacentini,
  Polastri, Polenta, Puget, Rachen, Reinecke, Remazeilles, Renzi, Rocha,
  Rosset, Roudier, Rubi{\~n}o-Mart{\'\i}n, Ruiz-Granados, Salvati, Sandri,
  Savelainen, Scott, Shellard, Sirignano, Sirri, Spencer, Sunyaev, Suur-Uski,
  Tauber, Tavagnacco, Tenti, Toffolatti, Tomasi, Trombetti, Valenziano,
  Valiviita, Van~Tent, Vibert, Vielva, Villa, Vittorio, Wandelt, Wehus, White,
  White, Zacchei, \& Zonca}]{Planck2020}
{Planck Collaboration}, Aghanim, N., Akrami, Y., {et~al.} 2020, \aap, 641, A6

\bibitem[{{Prieto-Jim{\'e}nez} {et~al.}(2025){Prieto-Jim{\'e}nez},
  {{\'A}lvarez-M{\'a}rquez}, {Colina}, {Crespo G{\'o}mez}, {Bik}, {{\"O}stlin},
  {Alonso-Herrero}, {Boogaard}, {Caputi}, {Costantin}, {Eckart},
  {Garc{\'\i}a-Mar{\'\i}n}, {Gillman}, {Hjorth}, {Iani}, {Jermann}, {Labiano},
  {Langeroodi}, {Melinder}, {Moutard}, {Pei{\ss}ker}, {P{\'e}rez-Gonz{\'a}lez},
  {Pye}, {Rinaldi}, {Tikkanen}, {van der Werf}, {Walter}, {Hashimoto},
  {Sugahara}, {G{\"u}del}, \& {Henning}}]{CARLOTA-B14}
{Prieto-Jim{\'e}nez}, C., {{\'A}lvarez-M{\'a}rquez}, J., {Colina}, L., {et~al.}
  2025, \aap, 701, A31

\bibitem[{{Pusk{\'a}s} {et~al.}(2025){Pusk{\'a}s}, {Tacchella}, {Simmonds},
  {Hainline}, {D'Eugenio}, {Alberts}, {Arribas}, {Baker}, {Bunker}, {Carniani},
  \& et~al.}]{Puskas2025}
{Pusk{\'a}s}, D., {Tacchella}, S., {Simmonds}, C., {et~al.} 2025, \mnras, 540,
  2146

\bibitem[{Reddy {et~al.}(2018)Reddy, Shapley, Sanders, Kriek,
  {et~al.}}]{Reddy2018}
Reddy, N.~A., Shapley, A.~E., Sanders, R.~L., Kriek, M., {et~al.} 2018, \apj,
  869, 92

\bibitem[{{Ren} {et~al.}(2025){Ren}, {Inoue}, {{\'A}lvarez-M{\'a}rquez},
  {Hashimoto}, {Colina}, {Sugahara}, {Costantin}, {Mawatari}, {Fudamoto},
  {Arribas}, {G{\'o}mez}, {Ceverino}, {Nakazato}, {Hagimoto}, {Usui},
  {Marques-Chaves}, {Matsuo}, {Hashigaya}, {Osone}, {Blanco-Prieto}, {Tamura},
  {Yoshida}, {Bakx}, \& {Pereira-Santaella}}]{RIOJA_Yi}
{Ren}, Y.~W., {Inoue}, A.~K., {{\'A}lvarez-M{\'a}rquez}, J., {et~al.} 2025,
  \mnras, 544, 4722

\bibitem[{Rieke {et~al.}(2023)Rieke, Kelly, Misselt, Stansberry, Boyer, Beatty,
  Egami, Florian, Greene, Hainline, Leisenring, Roellig, Schlawin, Sun, Tinnin,
  Williams, Willmer, Wilson, Clark, Rohrbach, Brooks, Canipe, Correnti,
  DiFelice, Gennaro, Girard, Hartig, Hilbert, Koekemoer, Nikolov, Pirzkal,
  Rest, Robberto, Sunnquist, Telfer, Wu, Ferry, Lewis, Baum, Beichman, Doyon,
  Dressler, Eisenstein, Ferrarese, Hodapp, Horner, Jaffe, Johnstone, Krist,
  Martin, McCarthy, Meyer, Rieke, Trauger, \& Young}]{NIRCam}
Rieke, M.~J., Kelly, D.~M., Misselt, K., {et~al.} 2023, \pasp, 135, 028001

\bibitem[{Roberts-Borsani {et~al.}(2025)Roberts-Borsani, Bagley, Rojas-Ruiz,
  Treu, Morishita, {et~al.}}]{RobertsBorsani2025}
Roberts-Borsani, G., Bagley, M., Rojas-Ruiz, S., {et~al.} 2025, \apj, 983, 18

\bibitem[{{Rojas-Ruiz} {et~al.}(2026){Rojas-Ruiz}, {Roberts-Borsani},
  {Morishita}, {Calabr{\`o}}, {Bagley}, {Treu}, {Finkelstein}, {Stiavelli},
  {Trenti}, \& {Yung}}]{RojasRuiz2025}
{Rojas-Ruiz}, S., {Roberts-Borsani}, G., {Morishita}, T., {et~al.} 2026, \apj,
  1000, 285

\bibitem[{Rowland {et~al.}(2024)Rowland, Hodge, Bouwens,
  {et~al.}}]{rowland_rebels-25_2024}
Rowland, L.~E., Hodge, J., Bouwens, R., {et~al.} 2024, \mnras, 535, 2068

\bibitem[{{Rowland} {et~al.}(2026){Rowland}, {Stefanon}, {Bouwens}, {Hodge},
  {Algera}, {Fisher}, {Dayal}, {Pallottini}, {Stark}, {Heintz}, {Aravena},
  {Bowler}, {Cescon}, {Endsley}, {Ferrara}, {Fudamoto}, {Gonzalez}, {Graziani},
  {Gulis}, {Herard-Demanche}, {Inami}, {Laza-Ramos}, {van Leeuwen}, {de Looze},
  {Nanayakkara}, {Oesch}, {Ormerod}, {Palla}, {Sartorio}, {Schouws}, {Smit},
  {Sommovigo}, {Toft}, {Weaver}, \& {van der Werf}}]{Rowland2025}
{Rowland}, L.~E., {Stefanon}, M., {Bouwens}, R., {et~al.} 2026, \mnras, 546,
  staf2023

\bibitem[{{Sanders} {et~al.}(2026){Sanders}, {Shapley}, {Topping}, {Reddy},
  {Berg}, {Khostovan}, {Bouwens}, {Brammer}, {Carnall}, {Cullen}, {Dav{\'e}},
  {Dunlop}, {Ellis}, {F{\"o}rster Schreiber}, {Furlanetto}, {Glazebrook},
  {Illingworth}, {Jones}, {Kriek}, {McLeod}, {McLure}, {Narayanan}, {Oesch},
  {Pahl}, {Pettini}, {Schaerer}, {Stark}, {Steidel}, {Tang}, {Clarke},
  {Donnan}, \& {Kehoe}}]{sanders_aurora_2025}
{Sanders}, R.~L., {Shapley}, A.~E., {Topping}, M.~W., {et~al.} 2026, \apj,
  1003, 228

\bibitem[{{Sanders} {et~al.}(2023){Sanders}, {Shapley}, {Topping}, {Reddy}, \&
  {Brammer}}]{Sanders2023}
{Sanders}, R.~L., {Shapley}, A.~E., {Topping}, M.~W., {Reddy}, N.~A., \&
  {Brammer}, G.~B. 2023, \apj, 955, 54

\bibitem[{Sargent {et~al.}(2014)Sargent, Béthermin, Daddi, \&
  Elbaz}]{Sargent2014}
Sargent, M.~T., Béthermin, M., Daddi, E., \& Elbaz, D. 2014, \apj, 793, 19

\bibitem[{Schaerer {et~al.}(2020)Schaerer, Ginolfi, Béthermin,
  {et~al.}}]{Schaerer2020}
Schaerer, D., Ginolfi, M., Béthermin, M., {et~al.} 2020, \aap, 643

\bibitem[{Scholtz {et~al.}(2025)Scholtz, Curti, D'Eugenio, {\"U}bler, Maiolino,
  Marconcini, Smit, Perna, Witstok, Arribas, B{\"o}ker, Bunker, Carniani,
  Charlot, Cresci, Lamperti, Parlanti, P{\'e}rez-Gonz{\'a}lez, Rodr{\'\i}guez
  Del~Pino, \& Venturi}]{scholtz_ga-nifs_2025}
Scholtz, J., Curti, M., D'Eugenio, F., {et~al.} 2025, \mnras, 539, 2463

\bibitem[{{Shapley} {et~al.}(2023){Shapley}, {Sanders}, {Reddy}, {Topping}, \&
  {Brammer}}]{shapley_jwstnirspec_2023}
{Shapley}, A.~E., {Sanders}, R.~L., {Reddy}, N.~A., {Topping}, M.~W., \&
  {Brammer}, G.~B. 2023, \apj, 954, 157

\bibitem[{{Space Telescope Science Institute}(2026)}]{STScI_NIRCam_PSFs_2026}
{Space Telescope Science Institute}. 2026, JWST Near Infrared Camera (NIRCam)
  Point Spread Functions, accessed 2026-03-04

\bibitem[{{Spilker} {et~al.}(2022){Spilker}, {Hayward}, {Marrone}, {Aravena},
  {B{\'e}thermin}, {Burgoyne}, {Chapman}, {Greve}, {Gururajan}, {Hezaveh},
  {Hill}, {Litke}, {Lovell}, {Malkan}, {Murphy}, {Narayanan}, {Phadke},
  {Reuter}, {Stark}, {Sulzenauer}, {Vieira}, {Vizgan}, \&
  {Wei{\ss}}}]{Spilker2022}
{Spilker}, J.~S., {Hayward}, C.~C., {Marrone}, D.~P., {et~al.} 2022, \apjl,
  929, L3

\bibitem[{Stiavelli {et~al.}(2023)Stiavelli, Morishita, Chiaberge, Grillo,
  Leethochawalit, Rosati, Schuldt, Trenti, \&
  Treu}]{MACS1149-JD1-stiavelli_puzzling_2023}
Stiavelli, M., Morishita, T., Chiaberge, M., {et~al.} 2023, \apj, 957, L18

\bibitem[{{Storey} \& {Zeippen}(2000)}]{oxygen_ratios}
{Storey}, P.~J. \& {Zeippen}, C.~J. 2000, \mnras, 312, 813

\bibitem[{Sugahara {et~al.}(2025)Sugahara, {\'A}lvarez-M{\'a}rquez, Hashimoto,
  Colina, Inoue, Costantin, Fudamoto, Mawatari, Ren, Arribas, Bakx,
  Blanco-Prieto, Ceverino, Crespo~G{\'o}mez, Hagimoto, Hashigaya,
  Marques-Chaves, Matsuo, Nakazato, Pereira-Santaella, Tamura, Usui, \&
  Yoshida}]{Sugahara-RIOJA}
Sugahara, Y., {\'A}lvarez-M{\'a}rquez, J., Hashimoto, T., {et~al.} 2025, \apj,
  981, 135

\bibitem[{{Sun} {et~al.}(2024){Sun}, {Ho}, {Zhuang}, {Ma}, {Chen}, \&
  {Li}}]{sun2024}
{Sun}, W., {Ho}, L.~C., {Zhuang}, M.-Y., {et~al.} 2024, \apj, 960, 104

\bibitem[{{Tacconi} {et~al.}(2020){Tacconi}, {Genzel}, \&
  {Sternberg}}]{Tacconi2020}
{Tacconi}, L.~J., {Genzel}, R., \& {Sternberg}, A. 2020, \araa, 58, 157

\bibitem[{{Tamburello} {et~al.}(2015){Tamburello}, {Mayer}, {Shen}, \&
  {Wadsley}}]{Tamburello2015}
{Tamburello}, V., {Mayer}, L., {Shen}, S., \& {Wadsley}, J. 2015, \mnras, 453,
  2490

\bibitem[{{Tamura} {et~al.}(2023){Tamura}, {C. Bakx}, {Inoue}, {Hashimoto},
  {Tokuoka}, {Imamura}, {Hatsukade}, {Lee}, {Moriwaki}, {Okamoto}, {Ota},
  {Umehata}, {Yoshida}, {Zackrisson}, {Hagimoto}, {Matsuo}, {Shimizu},
  {Sugahara}, \& {Takeuchi}}]{Tamura2023}
{Tamura}, Y., {C. Bakx}, T. J.~L., {Inoue}, A.~K., {et~al.} 2023, \apj, 952, 9

\bibitem[{{Tang} {et~al.}(2023){Tang}, {Stark}, {Chen}, {Mason}, {Topping},
  {Endsley}, {Senchyna}, {Plat}, {Lu}, {Whitler}, {Robertson}, \&
  {Charlot}}]{Tang2023}
{Tang}, M., {Stark}, D.~P., {Chen}, Z., {et~al.} 2023, \mnras, 526, 1657

\bibitem[{Team {et~al.}(2022)Team, Bean, Bhatnagar, Castro, Meyer, Emonts,
  Garcia, Garwood, Golap, Villalba, Harris, Hayashi, Hoskins, Hsieh,
  Jagannathan, Kawasaki, Keimpema, Kettenis, Lopez, Marvil, Masters, McNichols,
  Mehringer, Miel, Moellenbrock, Montesino, Nakazato, Ott, Petry, Pokorny,
  Raba, Rau, Schiebel, Schweighart, Sekhar, Shimada, Small, Steeb, Sugimoto,
  Suoranta, Tsutsumi, van Bemmel, Verkouter, Wells, Xiong, Szomoru, Griffith,
  Glendenning, \& Kern}]{CASA_2022}
Team, T.~C., Bean, B., Bhatnagar, S., {et~al.} 2022, Publications of the
  Astronomical Society of the Pacific, 134, 114501

\bibitem[{{Tsujita} {et~al.}(2026){Tsujita}, {Fujimoto}, {Faisst}, {Boquien},
  {Li}, {Ferrara}, {Battisti}, {Dam}, {Aravena}, {B{\'e}thermin}, {Casey},
  {Cooper}, {Finkelstein}, {Ginolfi}, {G{\'o}mez-Espinoza}, {Hadi},
  {Herrera-Camus}, {Ibar}, {Inami}, {Jones}, {Koekemoer}, {Kohno}, {Lemaux},
  {Liu}, {de Looze}, {Mitsuhashi}, {Mobasher}, {Molina}, {Nanni}, {Pozzi},
  {Reddy}, {Relano}, {Rodighiero}, {Romano}, {Sanders}, {Sawant}, {Solimano},
  {Sommovigo}, {Spilker}, {Tadaki}, {Vallini}, {Villanueva}, {Wang},
  {Zamorani}, \& {Alpine+Cristal Collaborations}}]{tsujita25}
{Tsujita}, A., {Fujimoto}, S., {Faisst}, A., {et~al.} 2026, \apj, 997, 319

\bibitem[{{{\"U}bler} {et~al.}(2023){{\"U}bler}, {Maiolino}, {Curtis-Lake},
  {P{\'e}rez-Gonz{\'a}lez}, {Curti}, {Perna}, {Arribas}, {Charlot}, {Marshall},
  {D'Eugenio}, {Scholtz}, {Bunker}, {Carniani}, {Ferruit}, {Jakobsen}, {Rix},
  {Rodr{\'\i}guez Del Pino}, {Willott}, {Boeker}, {Cresci}, {Jones}, {Kumari},
  \& {Rawle}}]{Ubler2023}
{{\"U}bler}, H., {Maiolino}, R., {Curtis-Lake}, E., {et~al.} 2023, \aap, 677,
  A145

\bibitem[{{Usui} {et~al.}(2025){Usui}, {Mawatari}, {{\'A}lvarez-M{\'a}rquez},
  {Hashimoto}, {Sugahara}, {Marques-Chaves}, {Inoue}, {Colina}, {Arribas},
  {Blanco-Prieto}, {Nakazato}, {Yoshida}, {Bakx}, {Ceverino}, {Costantin},
  {Crespo G{\'o}mez}, {Hagimoto}, {Matsuo}, {Osone}, {Ren}, {Fudamoto},
  {Hashigaya}, {Pereira-Santaella}, \& {Tamura}}]{Usui_RIOJA}
{Usui}, M., {Mawatari}, K., {{\'A}lvarez-M{\'a}rquez}, J., {et~al.} 2025,
  \apjl, 991, L38

\bibitem[{{Vallini} {et~al.}(2024){Vallini}, {Witstok}, {Sommovigo},
  {Pallottini}, {Ferrara}, {Carniani}, {Kohandel}, {Smit}, {Gallerani}, \&
  {Gruppioni}}]{vallini_spatially_2024}
{Vallini}, L., {Witstok}, J., {Sommovigo}, L., {et~al.} 2024, \mnras, 527, 10

\bibitem[{{Vanzella} {et~al.}(2026){Vanzella}, {Messa}, {Adamo}, {Loiacono},
  {Oguri}, {Sharon}, {Bradley}, {Bergamini}, {Meneghetti}, {Claeyssens},
  {Welch}, {Brada{\v{c}}}, {Zanella}, {Bolamperti}, {Calura}, {Hsiao},
  {Zackrisson}, {Ricotti}, {Christensen}, {Diego}, {Bauer}, {Xu}, {Fujimoto},
  {Grillo}, {Lombardi}, {Rosati}, {Resseguier}, {Zitrin}, {Bik}, {Richard},
  {Abdurro'uf}, {Bhatawdekar}, {Coe}, {Frye}, {Inoue}, {Jimenez-Teja},
  {Norman}, {Rigby}, {Trenti}, \& {Hashimoto}}]{Vanzella2026}
{Vanzella}, E., {Messa}, M., {Adamo}, A., {et~al.} 2026, \aap, 705, A171

\bibitem[{{Venturi} {et~al.}(2024){Venturi}, {Carniani}, {Parlanti},
  {Kohandel}, {Curti}, {Pallottini}, {Vallini}, {Arribas}, {Bunker}, {Cameron},
  \& et~al.}]{Venturi2024}
{Venturi}, G., {Carniani}, S., {Parlanti}, E., {et~al.} 2024, \aap, 691, A19

\bibitem[{{Virtanen} {et~al.}(2020){Virtanen}, {Gommers}, {Oliphant},
  {Haberland}, {Reddy}, {Cournapeau}, {Burovski}, {Peterson}, {Weckesser},
  {Bright}, {van der Walt}, {Brett}, {Wilson}, {Millman}, {Mayorov}, {Nelson},
  {Jones}, {Kern}, {Larson}, {Carey}, {Polat}, {Feng}, {Moore}, {VanderPlas},
  {Laxalde}, {Perktold}, {Cimrman}, {Henriksen}, {Quintero}, {Harris},
  {Archibald}, {Ribeiro}, {Pedregosa}, {van Mulbregt}, \& {SciPy 1. 0
  Contributors}}]{Virtanen2020}
{Virtanen}, P., {Gommers}, R., {Oliphant}, T.~E., {et~al.} 2020, Nature
  Medicine, 17, 261

\bibitem[{Watson {et~al.}(2015)Watson, Christensen, Knudsen, Richard, Gallazzi,
  \& Micha{\l}owski}]{Watson}
Watson, D., Christensen, L., Knudsen, K.~K., {et~al.} 2015, \nat, 519, 327

\bibitem[{Wong {et~al.}(2022)Wong, Wang, Hashimoto, Takagi, Goto, Kim, Wu, On,
  Santos, Lu, Kilerci-Eser, Ho, \& Hsiao}]{Wong22}
Wong, Y. H.~V., Wang, P., Hashimoto, T., {et~al.} 2022, \apj, 929, 161

\bibitem[{{Zanella} {et~al.}(2018){Zanella}, {Daddi}, {Magdis}, {Diaz-Santos},
  {Cormier}, {Liu}, {Cibinel}, {Gobat}, {Dickinson}, {Sargent}, {Popping},
  {Madden}, {B{\'e}thermin}, {Hughes}, {Valentino}, {Rujopakarn}, {Pannella},
  {Bournaud}, {Walter}, {Wang}, {Elbaz}, \& {Coogan}}]{zanella_c_2018}
{Zanella}, A., {Daddi}, E., {Magdis}, G., {et~al.} 2018, \mnras, 481, 1976

\end{thebibliography}

\begin{appendix}
\section{Point Spread Function of the NIRSpec IFU Data Cube}\label{appendix1}
\setcounter{figure}{0}
\renewcommand{\thefigure}{A.\arabic{figure}} 

We characterize the NIRSpec point spread function using observations of the A3V star 1808347 (2MASS J18083474+6927286) obtained as part of calibration program PID\,1128 (PI: N. Luetzgendorf). The calibration data were reduced and processed following the same methodology applied to our NIRSpec observations of A1689-zD1 (see Sect.~\ref{sec:NIRSpec observations}) for consistency.

Given the wavelength dependence of the PSF, we first identify the emission lines detected in the NIRSpec cube of A1689-zD1. We then extract images of the calibration star at the corresponding wavelengths from its data cube. At each wavelength, the star is fitted with a 2D Gaussian profile, allowing us to derive the PSF matched to each emission line. We find that the PSF ranges from $0\farcs18$ for the \OiiAA\ lines to $\sim 0\farcs20$ for the \OiiiAA\ lines. The PSF exhibits a slight ellipticity, with a $\sim 0\farcs015$ difference between the major and minor axes, in agreement with the results by \citet{DEugenio2024} and \citet{Jones2026}.

\section{NIRCam images}\label{appendixNIRCam}
\setcounter{figure}{0}
\renewcommand{\thefigure}{B.\arabic{figure}} 

NIRCam observed A1689-zD1 with the F115W, F150W, F200W, F277W, F356W, and F444W filters (see Sect.~\ref{sec:NIRCam observations}). In Fig.~\ref{fig:NIRCam}, we show the corresponding images, where F115W+F200W are staked after PSF matching to improve the S/N.

\begin{figure}[ht]
\centering
\resizebox{\hsize}{!}{\includegraphics{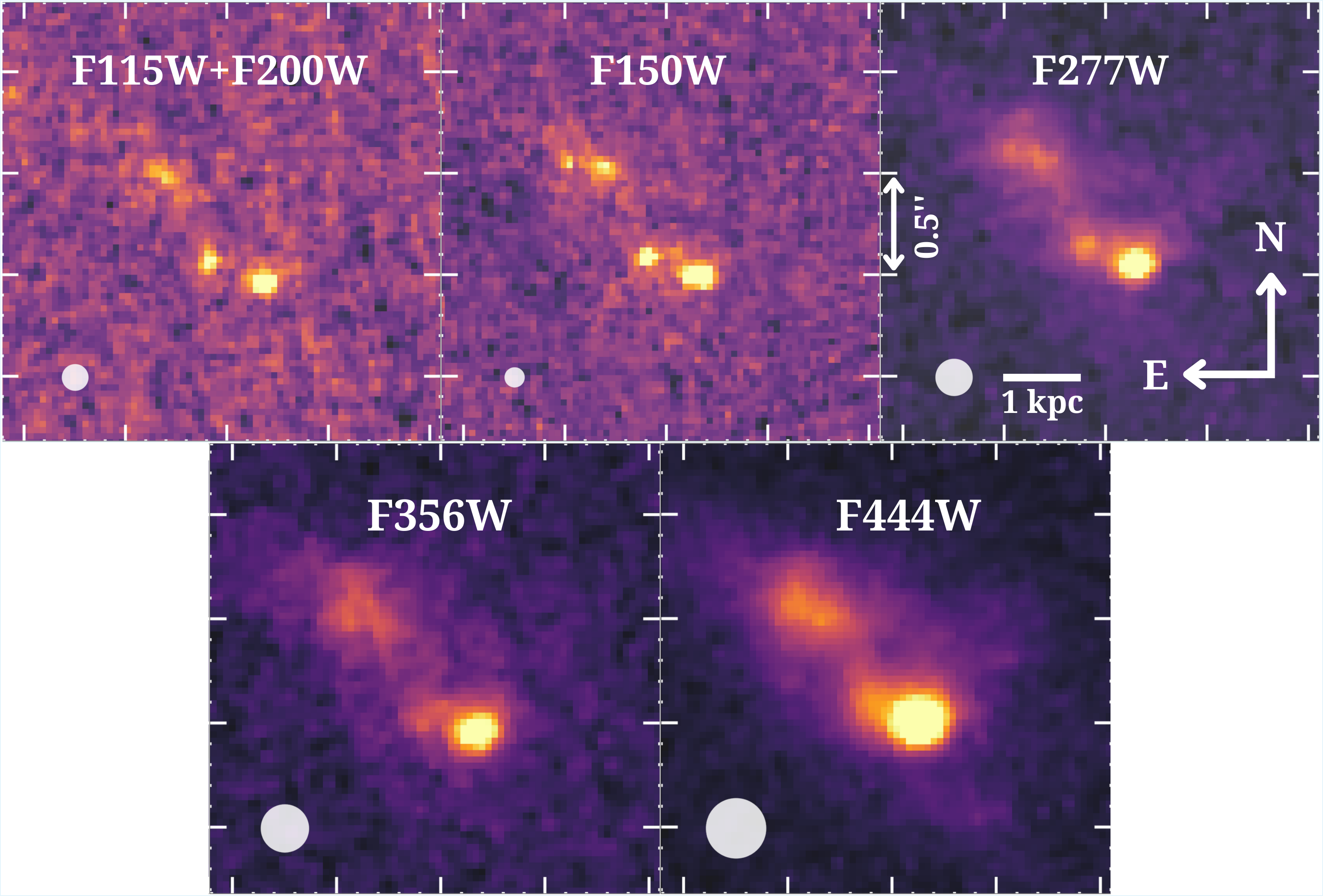}}  
\caption{NIRCam images of A1689-zD1 showing its UV and optical emission: stacked F115W+F200W, F150W, F277W, F356W, and F444W.  The gray filled circles show the PSF FWHM of each NIRCam filter. The axes correspond to the observed scale of the emission, while the intrinsic physical scale in kpc is provided for reference.}
\label{fig:NIRCam}
\end{figure}

Among all bands, the F150W image provides the highest S/N and the best spatial resolution, and is therefore the one we use to characterize the young stellar population ($<100$ Myr; Sect.~\ref{sec:UV}). The UV diffuse component discussed in Sect.~\ref{sec:UV}, identified in the PSF-degraded residual F150W image (Fig.~\ref{fig:GALFIT}), is also present in the deeper F277W and F356W data, tracing continuum emission both below and above the Balmer break. The F444W image is affected by contamination from H$\beta$ and \OiiiAA\ emission, which contributes approximately 60\% of its total flux (see Sect.~\ref{sec:astrometry}) and closely traces the spatial distribution of the ionized gas clumps (Fig.~\ref{fig:velocidades}).

\section{Identification of gas clumps}\label{appendix:gas_clumps}
\setcounter{figure}{0}
\renewcommand{\thefigure}{C.\arabic{figure}} 

We identify the gas clumps in A1689-zD1 by combining spatial and kinematic information from the ALMA \Oiiium\ and \Ciium\ data.These observations have a velocity resolution of $10~\mathrm{km\,s^{-1}}$, allowing us to resolve structures that cannot be separated in the lower-resolution NIRSpec data $\sim290~\mathrm{km~s^{-1}}$.

We first construct channel maps by integrating the emission in velocity bins of 25\,km\,s$^{-1}$. Although the fully integrated maps show extended emission, inspection of the channel maps reveals that this emission separates into spatially distinct peaks at different velocities. The identification is performed from the ALMA channel maps and does not rely on an automated source-detection algorithm.

We initially select candidate clumps as spatially distinct emission peaks that can be followed across the channels contributing to their corresponding velocity interval. We then construct a velocity-integrated map for each candidate by combining the channels associated with that emission peak. A candidate is considered a gas clump when its integrated emission has $\mathrm{S/N}>5$ in at least one of the two ALMA tracers. For a clump to be considered detected in the second tracer, we require an independent $\mathrm{S/N}>5$ detection at a consistent spatial position and over the same velocity range. The S/N values for each clump are presented in Table~\ref{tab:centroids}.

Based on these criteria, we identify five clumps (G1--G5). Clumps G1--G4 are independently detected at $\mathrm{S/N}>3$ in both \Oiiium\ and \Ciium, whereas G5 satisfies the detection criterion only in \Ciium. The velocity ranges associated with the clumps are broader than the initial $25~\mathrm{km\,s^{-1}}$ channel binning and are defined by integrating the channels spatially associated with each emission component. The resulting velocity-integrated maps are shown in the right panels of Fig.~\ref{fig:velocidades}.

Once the clumps have been identified, we determine their centroids using the \texttt{photutils} \texttt{centroid\_sources} routine. The approximate emission-peak coordinates measured from the channel maps are supplied as the initial positions. For each source, the routine extracts a local \texttt{box\_size=11} pixel cutout and applies \texttt{centroid\_2dg}, which fits a two-dimensional Gaussian to the background-subtracted emission distribution. For clumps detected in both tracers (G1--G4), we calculate the \Oiiium\ and \Ciium\ centroids independently and adopt their average position. For G5, which is detected only in \Ciium, we adopt the centroid derived from this tracer.

\section{Detailed spectral extraction, emission-line fitting and flux extraction}\label{appendix:analysis}
\setcounter{figure}{0}
\renewcommand{\thefigure}{D.\arabic{figure}} 

\subsection{Extraction of the 1D spectra} \label{appendix:extraction_of_spectra}
\begin{table*}[!h]
\caption{Aperture definitions and derived kinematic properties for the clumps and the integrated system. The same apertures are applied to the \Ciium, \Oiiium, and NIRSpec IFU data cubes.}
\label{tab:centroids}
\centering
\begin{tabular}{ccccccccc}
\hline
\hline
      & \begin{tabular}[c]{@{}c@{}}R.A., Dec. \\ (deg)\end{tabular} & \begin{tabular}[c]{@{}c@{}}Aperture major / minor \\ semiaxes (arcsec)\end{tabular} & \begin{tabular}[c]{@{}c@{}}Aperture \\ angle  (deg)\end{tabular} & \begin{tabular}[c]{@{}c@{}}Aperture $^{a}$ \\  correction factor \end{tabular}  &  \begin{tabular}[c]{@{}c@{}}$v_{\rm offset}$ $^{b, c}$\\  (km\,s$^{-1}$)\end{tabular} & \begin{tabular}[c]{@{}c@{}}FWHM $^{c}$ \\ (km\,s$^{-1}$)\end{tabular} & S/N$^{b}$ \\ 
 \hline
\hline
C1    & 197.87485, -1.32184     &   0.261 / 0.225    &     35  &   1.142   & -82 $\pm$ 2     &   140 $\pm$ 10  &    22    \\
C2    & 197.87473, -1.32180     &   0.360 / 0.234    &    0    &  1.073   & 149 $\pm$ 2     &   111 $\pm$ 6     &   10   \\
C3    & 197.87467, -1.32194     &   0.324 / 0.270    &    315  &   1.049   & -3 $\pm$ 2      &   229 $\pm$ 4    &  7       \\
C4    & 197.87456, -1.32204     &   0.270  / 0.234   &    225  &   1.120   & 52 $\pm$ 3      &   179 $\pm$ 8   &  19       \\
C5    & 197.87463, -1.32183     &   0.225 / 0.225    &    0    &   1.192   & -244 $\pm$ 4    &   78 $\pm$ 9    &  7       \\ \hline
TOTAL &  197.87472, -1.32190     &   1.224 / 0.747    &   325   &  1       &   0        &   313 $\pm$ 5     &   ···    \\ \hline
\end{tabular}
\tablefoot{
($^{a}$) Multiplicative aperture-correction factors applied to account for PSF losses in the PSF-homogenized data.($^{b}$) Value derived from the \Ciium\ line (see Sect.~\ref{sec:line fitting}). ($^{c}$) The zero-velocity reference is defined by the \OiiiA\ centroid measured in the total, integrated aperture.}
\end{table*}
We study the ISM properties of A1689-zD1 in the five gas-dust clumps defined in Sect.~\ref{sec:coevolution}, C1\,-\,C5, and total system. We use PSF-homogenized ALMA and NIRSpec IFU data cubes (see Sect.~\ref{sec:PSF_homogenization}) to make sure we trace the same physical regions and guarantee flux conservation along the multi-wavelength dataset. We extract the 1D spectra using  \texttt{aperture\_photometry} from \texttt{photutils} and the elliptical apertures defined in Table \ref{tab:centroids} and plotted\footnote{Note that clumps C1\,–\,C5 correspond to G1\,–\,G5 in Figure \ref{fig:velocidades}.} in Figure \ref{fig:velocidades}. Each clump aperture is centered on the centroid of its corresponding clump, derived from the \Ciium\ and \Oiiium\ line maps. The apertures are designed to capture as much emission from each individual clump as possible while minimizing overlap with neighboring regions. The 1D spectra have been flux corrected using aperture losses. Aperture corrections were derived using the common homogenized PSF, presented in Sect.~\ref{sec:PSF_homogenization}. The resulting multiplicative correction factors range from 1.05 to 1.19 for the individual clumps, and are also listed in Tab.~\ref{tab:centroids}.

The extracted spectra for all datasets and apertures are shown in Figure \ref{fig:spectra}, with gray vertical dotted lines marking the positions of emission lines detected above 3\,$\sigma$ threshold. Total aperture, together with C2 and C3, shows a detection of \OiiAA, H$\beta$, \OiiiAA, \Oiiium, and  \Ciium\ lines. Additionally, the \OiiAA\ is detected in C1. The \OiiiAA, \Oiiium, and \Ciium\ lines are detected in all clumps except in C5. In this region, the emission is dominated by contamination from neighboring clumps, and cannot be reliably associated with C5. Only the \Ciium\ emission can be kinematically isolated and is therefore used to characterize this clump. To facilitate direct comparison with the results presented in \citet{Knudsen2025}, we adopt the same color scheme they used to label the clumps: Violet (C5), Blue (C1), Green (C3), Yellow (C4), and Red (C2).

\subsection{Emission line fitting and kinematic identification of the ionized gas clumps} \label{sec:line fitting}

\begin{figure*}[h!]
\centering
\includegraphics[width=17cm]{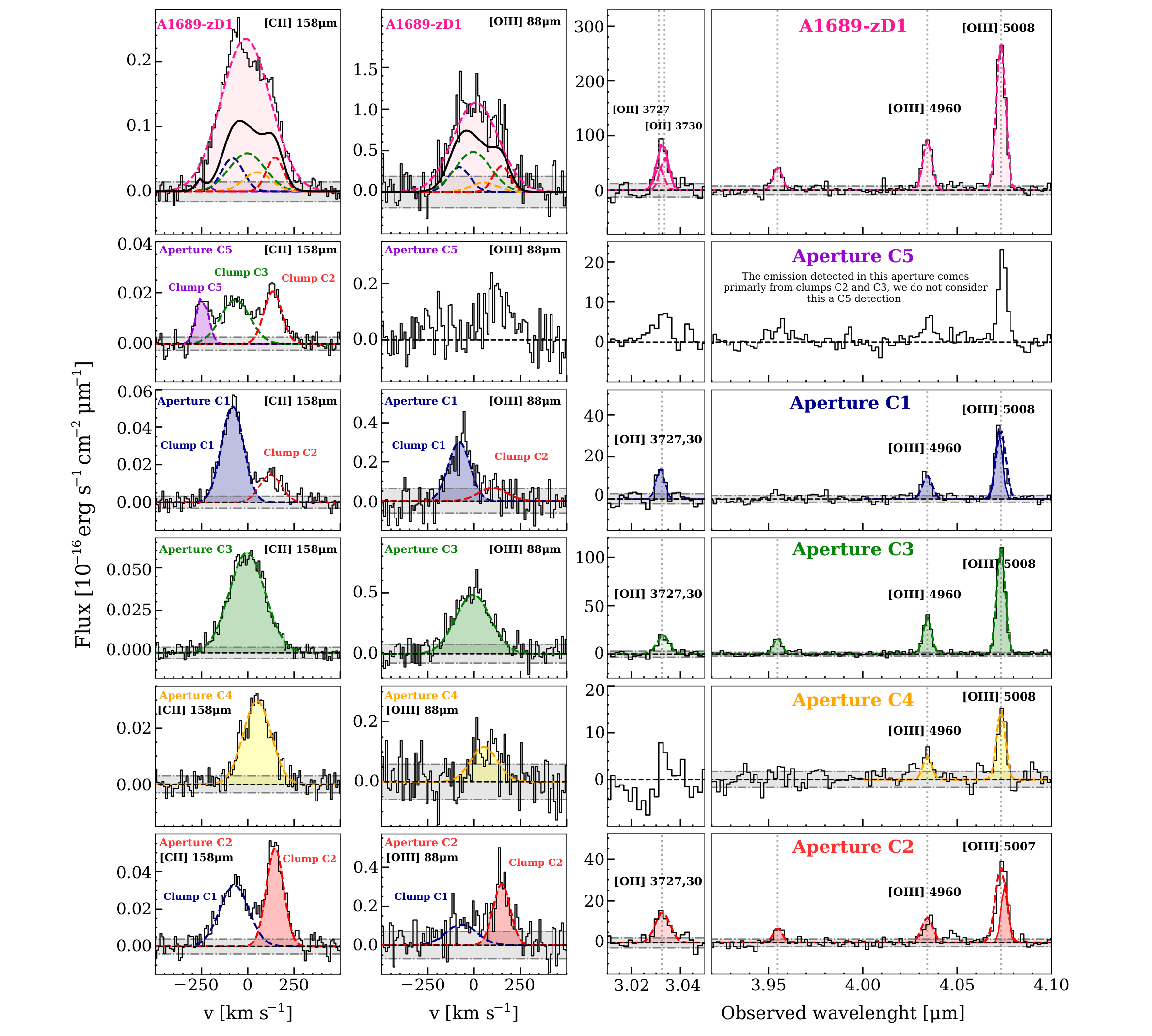}     
\caption{Aperture-corrected spectra extracted from the PSF-homogenized \Ciium\, \Oiiium\ (ALMA), and NIRSpec IFU data cubes. The elliptical apertures used to extract the spectra are defined in Table \ref{tab:centroids} and shown in Fig. \ref{fig:velocidades}. Gray vertical dotted lines mark the positions of emission lines detected above the 3$\sigma$ level,  where $\sigma$ represents the uncertainty in the integrated line flux. Best-fit line profiles are drawn with dashed curves, and the shaded regions indicate the flux integrated for each line. For C1 and C2, the shaded region corresponds to the flux before the contamination correction. For C5, only the \Ciium\ line is robustly detected. The NIRSpec spectra extracted from Aperture C5 are shown for completeness, but their flux is dominated by contamination from neighboring regions and is not representative of this clump. In all other clumps, \Oiiium, \Ciium, and \OiiiAA\ are detected, while \OiiAA\ is absent in C4, and H$\beta$ is only detected in C2 and C3. For the total aperture, we fit the \Oii\ doublet components independently (see Appendix \ref{fig:OII_doublet}). The gray bands show the $\pm$\,1\,$\sigma$ standard deviation of the fit residuals and are plotted only where a fit was performed. For the integrated aperture of the full system, the figure shows both the individual clump fits and their summed contribution.}
\label{fig:spectra}
\end{figure*}

\begin{table*}[!h]
\caption{Observed (not magnification-corrected) fluxes of the detected lines for clumps C1\,–\,C5 and for the integrated system, together with 3$\sigma$ upper limits derived for some of the non-detected lines. All values are corrected for aperture losses (see Table \ref{tab:centroids}) but not for dust attenuation.}
\label{tab:fluxes_aperture}
\centering
\begin{tabular}{ccccccc}
\hline
\hline
\multirow{2}{*}{Line}   & \multicolumn{6}{c}{Flux ($10^{-18} \mbox{ erg cm}^{-2} \mbox{ s}^{-1}$)}                                                                                                                                                \\ \cline{2-7} 
                      & C1$^{(*)}$          & C2$^{(*)}$            & C3         & C4             & C5          & TOTAL A1689-zD1       \\ \hline
\Oii\,3727   & \multirow{2}{*}{4.9\,$\pm$\,0.7} & \multirow{2}{*}{5.3\,$\pm$\,1.2}& \multirow{2}{*}{11.3\,$\pm$\,2.0}& \multirow{2}{*}{\textless\,4.6} & ···  & 21.5\,$\pm$\,7.4\\
\Oii\,3730   &        &         &                  &                    & ···   & 28.1\,$\pm$\,7.1\\
H$\gamma$    & \textless\,2.2           &        \textless\,1.6          & \textless\,3.3 &  \textless\,2.7       & ···        & \textless\,15.7\\
H$\beta$     & \textless\,1.9     & 1.9\,$\pm$\,0.4   & 9.2 $\pm$ 1.2             & \textless\,2.9       &···   & 26.1\,$\pm$\,4.0   \\
\Oiii\,4960  & 5.1\,$\pm$\,0.2                & 4.3\,$\pm$\,0.2 & 20.6\,$\pm$\,0.3  & 3.0\,$\pm$\,0.2           & ···   & 55.0\,$\pm$\,1.2            \\
\Oiii\,5008  & 15.1\,$\pm$\,0.5 & 12.8\,$\pm$\,0.7  & 61.2\,$\pm$\,0.8& 8.9\,$\pm$\,0.8                             & ···   & 164.2\,$\pm$\,4.0   \\ 
\Oiiium\     & 10.4\,$\pm$\,0.8 & 8.9\,$\pm$\,0.8  & 28.5\,$\pm$\,1.0           & 4.9\,$\pm$\,0.7      & ···                   & 80.0\,$\pm$\,5.1  \\
\Ciium\      & 3.3\,$\pm$\,0.2      & 2.6\,$\pm$\,0.1   & 6.1\,$\pm$\,0.1           & 2.4\,$\pm$\,0.1     & 0.7\,$\pm$\,0.1 & 33.6\,$\pm$\,0.5           \\
\hline
\end{tabular}
\tablefoot{$^{(*)}$ Fluxes for clumps C1 and C2 have been corrected for contamination from neighboring clumps (see Sect.~\ref{sec:flux})}
\end{table*}

The high resolution ALMA spectra show line profiles composed of multiple velocity components, due to the flux contamination of neighboring clumps. We use the \Ciium\ line to identify and characterize the kinematics of each clump component for each aperture, as it has the highest S/N and spectral resolution in our dataset. We fit the extracted spectra with $n$-component Gaussian functions, where $n$ corresponds to the number of velocity components visually identified within the aperture. Each model includes an additional constant for residual background subtraction, which is already accounted for and subtracted in the plots of Figure \ref{fig:spectra}. The peak velocity of each Gaussian is compared with the velocity ranges assigned to each clump in Figure \ref{fig:velocidades}. The assignment of velocity components to specific clumps for the \Ciium\  line is detailed as follows:

\begin{itemize}[label=\textbullet, leftmargin=1cm]
\item Aperture C1: the spectrum presents two velocity components. Figure \ref{fig:velocidades} shows that this region contains emission from both clumps C1, at $v\in[-150, 25]$\,km\,s$^{-1}$, and C2 at $v\in[100, 250]$\,km\,s$^{-1}$. The brighter, blue-shifted component corresponds to C1 (colored in blue in Figure \ref{fig:spectra}), while the fainter, redder component (colored in red) arises from the contamination of C2. We model the spectrum with a two-component Gaussian function and a constant continuum.

\item Aperture C2: we observe the complementary case of aperture C1. The main, red component (red in Figure \ref{fig:spectra}) corresponds to clump C2, while the fainter, blue-shifted feature arises from contamination from C1. This spectrum is also modeled using a two-component Gaussian function plus a constant continuum.

\item Apertures C3 and C4: both are dominated by a single velocity component, with minimal contamination from neighboring structures. Clump C3 is the brightest in the system, while C4 is spatially well separated from surrounding emission. For these reasons, each aperture is modelled with a single Gaussian component plus a constant continuum.

\item Aperture C5: the spectrum displays three independent velocity components. The bluest peak, (violet in Figure \ref{fig:spectra}) aligns with the velocity range of C5 ($v\in[-300, -150]$~km~s$^{-1}$). The two additional components are associated with contamination from C2 and C3. We model the spectrum with a three-component Gaussian function and a constant continuum.

\item Total: the previously modeled emission from the individual clumps cannot be separated in the integrated spectrum, as their velocity components blend into a single, unresolved profile. Moreover, simply adding the five clump spectra underestimates the total line flux, indicating the presence of additional diffuse emission that is not captured within the clump apertures (see Figure \ref{fig:spectra}). Therefore, we model the total emission with a single Gaussian component and a constant continuum, to represent the average emission.

\end{itemize}

To ensure consistency across emission lines, we adopt the \Ciium\ kinematics as a reference when fitting the \Oiiium\ and NIRSpec optical lines. The velocity offsets and FWHMs derived from \Ciium\ are used as priors, allowing both parameters to vary within $\pm\,1\sigma$ to account for uncertainties while preserving physical consistency. The ALMA \Oiiium\ line is fitted following the same approach as \Ciium, as both tracers have the same velocity sampling and exhibit a consistent kinematic structure and allow a straightforward separation of the individual components. 

NIRSpec optical fits follow different approaches depending on the S/N line detection. This is because the NIRSpec spectral resolution ($\sim$\,290\,km\,s$^{-1}$ for the \OiiiA\ line) difficult the kinematical isolation of the different velocity components within an aperture. Therefore, for the optical lines, we adopt the following line-fitting methodology for each aperture: 

\begin{itemize}[label=\textbullet, leftmargin=1cm]

\item \OiiiA\ line: it is the brightest optical emission line and the only one for which we can reliably apply the kinematic structure derived from \Ciium. We therefore fit this line by adopting the \Ciium-based velocity offsets and FWHMs as priors. We perform a single component Gaussian fit, with the line width constrained by the \Ciium\ kinematics, to measure the total flux within each aperture. However, despite fixing the line width, the limited spectral resolution of NIRSpec prevents a clear kinematic decomposition of overlapping components. This is particularly evident in C1 and C2, where multiple components are blended, as seen in both the \Ciium\ and \Oiiium\ spectra (Fig.~\ref{fig:spectra}). To quantify this contamination, we perform an additional two-component Gaussian fit in these apertures. Owing to the high S/N ratio of the \OiiiA\ line, we are able to decompose the emission into individual kinematic components. This fit adopts the velocity offsets and FWHMs derived from \Ciium, as done for the \Oiiium\ analysis, and isolates the emission intrinsic to each clump. The ratio between the total flux from the single-component fit and the clump flux from the two-component decomposition provides an estimate of the contamination fraction, which is then used to correct the fluxes of lower S/N emission lines. (see Sect.~\ref{sec:flux}).

\item \OiiAA: the \Oii\ doublet is not spectrally resolved in the NIRSpec R$\sim$1000 observations. However, the high S/N ratio in the total aperture allows us to model the doublet by fitting two Gaussian components plus a constant continuum. We fix the expected central wavelengths, and the FWHM to the values obtained from the \OiiiA\ line fit.  The resulting fits are shown in Figure~\ref{fig:OII_doublet}. This procedure enables a robust measurement of the \OiiAA\ flux ratio, which we use to constrain the electron density of the system (Sect.~\ref{sec:electron density and temperature}). For the individual clumps, a single-component Gaussian fit with all parameters free is adopted. For C4, with low S/N, we estimate 3\,$\sigma$ upper limits.

\item Balmer lines and [O\,{\sc iii}]\,4960: We perform a simultaneous three-component Gaussian fit to H$\beta$, [O\,{\sc iii}]\,4960, and [O\,{\sc iii}]\,5008, including a constant continuum, taking advantage of their close spectral proximity. The flux ratio [O\,{\sc iii}]\,5008/[O\,{\sc iii}]\,4960 is fixed to the theoretical value of 2.98 \citep{oxygen_ratios}. H$\beta$ is robustly detected in C2, C3, and in the integrated spectrum, while H$\gamma$ remains undetected in all apertures. In cases of non-detection, upper limits are estimated.

\end{itemize}

Figure~\ref{fig:spectra} shows the fits of the detected lines in dashed lines and with the color of each clump or aperture. For clumps C1 and C2, we display the total one-component fit and the decontaminated emission from other clumps. The gray band shows the ($\pm$\,1\,$\sigma$) standard deviation of the residuals of the fit. For the \Ciium\  and \Oiiium\ total aperture, we over-plot the contribution of each individual clump and the sum o all of them to illustrate the integrated clump contribution compared with the total system. The offset velocities and FWHMs derived from the \Ciium\ line fits are listed in Table~\ref{tab:centroids}. To estimate uncertainties, we perform 100 Monte Carlo iterations for each fit case, perturbing the spectrum according to the background rms, and refitting it again.  For the Aperture C5, we associate the total emission to clumps C2 and C3 as the line peak of \OiiiA\ correspond with an intermediate velocity of C2 and C3.  Then, the optical spectrum of C5 is therefore shown for completeness but does not reflect intrinsic emission from the clump.

\begin{figure}[h!]
\centering 
\resizebox{\hsize}{!}{\includegraphics{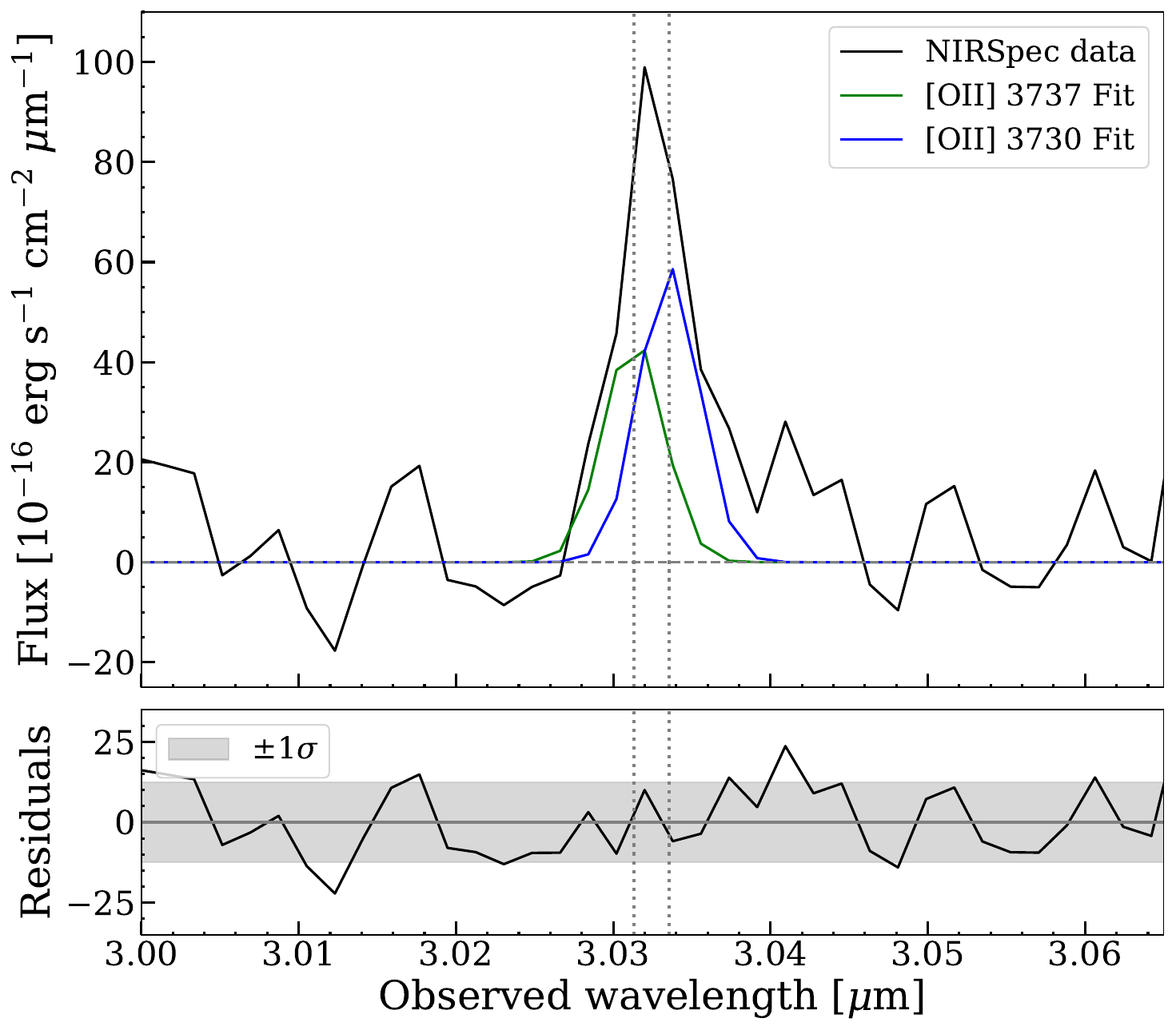}}
\caption{Decomposition of the \OiiAA\ doublet in the total aperture. The 3727\,\AA\ component is shown in green, and the 3730\,\AA\ component in blue. Grey dotted lines indicate the expected central wavelengths of each transition. The residuals of the fit are shown in the bottom panel, together with the 1$\sigma$ uncertainties.}
\label{fig:OII_doublet}
\end{figure}

Our offset velocities are consistent with those reported by \citet{Knudsen2025}, showing only minor differences that can be attributed to the adopted zero-velocity reference, which reinforces the agreement between both analyses. The main difference is that they modeled clumps C1 (Blue) and C2 (Red) using two Gaussian components each, whereas in our analysis we adopted a single-component fit. 
For C1 (blue), their two components correspond to partially blended kinematic substructures centered at $v = -90$ and $-50$~km\,s$^{-1}$, with $\mathrm{FWHM} = 177$ and $94$~km\,s$^{-1}$, respectively. Our single-component fit for C1, centered at $v = -82 \pm 2$~km\,s$^{-1}$, yields an intermediate width of $\mathrm{FWHM} = 140 \pm 10$~km\,s$^{-1}$, likely reflecting the combined contribution of both substructures.
For C2 (red), \citet{Knudsen2025} reported two components with identical centroids ($v = 160$~km\,s$^{-1}$) and $\mathrm{FWHM} = 141$~km\,s$^{-1}$. Our single-component fit, centered at $v = 149 \pm 3$~km\,s$^{-1}$ and $\mathrm{FWHM}=\,111\,\pm\,6$~km\,s$^{-1}$, reproduces the overall line profile well, encompassing the emission from both components.

\subsection{Flux extraction} \label{sec:flux}

We measure the emission-line fluxes for each clump and for the integrated aperture following the fitting procedure described in Sect.~\ref{sec:line fitting}. For C1 and C2, where contamination from neighboring components is significant, we correct the fluxes of \OiiAA, H$\beta$, and [O\,{\sc iii}]\,4960 using the decomposition of the \OiiiA\ line. Specifically, we derive a contamination correction factor from the ratio between the clump-isolated flux obtained from the two-component fit and the total flux from the single-component fit of \OiiiA,  and apply this factor to the corresponding lines. The contamination factor is 28\% in Aperture C1, and 51\% in Aperture C2. In Figure \ref{fig:spectra}, the shaded regions highlight the portion of the \OiiiA\ line considered as the intrinsic emission of each clump. The fluxes are corrected by aperture losses using the homogenized PSF (see Sect.~\ref{sec:PSF_homogenization}) and considering that the clumps are unresolved. All emission line fluxes and their uncertainties are listed in Table~\ref{tab:fluxes_aperture}. 

\section{Physical properties of A1689-zD1}\label{appendix:table}

Table \ref{tab:physical_properties_corrected} lists the intrinsic physical properties derived for A1689-zD1 and its individual clumps.

\begin{table*}[h!]
\caption{Intrinsic physical properties of the gas–dust clumps (C1--C5) and the integrated system A1689-zD1. Upper limits correspond to $3\sigma$ limits. All quantities are corrected for gravitational magnification ($\mu = 4.14$) and aperture effects (see Table~\ref{tab:centroids}).}
\label{tab:physical_properties_corrected}
\centering
\begin{tabular}{cccccccc}
\hline
\hline
Property                                   & C1            & C2            & C3            & C4            & C5            & TOTAL$^{(a)}$         & Section \\ 
\hline
\hline
$L_{IR}\,[\times\,10^9\,L_{\odot}] $   & 76  $\pm$  12 & 94  $\pm$ 16 & 113 $\pm$ 16 & 83 $\pm$  12 & 58 $\pm$  10 & 521 $\pm$ 157     &       \ref{sec:dust atenuation}   \\
$L_{FUV, 1845}\,[\times\,10^9\,L_{\odot}] $  &  10  $\pm$  1 & 7  $\pm$ 2 & 12 $\pm$ 1 & < 4 & < 4 & 44 $\pm$ 18   &       \ref{sec:dust atenuation}    \\
IRX     & 0.89  $\pm$  0.09 & 1.15  $\pm$ 0.13 & 0.97 $\pm$ 0.09 & > 1.31  & > 1.23 & 1.07 $\pm$ 0.22    &     \ref{sec:dust atenuation}      \\
A$_{V}^{*}$ [mag]   & 0.82  $\pm$  0.08 & 1.06  $\pm$ 0.13 & 0.89 $\pm$ 0.08 & \textgreater\,1.22  & \textgreater\,1.14 & 0.99 $\pm$ 0.21        &        \ref{sec:dust atenuation}               \\
A$_{V; \rm \, neb}$ [mag]         &   \textellipsis     & \textellipsis      & \textgreater\,1.8      & \textellipsis     &    \textellipsis     &  \textellipsis   &       \ref{sec:dust atenuation} \\
$\text{SFR}_{\mathrm{H}\beta,\,Z=Z_{\odot}}$ [M$_{\odot}$ yr$^{-1}$]   &  < 4 & 4 $\pm$ 1 & 21 $\pm$ 3 & < 7 & \textellipsis & 60 $\pm$ 9   &   \ref{sec:burstiness}             \\
$\text{SFR}_{\mathrm{H}\beta,\,Z=Z_{\odot},\,\mathrm{corr}}$ [M$_{\odot}$ yr$^{-1}$]$^{(*)}$   &  < 7 & 8 $\pm$ 2 & 36 $\pm$ 5 & \textellipsis & \textellipsis & 109 $\pm$ 17   &   \ref{sec:burstiness}             \\
$\text{SFR}_{\mathrm{H}\beta,\,Z=0.29Z_{\odot},\,\mathrm{corr}}$ yr$^{-1}$]$^{(*)}$  & < 4 & 5 $\pm$ 1 & 22 $\pm$ 3 & \textellipsis & \textellipsis & 66 $\pm$ 10   &  \ref{sec:burstiness}   \\
SFR$_{FUV}$ [M$_{\odot}$ yr$^{-1}$] & 1.7 $\pm$ 0.2 & 1.1 $\pm$ 0.3 & 2.0 $\pm$ 0.3 & < 0.7 & < 0.6  & 7.5 $\pm$ 3.0     &     \ref{sec:burstiness}                  \\
$\mathrm{SFR_{FUV,\,corr}}$ [M$_{\odot}$ yr$^{-1}$]$^{(*)}$    & 14 $\pm$ 2 & 9 $\pm$ 2 & 17 $\pm$ 2 & < 6 & < 5 & 62 $\pm$ 24  &     \ref{sec:burstiness}                  \\
Burstiness ($\mathrm{SFR}_{\mathrm{H}\beta,\,\mathrm{corr}}/\mathrm{SFR}_{\mathrm{FUV,\,corr}}$) & < 0.5 & 0.9 $\pm$ 0.3 & 2.2 $\pm$ 0.4 & \textellipsis & \textellipsis & 1.8 $\pm$ 0.8 & \ref{sec:burstiness} \\
SFR$_{IR}$ [M$_{\odot}$ yr$^{-1}$]   & 11 $\pm$ 2 & 14 $\pm$ 2 & 17 $\pm$ 2 & 12 $\pm$ 2 & 9 $\pm$ 2 & 77 $\pm$ 23      &      \ref{sec:obscured and total SFR}                 \\
SFR$_{\text{\Ciium}}$ [M$_{\odot}$ yr$^{-1}$] &  $11_{-6}^{+16}$  & $8_{-5}^{+12}$ & $22_{-13}^{+34}$ &  $7_{-4}^{+11}$ &  $2_{-1}^{+3}$ & $166_{-100}^{+250}$  &          \ref{sec:obscured and total SFR}        \\
SFR$_{FUV+IR}$ [M$_{\odot}$ yr$^{-1}$]      &   13 $\pm$ 2 & 15 $\pm$ 2 & 19 $\pm$ 2 & < 13 & < 9  & 85 $\pm$ 24 &      \ref{sec:obscured and total SFR}                \\
$\text{SFR}_{\mathrm{H}\beta + \mathrm{IR}}$ [M$_{\odot}$ yr$^{-1}$]   &  < 16 & 18 $\pm$ 3 & 38 $\pm$ 3 & < 19 & \textellipsis & 137 $\pm$ 24       &    \ref{sec:obscured and total SFR}            \\
12+log(O/H)$_{\mathrm{R23}}^{(*)}$ & \textellipsis       & 8.0$\pm$ 0.3     &  7.9$\pm$ 0.4    & \textellipsis            & \textellipsis    & 7.9$\pm$ 0.4           &     \ref{sec:metallicity}    \\
12+log(O/H)$_{\mathrm{R3}}$ & \textellipsis       & 7.9$\pm$ 0.4     &  7.9$\pm$ 0.3    & < 8.5            & \textellipsis    & 7.9$\pm$ 0.4           &     \ref{sec:metallicity}        \\
12+log(O/H)$_{\mathrm{O32}}^{(*)}$ & < 8.1         &  8.1$\pm$ 0.2     & 7.9$\pm$ 0.2     & \textellipsis           & \textellipsis    & 8.1$\pm$ 0.1          &     \ref{sec:metallicity}        \\
Z$_{\mathrm{R23}}$ [$Z_{\odot}$]$^{(*)}$       & \textellipsis   & $0.22 \pm 0.14$    &  $0.16 \pm 0.15$    & \textellipsis           & \textellipsis    & $0.16 \pm 0.15$           &     \ref{sec:metallicity}        \\
Z$_{\mathrm{R3}}$ [$Z_{\odot}$]         & \textellipsis   & $0.16 \pm 0.15$    &  $0.16 \pm 0.11$    & $< 0.65$                 & \textellipsis    & $0.16 \pm 0.15$           &     \ref{sec:metallicity}        \\
Z$_{\mathrm{O32}}$ [$Z_{\odot}$]$^{(*)}$  & $< 0.32$        &  $0.24 \pm 0.10$    & $0.20 \pm 0.04$     & \textellipsis           & \textellipsis    & $0.24 \pm 0.10$          &     \ref{sec:metallicity}        \\
$\log U_{Z_{\mathrm{R23,O32,R3}}}$$^{(b)}$  & $-2.5 \pm 0.2$  & $-2.6 \pm 0.2$  & $-2.3 \pm 0.2$  & \textellipsis  & \textellipsis  & $-2.5 \pm 0.2$  & \ref{sec:ionization} \\
$n_e$(\Oii)$_{\mathrm{O22}}$  [cm$^{-3}]$      & \textellipsis     &  \textellipsis        &\textellipsis      & \textellipsis    & \textellipsis   & $131^{+1097}_{-130}$  &     \ref{sec:electron density and temperature}         \\
$T_e$ (\Oiii)$_{\mathrm{O33}}$ [$10^{3}$~K]$^{(*)}$ & $8.4^{+1.4}_{-0.2}$ & $8.8^{+1.3}_{-0.1}$ & $9.7^{+1.9}_{-0.3}$  & $<9.8$ & \textellipsis & $9.8^{+1.8}_{-0.2}$ & \ref{sec:electron density and temperature} \\
$t_{\rm dep}$[Gyr] &  0.35$\pm$0.04 & 0.30 $\pm$0.03 & 0.38$\pm$0.05  &0.14$\pm$0.06 &0.29$\pm$0.15 & 0.18$\pm$0.06     &    \ref{sec:depletion time}            \\
\hline
\end{tabular}
\tablefoot{
$^{(a)}$ Refers to the emission extracted from a single aperture encompassing the entire system, and does not correspond to the sum of the individual clumps. $^{(b)}$ We adopt the metallicity range spanned by the three diagnostics R3, R23, and O32. $^{(*)}$ Corrected for dust attenuation. For clump C4, only lower limits on the attenuation are available; therefore, after applying the dust correction, upper or lower limits on the derived quantities become unconstrained and no reliable value can be reported.}
\end{table*} 

\section{FL957: FirstLight analog of A1689-zD1}\label{sec: firstlight}
\setcounter{figure}{0}
\renewcommand{\thefigure}{D.\arabic{figure}} 

To place A1689‑zD1 in a broader theoretical context, we compare our observations with galaxies drawn from the FirstLight suite of cosmological zoom‑in simulations \citep{Ceverino2017, Ceverino2018}. The analog FL957 emerges as the closest match to A1689‑zD1 in terms of its global properties and internal structure. At $z = 7.47$ $\sim 699$ Myr since the Big Bang), FL957 exhibits a star‑formation rate of $\mathrm{SFR} = 71.5\,M_\odot\,\mathrm{yr^{-1}}$, a stellar mass of $M_\star = 4.2 \times 10^{9}\,M_\odot$, and a specific star‑formation rate of $\mathrm{sSFR} = 17.0\,\mathrm{Gyr^{-1}}$. At this epoch, the system is resolved into two dominant star‑forming clumps separated by $\sim$2 kpc, closely resembling the clumpy morphology and spatial scales observed in A1689‑zD1. This analog has also been discussed in the context of high‑redshift JWST and ALMA observations by \citet{Hashimoto-RIOJA} and analyzed in detail by \citet{nakazato_merger-driven_2024} as a representative example of merger‑driven galaxy assembly at $z \gtrsim 7$.

\begin{figure}[h]
\centering
\resizebox{\hsize}{!}{\includegraphics{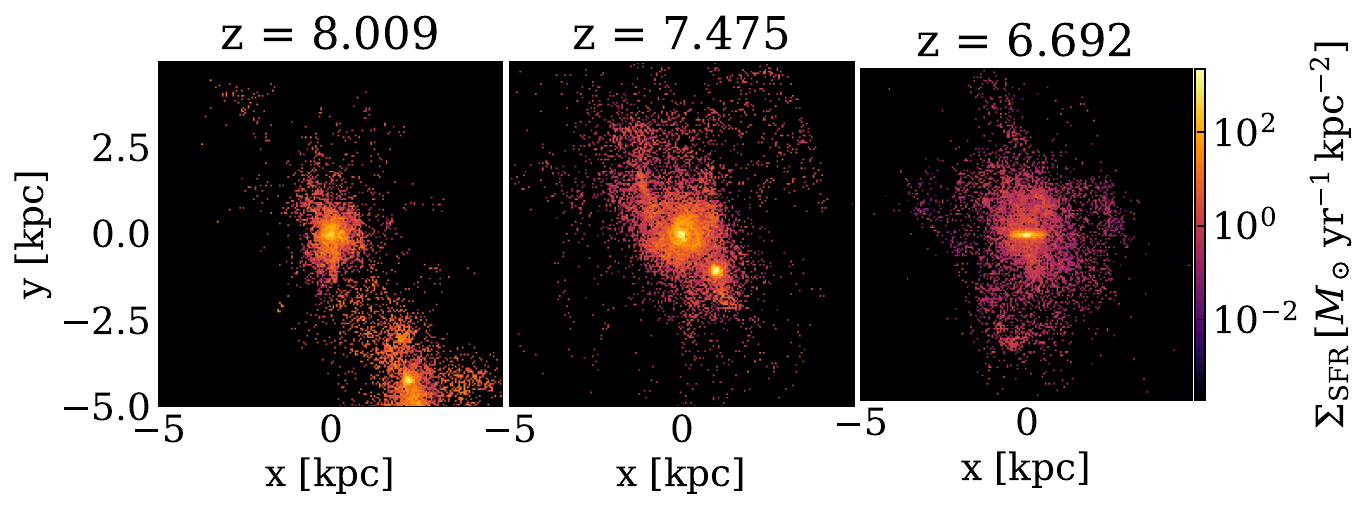}}
\caption{Evolution of the  star‑formation rate surface density FirstLight analog FL957 \citep{Ceverino2017, Ceverino2018} shown at three redshifts ($z = 8.009$, 7.475, and 6.692). At $z = 7.475$, the system displays a clumpy morphology with multiple compact star‑forming regions within $\sim$2 kpc, closely resembling A1689‑zD1 (see Fig. \ref{fig:Av_SFR}).}
\label{fig:FIRSTLight}
\end{figure}

Figure~\ref{fig:FIRSTLight} shows the projected distribution of $\Sigma_{\rm SFR}$ for FL957 at three redshifts: $z=8.009$, $7.475$, and $6.992$, corresponding to $\sim 646$, $\sim 699$, and $\sim 750$ Myr since the Big Bang, respectively. The system evolves from a highly clumpy configuration at $z \simeq 7.47$, associated with an interaction-driven phase, to a more disk-like structure at lower redshift. We can compare this evolution with the observed $\Sigma_{\rm SFR}$ distribution of A1689-zD1 (Fig.~\ref{fig:Av_SFR}). The simulated clump sizes, spatial separations, and overall morphology are broadly consistent with those observed in A1689-zD1. The comparison with the simulations indicates that A1689-zD1 is consistent with a true analogue of an early assembly stage. 

\end{appendix}

\end{document}